\documentclass[11pt,round]{article}
\usepackage{setspace}
\usepackage[top=2cm,bottom=2cm, left=2cm, right=2cm]{geometry}
\usepackage{natbib}
\usepackage{bm}
\usepackage{graphicx}
\usepackage{natbib}
\usepackage{booktabs}
\usepackage{amsfonts}
\usepackage{amsmath,amssymb,amsthm}
\usepackage{algorithm}
\usepackage{algpseudocode}
\newtheorem{proposition}{Proposition}

\newtheorem{remark}{Remark}
\usepackage{amsmath,amssymb,amsthm,bm}
\usepackage{algorithm,algpseudocode,float}
\usepackage{subcaption}
\usepackage{caption}
\usepackage{xcolor}
\usepackage[colorlinks=true,linkcolor=blue,citecolor=blue,urlcolor=blue]{hyperref}
\usepackage{tabularx}

\newtheorem{lemma}{Lemma}
\theoremstyle{remark}

\DeclareMathOperator*{\argmin}{arg\,min}

\DeclareMathOperator{\vect}{vec}

\theoremstyle{plain}
\newtheorem{aptheorem}{Theorem}[section]
\newtheorem{approposition}[aptheorem]{Proposition}
\newtheorem{aplemma}[aptheorem]{Lemma}
\newtheorem{apcorollary}[aptheorem]{Corollary}
\theoremstyle{definition}
\newtheorem{apdefinition}[aptheorem]{Definition}
\newtheorem{apassumption}[aptheorem]{Assumption}
\newtheorem{apremark}[aptheorem]{Remark}

\theoremstyle{plain}
\newenvironment{intuition}{\par\medskip\noindent\textbf{Intuition.}\ }{\par\medskip}
\newenvironment{roadmap}{\par\smallskip\noindent\textit{Plan of the proof.}\ }{\par\smallskip}
\DeclareMathOperator{\tr}{tr}
\DeclareMathOperator{\diag}{diag}
\DeclareMathOperator{\spn}{span}

\newcommand{\R}{\mathbb{R}}
\newcommand{\E}{\mathrm{E}}
\newcommand{\Var}{\mathrm{Var}}
\newcommand{\Cov}{\mathrm{Cov}}
\newcommand{\bx}{\bm x}
\newcommand{\by}{\bm y}
\newcommand{\bu}{\bm u}
\newcommand{\bmm}{\bm m}
\newcommand{\br}{\bm r}
\newcommand{\bs}{\bm s}
\newcommand{\bB}{\bm B}
\newcommand{\bD}{\bm D}
\newcommand{\bd}{\bm d}
\newcommand{\bV}{\bm V}
\newcommand{\bW}{\bm W}
\newcommand{\bI}{\bm I}
\newcommand{\bX}{\bm X}
\newcommand{\bY}{\bm Y}
\newcommand{\bZ}{\bm Z}
\newcommand{\bS}{\bm S}
\newcommand{\bR}{\bm R}
\newcommand{\bF}{\bm F}
\newcommand{\bP}{\bm P}
\newcommand{\bQ}{\bm Q}
\newcommand{\beeta}{\bm\eta}
\newcommand{\bbeta}{\bm\beta}
\newcommand{\bzeta}{\bm\zeta}
\newcommand{\bDelta}{\bm\Delta}
\newcommand{\Info}{\bm{\mathcal I}}
\newcommand{\tInfo}{\tilde{\bm{\mathcal I}}}
\newcommand{\figdir}{}

\title{Sparse von Mises circular--linear regression using the circular LASSO and circular $\gamma$--OMP algorithms}
\author{
Michail Tsagris$^{1,2}$, Christos Adam$^1$, Theodoros Perdikis$^3$ and Yannis Pantazis$^4$  \\
\\
$^1$ Department of Economics, University of Crete, Gallos Campus, Rethimno, Greece \\
$^2$ Institute of Research in Education and Digital Social Sciences and Humanities, \\ University of Crete, Gallos Campus, Rethimno, Greece \\
$^3$ Department of  Tourism Studies,University of Piraeus,Piraeus, Greece \\ 
$^4$ Institute of Applied and Computational Mathematics, \\
Foundation for Research and Technology Hellas, Heraklion, Greece
\\
\href{mailto:mtsagris@uoc.gr}{mtsagris@uoc.gr}, \href{mailto:econp266@econ.soc.uoc.gr}{econp266@econ.soc.uoc.gr}, \href{mailto:theoperdik@unipi.gr}{theoperdik@unipi.gr},
\href{mailto:pantazis@iacm.forth.gr}{pantazis@iacm.forth.gr}\\
}

\begin{document}
\maketitle

\begin{center}
{\bf Abstract}
\end{center}
Although several circular--linear regression models relating a circular response to a set of Euclidean predictors have been proposed in the literature, sparse variants of these models remain largely unexplored. To address this gap, we introduce two variable selection algorithms, the circular LASSO and the circular $\gamma$--OMP, both of which are based on the anisotropic parameterisation of the von Mises regression model. The circular LASSO linearizes the von Mises log--likelihood and then applies the group LASSO for multivariate linear responses. The group LASSO penalizes all coefficients equally, and it cannot, in general, achieve both consistent estimation and consistent variable selection. We therefore also propose the adaptive circular LASSO, which imposes heavier penalties on weak effects and lighter penalties on strong ones, and which, under suitable regularity conditions, enjoys the oracle property: consistent variable selection combined with asymptotically unbiased and efficient estimation. The circular $\gamma$--OMP assesses the significance of each candidate variable by means of $p$--values, which may inflate the number of falsely selected variables. To mitigate this, the selected variables are subsequently filtered using the extended Bayesian information criterion (eBIC). The performance of the proposed methods is illustrated through extensive simulation studies and an application to bedtime data from the National Health and Nutrition Examination Survey (NHANES). 

\section{Introduction}
Directional data refer to multivariate observations constrained to have unit norm, defined on the sample space $\mathbb{S}^{d} = \left\lbrace \bm{y} \in \mathbb{R}^{d+1} \,\big\vert\, \left|\left|\bm{y}\right|\right| = 1 \right\rbrace$, where $\left|\left| \cdot \right|\right|$ denotes the Euclidean norm.

One of the most common cases considered in modern analytics is that of circular data, where the sample space is the unit circle (i.e. $d=1$). Since such measurements are periodic by nature, the point at which the scale ``wraps around'' is a matter of convention rather than substance. For instance, the measurements $359^\circ$ and $1^\circ$ describe almost the same state, yet lie $358$ units apart on the real line. Consequently, modelling this type of data with conventional statistical frameworks, such as linear regression, is inefficient.

Over the past decades, regression--based techniques for circular data have been studied extensively, following the pioneering works of \citet{gould1969}, \citet{mardia1976}, \citet{johnsonwehrly1978} and \cite{presnell1998}. In cases where both the response and the covariate are circular, \citet{downsmardia2002} used a circular M\"obius transformation with von Mises errors, while \citet{kato2008} considered a bivariate circular distribution with wrapped Cauchy errors. Further developments can be found in \citet{biswas2024} and \citet{cohen2025}. More recently, \citet{alonso2025review} provided an overview of existing kernel--based methods for both estimation and testing in regression models.

Circular regression has been applied in a wide range of fields, such us environmental science and ecology. In particular, \citep{jammalamadaka2006effect} considered  air-quality and meteorological data and applied circular regression to study the effect of wind direction on ozone levels. \citep{chen2013new} used synthetic data and observed flood data investigating a directional-based statistical methodology to identify flood seasonality. Additionally, \citep{pabon2020ecosystem}  applied circular–linear regression to relate the timing of maximum gross primary production to climate variables. In the research filed of robotics, \citep{senanayake2018directional} used simulated and real--world data introducing directional grid maps to model the angular motion of dynamic environments. Furthermore, applications of circular regression have been found in neuroscience \citep{qasim2021phase} who performed circular–-linear regression aiming to relate spike phase to spatial position) and also in health research where \citep{geraci2023joint} used accelerometer data on school--aged children from the UK Millennium Cohort Study and jointly modelled the intensity and timing of activity bouts, taking into account the circular nature of timing.

Note that, in the predictive analytics framework, variable selection is of high importance. Practitioners often face the challenging task of selecting, out of the available features, the optimal subset of predictors that can efficiently predict the outcome of interest $Y$. In regression problems where the outcome is real--valued or discrete, such as binary or count data, penalized methods, such as variants of the LASSO and ridge regression, have been extensively investigated in real-life applications. It is worth stressing, however, that when the response and/or the covariate(s) of interest are constrained to have unit norm, standard regression breaks down. To the best of our knowledge, variable selection with circular data has been investigated only by \citet{Camli10122023}, where the dependent variable of interest is real--valued and the predictors ae circular, and by \citet{guevara2025bayesian}, who developed a Bayesian nonparametric density regression model for a circular response and linear covariates, but presented no results for high--dimensional settings. Consequently, there is a clear need for methods that can effectively identify the most informative subset of predictors $\bm{X}_{S}$ from a large pool of candidate covariates $\bm{X} = (X_1,\dots,X_p)$ when the response $Y$ is circular.

\subsection{The NHANES bedtime data}
The motivating dataset comes from the US National Health and Nutrition Examination Survey (NHANES), 2017--March 2020 pre--pandemic cycle \citep{nhanes2021}. NHANES is a cross-sectional survey of the non-institutionalized civilian US population that combines home interviews, physical examinations and laboratory tests; each participant is observed once. The sample consists of $n = 5,586$ adults aged 20--80 years with complete information on the response and all (predictor) variables. The response is the usual time of falling asleep on weekdays or workdays (variable \texttt{SLQ300}), a self--reported local clock time adapted from the Munich ChronoType Questionnaire \citep{roenneberg2003}. A clock time of $h$ hours was mapped to the angle
\begin{equation*}
  \theta = \frac{2\pi h}{24} \in [0, 2\pi),
\end{equation*}
so that, for example, 23:30 and 00:30 are one hour apart on the circle.

\citet{di2022} used the same NHANES cycle to describe the sleep habits of US adults on workdays and free days. Their sample comprised of more adults aged 20 or older, and they derived sleep duration, sleep debt, social jet lag and sleep disturbances from the sleep and wake times. Our sample is smaller because we require the physical examination and laboratory tests in addition to the sleep interview, and complete data on all variables. The mean bedtime and the share of late sleepers nevertheless agree closely with \citet{di2022}.

\section{The von Mises distribution: theoretical background and properties}
The von Mises (vM) distribution \citep{mardia2000} is one of the most commonly used distribution for modelling circular data. Suppose that a random sample of size $n$ is collected where each observation is an angle $\theta\in [0,2\pi)$. An alternative representation of these type data can be illustrated in  radians by multiplying by $\pi/180$. The arrow in red corresponds to the mean direction defined as: $$\omega=\mathrm{atan2}(\bar{S},\bar{C}) \text{  } mod\text{  } 2\pi$$ where $\bar{C}= 1/n \sum_{i=1}^n cos(\theta_i)$, $\bar{S}=1/n \sum_{i=1}^n sin(\theta_i)$. The density of vM distribution is given by
\begin{equation} \label{vm}
f_{vM}(\theta; \omega, \kappa) = \frac{1}{2\pi I_0(\kappa)} \exp\left[\kappa \cos(\theta - \omega)\right],
\end{equation}
where $\omega$ is the mean direction (location parameter), $\kappa \ge 0$ is the concentration parameter, and $I_0(\kappa)$ is the modified Bessel function of the first kind of order 0. The density may be written in its Euclidean coordinate form as
\begin{equation} \label{vm2}
f_{vM}(\bm{y}; \bm{\mu}, \kappa) = \frac{1}{2\pi I_0(\kappa)} \exp{\left(\kappa \bm{y}^\top\bm{\mu}\right)},
\end{equation}
where $\bm{y}=\left(\cos{\theta}, \sin{\theta}\right)^\top$ and $\bm{\mu}=\left(\cos{\omega}, \sin{\omega}\right)^\top$. \cite{paine2020} suggested an alternative parameterization of the vM distribution
\begin{equation} \label{vm3}
f_{vM}(\bm{y}; \bm{\eta}) = \frac{1}{2\pi I_0(\kappa)} \exp{\left(\bm{y}^\top\bm{\eta}\right)},
\end{equation}
where $\bm{\eta}=\kappa \bm{\mu}$ and $\kappa=\|\bm{\eta}\|$. Following (\ref{vm2}), the log--likelihood for a given random sample $\bm{Y}=(\bm{y}_1,\bm{y}_2,\ldots,\bm{y}_n)$ is defined as
\begin{equation} \label{vm_log_el}
\ell(\bm{\mu},\kappa|\bm{Y})=-n\log(I_0(\kappa))-n\log(2\pi)+\sum_{i=1}^n \kappa \bm{y}_i^\top\bm{\mu}.
\end{equation}

The normalized sample mean, $\hat{\bm{\mu}}=\bar{\bm{y}}/\|\bar{\bm{y}}\|$ is the maximum likelihood estimation (MLE) for $\bm{\mu}$, while the concentration parameter $\kappa$ is estimated via a truncated Newton approximation \citep{sra2012}.

\subsection{ The vM regression model}
Let $\theta_1,\dots,\theta_n$ be circular responses and write
$\bm{y}_i=(\cos\theta_i,\sin\theta_i)^\top$. Let $\bm{x}_i=(1,x_{i1},\dots,x_{ip})^\top$
contain an intercept and $p$ variables, and let $\bm{B}$ be the $(p+1)\times 2$ coefficient matrix with rows $\bm{\beta}_0^\top,\bm{\beta}_1^\top,\dots,\bm{\beta}_p^\top$, where
$\bm{\beta}_j=(\beta_{j1},\beta_{j2})^\top$. The linear predictor is
\[
\bm{\eta}_i=\bm{B}^\top\bm{x}_i\in\mathbb{R}^2,\qquad
\kappa_i=\|\bm{\eta}_i\|,\qquad
\bm{\mu}_i=\bm{\eta}_i/\kappa_i=(\cos\omega_i,\sin\omega_i)^\top ,
\]
and $\theta_i\mid\bm{x}_i\sim\mathrm{vM}(\omega_i,\kappa_i)$, whose density with respect to arc length is written in its canonical exponential--family form \citep{mardia2000,paine2020}
\[
f(\bm{y}_i\mid\bm{\eta}_i)=\frac{\exp\left(\bm{\eta}_i^\top\bm{y}_i\right)}{2\pi I_0(\|\bm{\eta}_i\|)} ,
\]
with $I_\nu$ the modified Bessel function of the first kind and order $\nu$. In this model, both the mean direction $\omega_i$ and the concentration $\kappa_i$ depend on the variables through $\bm{\eta}_i$. The log--likelihood is
\begin{equation}\label{eq:loglik}
\ell(\bm{B})=\sum_{i=1}^n\left[\bm{\eta}_i^\top\bm{y}_i-\log I_0(\kappa_i)\right]-n\log(2\pi).
\end{equation}
The conditional mean of $\bm{y}_i$ is $\bm{m}_i=E(\bm{y}_i\mid\bm{x}_i)=A(\kappa_i)\bm{\mu}_i$ \citep{mardia2000},
where $A(\kappa)=I_1(\kappa)/I_0(\kappa)$.

\begin{remark}[Rotation equivariance]\label{rem:rot}
Changing the zero direction of the circle, $\theta_i\mapsto\theta_i+\phi$, maps
$\bm{y}_i\mapsto\bm{R}\bm{y}_i$ with $\bm{R}$ the rotation by $\phi$. Since
$(\bm{R}\bm{\eta})^\top\bm{R}\bm{y}=\bm{\eta}^\top\bm{y}$, $\|\bm{R}\bm{\eta}\|=\|\bm{\eta}\|$
and $\|\bm{R}\bm{\beta}_j\|=\|\bm{\beta}_j\|$, the solution transforms as
$\hat{\bm{B}}\mapsto\hat{\bm{B}}\bm{R}^\top$ and the selected set of variables does not depend on $\phi$.
\end{remark}

\subsubsection{Gradient vector and Hessian matrix for the vM regression log--likelihood}
We employ the Newton--Raphson algorithm to estimate the regression coefficients. The algorithm starts from the least squares solution $\bm B^{(0)}=(\bm X_{\mathcal S}^\top\bm X_{\mathcal S})^{-1}\bm X_{\mathcal S}^\top\bm Y$ and is repeated until the increase of the log--likelihood between two successive iterations is smaller than a tolerance value (e.g. $10^{-6}$) or if a maximum number of iterations is reached. Since $\ell(\bm B)$ is concave, the iterations are well behaved; as for any Newton method, global convergence is guaranteed only with a safeguard such as step--halving on $\ell$.

Let $\bm{X}$ be the $n\times(p+1)$ design matrix and let
$\bm{\beta}^{(k)}$, $\bm{y}^{(k)}$, $\bm{\eta}^{(k)}$ denote the $k$--th columns, $k=1,2$, of $\bm{B}$, $\bm{Y}$ and
$\bm{\mathcal{H}}=(\bm{\eta}_1,\ldots,\bm{\eta}_n)^\top=\bm{X}\bm{B}$. The gradient vector of Eq. (\ref{eq:loglik}) is given by
\begin{equation*}
\frac{\partial \ell}{\partial \bm{\beta}^{(k)}} = \bm{X}^\top \left( \bm{y}^{(k)} - \frac{A(\kappa_i)}{\kappa_i} \bm{\eta}^{(k)} \right), \ \ k=1,2,
\end{equation*}
where the product $\frac{A(\kappa_i)}{\kappa_i}\eta_{ik}$ is taken element--wise over $i=1,\ldots,n$.
The $2(p+1) \times 2(p+1)$ Hessian matrix is:
\begin{equation*}
\bm{H} = \begin{pmatrix} \bm{H}_{11} & \bm{H}_{12} \\
\bm{H}_{12} & \bm{H}_{22} \end{pmatrix}
\end{equation*}
where each block has dimension $(p+1) \times (p+1)$:
\begin{equation*}
\bm{H}_{kl} = -\bm{X}^\top \bm{D}_{kl} \bm{X}
\end{equation*}
with $\bm{D}_{kl} = \mathrm{diag}(d_{kl,1}, \ldots, d_{kl,n})$ and diagonal entries:
\begin{align*}
d_{11,i} &= A'(\kappa_i)\frac{\eta_{i1}^2}{\kappa_i^2}
           + \frac{A(\kappa_i)}{\kappa_i}\left(1 - \frac{\eta_{i1}^2}{\kappa_i^2}\right) \\[6pt]
d_{22,i} &= A'(\kappa_i)\frac{\eta_{i2}^2}{\kappa_i^2}
           + \frac{A(\kappa_i)}{\kappa_i}\left(1 - \frac{\eta_{i2}^2}{\kappa_i^2}\right) \\[6pt]
d_{12,i} &= \left(A'(\kappa_i) - \frac{A(\kappa_i)}{\kappa_i}\right)
            \frac{\eta_{i1}\eta_{i2}}{\kappa_i^2}
\end{align*}
and:
\begin{equation*}
A'(\kappa) = 1 - \frac{A(\kappa)}{\kappa} - A(\kappa)^2
\end{equation*}

\subsubsection{Curvature of the vM regression log--likelihood}
The curvature of the vM regression log--likelihood exhibits global smoothness and local strong concavity. Since $A'(\kappa)\le A(\kappa)/\kappa\le 1/2$ for all $\kappa\ge 0$ \citep{amos1974}, and both eigenvalues decrease in $\kappa$, Lemma~\ref{lem:hessian} below gives
\[
A'(\kappa_{\max})\,(\bm I_2\otimes\bm X^\top\bm X)\;\preceq\;-\nabla^2\ell(\bm B)\;\preceq\;\tfrac12\,(\bm I_2\otimes\bm X^\top\bm X),
\qquad \kappa_{\max}=\max_i\kappa_i .
\]
The Kronecker order $\bm I_2\otimes\bm X^\top\bm X$ corresponds to the column--stacked $\vect(\bm B)$ used throughout (Lemma~\ref{lem:hessian}); with this ordering $\bm X^\top\bm X\otimes\bm I_2$ is a different matrix and the bounds do not hold for it in general.
The upper bound holds everywhere, so the log--likelihood is globally smooth. The lower bound requires bounded concentrations, so strong concavity holds only on bounded sets, for example $\{\|\bm B\|_{2,1}\le R\}$, on which $\kappa_i\le\|\bm x_i\|_\infty R$.

If $\bm X$ has full column rank, $-\nabla^2\ell(\bm B)\succ\bm 0$ for every $\bm B$, so $\ell$ is strictly concave and the maximum likelihood estimator is unique whenever it exists. Since the Hessian does not depend on $y_i$, the observed and expected information coincide, and Newton--Raphson and Fisher scoring are the same algorithm.

Because the radial curvature $A'(\kappa)\approx 1/(2\kappa^2)$ vanishes as $\kappa\to\infty$, the likelihood can increase indefinitely along directions that inflate the concentrations. This happens under near-perfect fit, for instance when $2p$ approaches $n$. In that case $\hat\kappa_i\to\infty$ and the estimator does not exist, which is the circular analogue of separation in logistic regression. More precisely, let $\bm X$ have full column rank. Since $\log I_0(\kappa)=\kappa-\tfrac12\log(2\pi\kappa)+o(1)$ as $\kappa\to\infty$, for any $\bm B$ and $\bm D\neq\bm 0$ the function $t\mapsto\ell(\bm B+t\bm D)$ tends to $+\infty$ as $t\to\infty$ if every row of $\bm X\bm D$ is a non--negative multiple of the corresponding $\bm y_i$, and to $-\infty$ otherwise. Hence the MLE exists if and only if no such direction $\bm D$ exists. This imposes $n$ scalar constraints (one collinearity condition per observation) on $2(p+1)$ unknowns, which is why non--existence becomes likely as $2(p+1)$ approaches $n$. Within each observation the condition number of $\bm W_i$ (the $i$--th term $\bm W_i\otimes\bm x_i\bm x_i^\top$ of the Hessian has rank two) is $\{A(\kappa_i)/\kappa_i\}/A'(\kappa_i)\approx 2\kappa_i$. Globally, the restricted condition number grows as $\tilde\kappa\approx\kappa_{\max}^2\,\rho_+/\rho_-$. Highly concentrated data therefore slow Newton--type iterations, weaken the constants in greedy--selection guarantees, and benefit most from ridge penalization or step--halving. The tangential curvature $A(\kappa)/\kappa\approx 1/\kappa$ dominates the radial curvature $A'(\kappa)\approx1/(2\kappa^2)$. For concentrated data, the covariate effects on the mean direction are therefore estimated more precisely than their effects on the concentration.


\begin{proposition}[Exact condition for the MLE to exist]\label{prop:exist}
Let $\bm X$ have full column rank. Call a $(p+1)\times2$ matrix $\bm D\neq\bm 0$ a \emph{recession direction} if $\bm D^\top\bm x_i=c_i\bm y_i$ with $c_i\ge0$ for every $i=1,\dots,n$. The MLE exists, and is then unique, if and only if no recession direction exists. If $\bm D$ is a recession direction, then $\ell(\bm B+t\bm D)=\tfrac12\,|\{i:c_i>0\}|\log t+O(1)\to\infty$ for every $\bm B$. A recession direction exists if and only if the linear program
\[
\max_{\bm D}\ \sum_{i=1}^n\bm y_i^\top\bm D^\top\bm x_i\quad\text{s.t.}\quad
\bm y_i^{\perp\top}\bm D^\top\bm x_i=0,\ \ \bm y_i^\top\bm D^\top\bm x_i\ge0\ \ (i=1,\dots,n),\ \ \sum_{i=1}^n\bm y_i^\top\bm D^\top\bm x_i\le1,
\]
with $\bm y_i^\perp=(-\sin\theta_i,\cos\theta_i)^\top$, has a positive optimal value.
\end{proposition}

\begin{proof}[Sketch of proof]
Fix $\bm B$, $\bm D$ and write $\bm d_i=\bm D^\top\bm x_i$. If $\bm d_i\neq\bm 0$, then $\|\bm\eta_i+t\bm d_i\|=t\|\bm d_i\|+O(1)$ and, since $\log I_0(\kappa)=\kappa-\tfrac12\log(2\pi\kappa)+o(1)$,
\[
(\bm\eta_i+t\bm d_i)^\top\bm y_i-\log I_0(\|\bm\eta_i+t\bm d_i\|)=t\bigl(\bm d_i^\top\bm y_i-\|\bm d_i\|\bigr)+\tfrac12\log t+O(1).
\]
By the Cauchy--Schwarz inequality the bracket is non--positive, and it is zero if and only if $\bm d_i=c_i\bm y_i$ with $c_i>0$. If $\bm D$ is a recession direction, every bracket vanishes and $\ell(\bm B+t\bm D)\to\infty$, so no maximizer exists. Otherwise, for every $\bm D\neq\bm 0$ some $\bm d_i\neq\bm 0$ (full rank) has a negative bracket, so $\ell\to-\infty$ along every ray. A closed convex upper level set $\{\ell\ge\ell(\bm B_0)\}$ that contained no ray must be bounded, so the continuous $\ell$ attains its maximum on it; uniqueness follows from strict concavity. The constraints of the linear programme state exactly that $\bm d_i$ is parallel to $\bm y_i$ with a non--negative multiple, and the objective is $\sum_ic_i$.
\end{proof}
In a small simulation (an intercept and $p=2$ or $p=4$ Gaussian variables, 300 data sets for each $n$) the MLE existed in every data set once $n\ge2(p+1)$, so non--existence is a concern mainly when $n<2(p+1)$.

\begin{lemma}\label{lem:hessian}
Let $c(\bm{\eta})=\log I_0(\|\bm{\eta}\|)$, $\kappa=\|\bm{\eta}\|$ and $\bm{u}=\bm{\eta}/\kappa$, for $\bm\eta\neq\bm 0$.
Then $\nabla c(\bm{\eta})=A(\kappa)\bm{u}$ and
\begin{equation}\label{eq:W}
\nabla^2c(\bm{\eta})=\bm{W}=A'(\kappa)\,\bm{u}\bm{u}^\top+\frac{A(\kappa)}{\kappa}\left(\bm{I}_2-\bm{u}\bm{u}^\top\right).
\end{equation}
The eigenvalues of $\bm{W}$ are $A'(\kappa)$, with eigenvector $\bm{u}$, and $A(\kappa)/\kappa$, with eigenvector $\bm{u}^\perp$. With $\vect(\bm{B})= (\beta_{01},\dots,\beta_{p1},\beta_{02},\dots,\beta_{p2})^\top$, the Hessian of $-\ell$ is the $2(p+1)\times2(p+1)$ matrix
\begin{equation}\label{eq:info}
\bm{\mathcal{I}}(\bm{B})=\sum_{i=1}^n\bm{W}_i\otimes\bm{x}_i\bm{x}_i^\top,
\end{equation}
where $\bm{W}_i$ is given in \eqref{eq:W} and is evaluated at $\bm{\eta}_i$, with $\bm W_i=\tfrac12\bm I_2$ when $\bm\eta_i=\bm 0$ (the limit of \eqref{eq:W} as $\kappa\to0$; $c$ is analytic at $\bm 0$ because $I_0$ is an even entire function).
\end{lemma}

\begin{proof}
Since $\nabla\kappa=\bm{u}$, $\nabla c=A(\kappa)\bm{u}$. Differentiating again, $\nabla\{A(\kappa)\bm{u}\}=A'(\kappa)\bm{u}\bm{u}^\top+A(\kappa)\nabla\bm{u}$ and $\nabla\bm{u}=(\bm{I}_2-\bm{u}\bm{u}^\top)/\kappa$. Because $\bm{u},\bm{u}^\perp$ is an orthonormal basis, $\bm{W}\bm{u}=A'(\kappa)\bm{u}$ and $\bm{W}\bm{u}^\perp=\left[A(\kappa)/\kappa\right]\bm{u}^\perp$. Finally, $\vect(\bm{\eta}_i)=(\bm{I}_2\otimes\bm{x}_i^\top)\vect(\bm{B})$, hence $\nabla^2_{\vect(\bm{B})}c(\bm{\eta}_i)=(\bm{I}_2\otimes\bm{x}_i)\bm{W}_i(\bm{I}_2\otimes\bm{x}_i^\top)=\bm{W}_i\otimes\bm{x}_i\bm{x}_i^\top$, and the linear term of \eqref{eq:loglik} has zero Hessian.
\end{proof}

Since the family is canonical, \eqref{eq:info} is both the observed and the expected
information, and $\bm{W}_i=\mathrm{Var}(\bm{y}_i\mid\bm{x}_i)$. Its two eigenvalues have a direct interpretation: $A'(\kappa)=\mathrm{Var}\{\cos(\theta-\omega)\}$ and
$A(\kappa)/\kappa=E\{\sin^2(\theta-\omega)\}$ (both follow from $E\cos\{2(\theta-\omega)\}=I_2(\kappa)/I_0(\kappa)=1-2A(\kappa)/\kappa$); both are positive, so $\bm{W}_i\succ\bm{0}$.

\begin{lemma}\label{lem:eig}
For every $\kappa>0$, $A'(\kappa)<A(\kappa)/\kappa\le\tfrac12$. Hence
$\lambda_{\max}(\bm{W}_i)=A(\kappa_i)/\kappa_i$ and $\bm{W}_i\preceq\tfrac12\bm{I}_2$.
\end{lemma}

\begin{proof}
$A'<A/\kappa$ is equivalent to $A^2+2A/\kappa-1>0$, i.e.\ to
\[
A(\kappa)>L(\kappa):=\frac{\kappa}{1+\sqrt{1+\kappa^2}} ,
\]
because $r\mapsto r^2+2r/\kappa-1$ is increasing for $r>0$ and vanishes at $r=L(\kappa)$. This is
the lower bound of \citet{amos1974} for the ratio $I_1/I_0$. A self--contained argument: write $A'=R(\kappa,A)$ with $R(\kappa,r)=1-r/\kappa-r^2$. Since
$L^2+2L/\kappa=1$, $R(\kappa,L)=L/\kappa$, while direct differentiation gives
$L'(\kappa)=L/(\kappa\sqrt{1+\kappa^2})<L/\kappa$; so $L$ is a strict subsolution. The power series give $A(\kappa)=\kappa/2-\kappa^3/16+O(\kappa^5)$ and $L(\kappa)=\kappa/2-\kappa^3/8+O(\kappa^5)$, so $A>L$ near $0$. If $\kappa^\ast$ were the first point with $A(\kappa^\ast)=L(\kappa^\ast)$, then $A'(\kappa^\ast)=R(\kappa^\ast,A(\kappa^\ast))=R(\kappa^\ast,L(\kappa^\ast))$, so $(A-L)'(\kappa^\ast)=R(\kappa^\ast,L(\kappa^\ast))-L'(\kappa^\ast)>0$. But $A-L>0$ on $(0,\kappa^\ast)$ and $(A-L)(\kappa^\ast)=0$ force $(A-L)'(\kappa^\ast)\le0$, a contradiction. Hence $A>L$ for all $\kappa>0$. The bound $A(\kappa)/\kappa\le\tfrac12$ follows from $I_1(\kappa)\le(\kappa/2)I_0(\kappa)$, which holds term by term in the power series.
\end{proof}

As $\kappa\to0$ both eigenvalues tend to $\tfrac12$; as $\kappa\to\infty$,
$A(\kappa)/\kappa\sim1/\kappa$ while $A'(\kappa)\sim1/(2\kappa^2)$.


\subsection{Asymptotic properties of the maximum likelihood estimator}
\label{sec:vm_asymptotics}

Recall $\bm{y}_i=(\cos\theta_i,\sin\theta_i)^\top$, write $\bm{\beta}=\operatorname{vec}(\bm{B})\in\mathbb{R}^{2(p+1)}$ (column--stacked, as in Lemma~\ref{lem:hessian}), and let $\bm{Z}_i=\bm{I}_2\otimes\bm{x}_i^\top$, so that
\begin{equation}
\bm{\eta}_i=\bm{B}^\top\bm{x}_i=\bm{Z}_i\bm{\beta},
\qquad
\kappa_i=\|\bm{\eta}_i\|,
\qquad
\bm{u}_i=\bm{\eta}_i/\kappa_i .
\end{equation}
The von Mises density can then be written as \citep{paine2020}
\begin{equation}
f(\bm y_i\mid\bm{x}_i)=\frac{1}{2\pi I_0(\|\bm{\eta}_i\|)}\exp\left(\bm{\eta}_i^\top\bm{y}_i\right),
\label{eq:vm_expfam}
\end{equation}
which is a bivariate exponential family in canonical form, with sufficient statistic $\bm{y}_i$, natural parameter $\bm{\eta}_i$ and cumulant function $b(\bm{\eta})=\log I_0(\|\bm{\eta}\|)$. Because $\bm{\eta}_i$ is linear in $\bm{\beta}$, the model is a multivariate generalized linear model with the natural link \citep{fahrmeir1985,haberman1977}. The log-likelihood
\begin{equation}
\ell_n(\bm{\beta})=\sum_{i=1}^n\left\{\bm{\beta}^\top\bm{Z}_i^\top\bm{y}_i-\log I_0(\|\bm{Z}_i\bm{\beta}\|)\right\}
\end{equation}
has score and observed (equal to expected) information
\begin{equation}
\bm{s}_n(\bm{\beta})=\sum_{i=1}^n\bm{Z}_i^\top\left\{\bm{y}_i-A(\kappa_i)\bm{u}_i\right\}=\sum_{i=1}^n\bm{Z}_i^\top(\bm y_i-\bm m_i),
\qquad
\bm{F}_n(\bm{\beta})=\sum_{i=1}^n\bm{Z}_i^\top\bm{W}_i\bm{Z}_i,
\label{eq:vm_score_info}
\end{equation}
where $A(\kappa)=I_1(\kappa)/I_0(\kappa)$ and
\begin{equation}
\bm{W}_i=\operatorname{Cov}(\bm{y}_i\mid\bm x_i)=A'(\kappa_i)\,\bm{u}_i\bm{u}_i^\top+\frac{A(\kappa_i)}{\kappa_i}\left(\bm{I}_2-\bm{u}_i\bm{u}_i^\top\right),
\qquad
A'(\kappa)=1-\frac{A(\kappa)}{\kappa}-A(\kappa)^2 .
\label{eq:vm_W}
\end{equation}
Both eigenvalues of $\bm{W}_i$ are strictly positive for $\kappa_i>0$, with $0<A'(\kappa_i)<A(\kappa_i)/\kappa_i$ \citep{amos1974}. Hence $\bm{F}_n(\bm{\beta})$ is positive definite whenever $\sum_i\bm{x}_i\bm{x}_i^\top$ is, and $\ell_n$ is strictly concave, so the maximum likelihood estimator $\hat{\bm{\beta}}_n$, when it exists, is unique.

\begin{proposition}
\label{prop:vm_asymptotics}
Let $\bm{\beta}^\star$ denote the true parameter (we avoid $\bm\beta_0$, which denotes the intercept row of $\bm B$) and assume that
\begin{enumerate}
\item[(A0)] the covariates $\bm x_i$ are fixed and the responses $\bm y_1,\dots,\bm y_n$ are independent, with $\bm y_i\mid\bm x_i$ following \eqref{eq:vm_expfam} at $\bm\beta=\bm\beta^\star$;
\item[(A1)] the covariates $\bm{x}_i$ lie in a compact set $\mathcal{X}\subset\mathbb{R}^{p+1}$;
\item[(A2)] the empirical distribution of $\bm x_1,\dots,\bm x_n$ converges weakly to a distribution $G$ on $\mathcal X$ whose second--moment matrix $\bm{\Sigma}_x=E_G(\bm x\bm x^\top)$ is positive definite (by (A1) this implies $n^{-1}\sum_{i=1}^n\bm{x}_i\bm{x}_i^\top\to\bm{\Sigma}_x$).
\end{enumerate}
Then, with probability tending to one, $\hat{\bm{\beta}}_n$ exists and is unique, $\hat{\bm{\beta}}_n\to\bm{\beta}^\star$ almost surely, and
\begin{equation}
\sqrt{n}\left(\hat{\bm{\beta}}_n-\bm{\beta}^\star\right)\xrightarrow{d}\mathcal{N}_{2(p+1)}\left(\bm{0},\bm{\mathcal{I}}(\bm{\beta}^\star)^{-1}\right),
\qquad
\bm{\mathcal{I}}(\bm{\beta}^\star)=\lim_{n\to\infty}\frac{1}{n}\bm{F}_n(\bm{\beta}^\star)=E_G\{\bm W(\bm x)\otimes\bm x\bm x^\top\},
\end{equation}
where $\bm W(\bm x)$ is \eqref{eq:vm_W} evaluated at $\bm\eta=\bm Z(\bm x)\bm\beta^\star$.
\end{proposition}

\begin{proof}[Sketch of proof]
By \eqref{eq:vm_expfam} the model is a generalized linear model with the natural link and design matrices $\bm{Z}_i$. Under (A1), the linear predictors $\bm{Z}_i\bm{\beta}$ stay in a compact set on a neighborhood of $\bm{\beta}^\star$, so the eigenvalues of $\bm{W}_i$ are bounded away from zero and infinity there. Since $\bm{Z}_i^\top\bm{W}_i\bm{Z}_i\succeq\lambda_{\min}(\bm{W}_i)\,(\bm{I}_2\otimes\bm{x}_i\bm{x}_i^\top)$, condition (A2) implies that $\lambda_{\min}\{\bm{F}_n(\bm{\beta}^\star)\}\to\infty$ at rate $n$. Moreover, $\bm x\mapsto\bm W(\bm x)\otimes\bm x\bm x^\top$ is continuous and bounded on the compact set $\mathcal X$, so weak convergence in (A2) gives $n^{-1}\bm F_n(\bm\beta^\star)\to E_G\{\bm W(\bm x)\otimes\bm x\bm x^\top\}\succeq c\,(\bm I_2\otimes\bm\Sigma_x)\succ\bm 0$, with $c>0$ the lower bound on $\lambda_{\min}(\bm W)$ over $\mathcal X$. Convergence of $n^{-1}\sum_i\bm x_i\bm x_i^\top$ alone would not suffice here, since $\bm W_i$ depends on $\bm x_i$ non--linearly. Strong consistency then follows from Corollary~3 of \citet{fahrmeir1985}, and asymptotic normality follows from their normality theorem for natural links \citep[see also][]{haberman1977}; their proofs are written for scalar responses but use only the canonical form, the growth of $\lambda_{\min}(\bm F_n)$ and the continuity of $\bm F_n$ near $\bm\beta^\star$, and carry over to the bivariate canonical family \eqref{eq:vm_expfam}.
\end{proof}

\begin{remark}
In practice $\bm{\mathcal{I}}(\bm{\beta}^\star)^{-1}/n$ is estimated by $\bm{F}_n(\hat{\bm{\beta}}_n)^{-1}$, which is the inverse of the weighted cross-product matrix produced at convergence by the Fisher scoring/IRLS algorithm, so standard errors come at no extra cost. Proposition~\ref{prop:vm_asymptotics} also supplies the $\sqrt{n}$-consistent initial estimator required for the oracle property of the adaptive group lasso \citep{zou2006}. Note that these results rely on the canonical parametrisation $\bm{\eta}_i=\bm{B}^\top\bm{x}_i$. The mean-link formulation of \citet{fisherlee1992}, in which the mean direction is modelled through a non-canonical link such as $\mu_i=\mu+2\arctan(\bm{x}_i^\top\bm{\gamma})$, does not give a concave log-likelihood, and higher-order properties of the maximum likelihood estimator in that setting are studied by \citet{cordeiro1999}.
\end{remark}

\section{The LASSO formulation}
For $\lambda\ge 0$ the LASSO estimator is
\begin{equation}\label{eq:Q}
\hat{\bm{B}}_\lambda=\argmin_{\bm{B}}\;Q_\lambda(\bm B),\qquad Q_\lambda(\bm B)=-\frac{1} {n}\ell(\bm{B})+\lambda\sum_{j=1}^{p}\|\bm{\beta}_j\|_2 .
\end{equation}
The penalty is the group lasso of \citet{yuan2006}, each group being the pair of coefficients $(\beta_{j1},\beta_{j2})$ of variable $j$. Equivalently, it is the multi--response LASSO, available in the \textit{R} package \textsf{glmnet} \citep{friedman2010,simon2013}. A variable is therefore selected or removed as a whole, while the intercept is not penalized. Following \cite{lee2006} and \cite{friedman2010} we will also linearize the vM regression log--likelihood in order to employ the LASSO algorithm available in the \textit{R} package \textsf{glmnet}, and specifically the command \textit{glmnet()}.

\subsection{A proximal Newton--type method}
Define the working response
\begin{equation}\label{eq:z}
\bm{z}_i=\bm{\eta}_i^{(t)}+\frac{\bm{y}_i-\bm{m}_i}{w_i}=\bm{\eta}_i^{(t)}+\frac{\bm{y}_i-A(\kappa_i)\bm{u}_i}{w_i},
\qquad i=1,\dots,n ,
\end{equation}
where $\kappa_i$, $\bm u_i=\bm\eta_i^{(t)}/\kappa_i$ and $\bm m_i=A(\kappa_i)\bm u_i$ are evaluated at the current iterate $\bm B^{(t)}$ and $w_i>0$ are scalar weights (see the remark below).
Expanding the square around $\bm{B}^{(t)}$,
\[
\frac12\sum_{i=1}^n w_i\left\|\bm{z}_i-\bm{B}^\top\bm{x}_i\right\|^2
=\text{const}-\sum_{i=1}^n(\bm{y}_i-\bm{m}_i)^\top\bm{D}^\top\bm{x}_i
+\frac12\sum_{i=1}^n w_i\left\|\bm{D}^\top\bm{x}_i\right\|^2 ,
\]
where $\bm{D}=\bm{B}-\bm{B}^{(t)}$. The weights cancel in the linear term, so the gradient of the model is the exact score whatever $w_i>0$ is used. Writing $\bm S^{(t)}=\bm X^\top(\bm Y-\bm M^{(t)})$ for the $(p+1)\times2$ score matrix at $\bm B^{(t)}$ (the rows of $\bm M^{(t)}$ being the $\bm m_i^\top$) and
\[
\tilde{\bm{\mathcal I}}^{(t)}=\sum_{i=1}^n w_i\,(\bm I_2\otimes\bm x_i\bm x_i^\top)=\bm I_2\otimes\bm X^\top\mathrm{diag}(w_1,\dots,w_n)\bm X ,
\]
the right--hand side equals $\text{const}-\langle\bm S^{(t)},\bm D\rangle+\tfrac12\vect(\bm D)^\top\tilde{\bm{\mathcal I}}^{(t)}\vect(\bm D)$, i.e.\ the second--order expansion of $-\ell$ at $\bm B^{(t)}$ with $\bm W_i$ in \eqref{eq:info} replaced by $w_i\bm I_2$. Therefore
\begin{equation}\label{eq:wls}
\bm{B}^\ast=\argmin_{\bm{B}}\;\tilde Q^{(t)}_\lambda(\bm{B}), \ \ \text{with} \ \ \tilde Q^{(t)}_\lambda(\bm{B}) = \frac{1}{2n}\sum_{i=1}^n w_i\left\|\bm{z}_i-\bm{B}^\top\bm{x}_i\right\|^2 +\lambda\sum_{j=1}^p\|\bm{\beta}_j\|,
\end{equation}
which is the penalized quadratic model of the objective $Q_\lambda$ of \eqref{eq:Q} at $\bm B^{(t)}$ (up to a constant).
The function \textsf{glmnet()} with the argument \texttt{family = "mgaussian"} rescales the observation weights to sum to $n$ and minimizes
$\frac{1}{2\sum_kw_k}\sum_iw_i\|\bm{z}_i-\bm{B}^\top\bm{x}_i\|^2+\lambda_g\sum_j\|\bm{\beta}_j\|$
\citep{friedman2010,simon2013}. Multiplying \eqref{eq:wls} by $n/\sum_kw_k$ shows that the two problems coincide when
\begin{equation}\label{eq:lamg}
\lambda_g=\frac{n\lambda}{\sum_{k=1}^n w_k},
\end{equation}
which is the value of the \textit{lambda} argument of the function \textit{glmnet()}. Without this conversion the effective penalty on $-\ell/n$ would be $\lambda\sum_kw_k^{(t)}/n$, which changes from iteration to iteration.

\begin{remark}[Scalar weight] The function \textit{glmnet()} accepts one scalar weight per observation, so the $2\times2$ blocks $\bm{W}_i$ cannot be passed exactly. Replacing a block Hessian by a scalar multiple of the identity is standard in group--lasso algorithms: \cite{meier2008} use $h_g\bm{I}$ in block coordinate gradient descent for logistic regression, and \cite{yang2015} use $\gamma_k\bm{I}$ with $\gamma_k$ the largest eigenvalue of the block. By Lemma~\ref{lem:eig}, $w_i=\lambda_{\max}(\bm{W}_i)$ is the smallest scalar with $w_i\bm{I}_2\succeq\bm{W}_i$. The scalar weight also keeps every iterate rotation equivariant (Remark~\ref{rem:rot}), since $w_i\bm{I}_2$ commutes with every rotation. Because $\bm{W}_i\preceq\tfrac12\bm{I}_2$ for all $\bm{\eta}_i$ (Lemma~\ref{lem:eig}), the constant choice $w_i\equiv\tfrac12$ would give a global quadratic majorizer in the sense of \citet{bohning1988}, at the cost of slower convergence when $\kappa_i$ is large.
\end{remark}


\begin{proposition}[Step halving is never needed]\label{prop:major}
For all $\bm\eta,\bm\eta_t\in\mathbb R^2$, with $\kappa_t=\|\bm\eta_t\|$, $\bm u_t=\bm\eta_t/\kappa_t$ and $w_t=A(\kappa_t)/\kappa_t$ ($w_t=\tfrac12$ if $\kappa_t=0$),
\[
\log I_0(\|\bm\eta\|)\le\log I_0(\kappa_t)+A(\kappa_t)\,\bm u_t^\top(\bm\eta-\bm\eta_t)+\frac{w_t}{2}\|\bm\eta-\bm\eta_t\|^2 .
\]
Consequently, with $w_i=A(\kappa_i)/\kappa_i$ evaluated at $\bm B^{(t)}$, $Q_\lambda(\bm B)\le\tilde Q^{(t)}_\lambda(\bm B)+\mathrm{const}_t$ for every $\bm B$, with equality at $\bm B=\bm B^{(t)}$, and the full step $\bm B^\ast$ satisfies
\[
Q_\lambda(\bm B^\ast)\le Q_\lambda(\bm B^{(t)})-\frac{1}{2n}\vect(\bm D^\ast)^\top\tilde{\bm{\mathcal I}}^{(t)}\vect(\bm D^\ast).
\]
Hence the step--halving loop of Algorithms~\ref{algo:lasso} and~\ref{algo:alasso} always accepts $\alpha=1$.
\end{proposition}

\begin{proof}
Let $\psi(s)=\log I_0(\sqrt s)$ for $s\ge0$. Then $\psi'(s)=A(\sqrt s)/(2\sqrt s)$, which is decreasing because $(A/\kappa)'=(A'-A/\kappa)/\kappa<0$ by Lemma~\ref{lem:eig}; hence $\psi$ is concave and $\psi(s)\le\psi(s_t)+\psi'(s_t)(s-s_t)$. Take $s=\|\bm\eta\|^2$ and $s_t=\kappa_t^2$, so that $\psi'(s_t)=w_t/2$, and use $\|\bm\eta\|^2-\|\bm\eta_t\|^2=2\bm\eta_t^\top(\bm\eta-\bm\eta_t)+\|\bm\eta-\bm\eta_t\|^2$ and $w_t\bm\eta_t=A(\kappa_t)\bm u_t$. Applying the inequality to every $\bm\eta_i=\bm B^\top\bm x_i$, summing, dividing by $n$ and adding the penalty gives $Q_\lambda\le\tilde Q^{(t)}_\lambda+\mathrm{const}_t$ (compare with the expansion that precedes \eqref{eq:wls}). Finally, $\tilde Q^{(t)}_\lambda$ is a quadratic with Hessian $\tilde{\bm{\mathcal I}}^{(t)}/n$ plus a convex penalty, minimized at $\bm B^\ast$, so $\tilde Q^{(t)}_\lambda(\bm B^{(t)})\ge\tilde Q^{(t)}_\lambda(\bm B^\ast)+\frac1{2n}\vect(\bm D^\ast)^\top\tilde{\bm{\mathcal I}}^{(t)}\vect(\bm D^\ast)$; combining the two inequalities gives the decrease.
\end{proof}
Since $w_i\le\tfrac12$, this majorizer is tighter than the constant choice $w_i\equiv\tfrac12$ of \citet{bohning1988}, which is why the local weights converge faster. The halving loop can still be kept as a safeguard against an inexact inner solution returned by \textsf{glmnet}.

\subsection{Step size, descent and fixed points}
Let $\bm{D}^\ast=\bm{B}^\ast-\bm{B}^{(t)}$. The implemented algorithm tries $\alpha=1,\tfrac12,\tfrac14,\dots$ and sets $\bm{B}^{(t+1)}=\bm{B}^{(t)}+\alpha\bm{D}^\ast$ for the first $\alpha$ with
$Q_\lambda(\bm{B}^{(t+1)})\le Q_\lambda(\bm{B}^{(t)})$, where $Q_\lambda$ is the penalized objective \eqref{eq:Q} and not its model $\tilde Q_\lambda^{(t)}$ (which $\bm B^\ast$ minimizes by construction).

\begin{proposition}\label{prop:descent}
Let $P(\bm{B})=\lambda\sum_{j\ge1}\|\bm{\beta}_j\|$, let $Q_\lambda'(\bm B;\bm D)=\lim_{\alpha\downarrow0}\{Q_\lambda(\bm B+\alpha\bm D)-Q_\lambda(\bm B)\}/\alpha$ denote the directional derivative of \eqref{eq:Q}, and assume that $w_i>0$ for all $i$ and that $\bm X$ has full column rank, so that $\tilde{\bm{\mathcal I}}^{(t)}\succ\bm 0$. Then
\[
Q_\lambda'(\bm{B}^{(t)};\bm{D}^\ast)\le-\frac{1}{n}\vect(\bm{D}^\ast)^\top\tilde{\bm{\mathcal{I}}}^{(t)}\vect(\bm{D}^\ast),
\]
so $\bm{D}^\ast$ is a descent direction unless $\bm{D}^\ast=\bm{0}$, and $\bm{D}^\ast=\bm{0}$ if and only if $\bm{B}^{(t)}$ satisfies the Karush–-Kuhn-–Tucker (KKT) conditions \citep{karush1939,kuhn1951}, i.e. $\bm{B}^{(t)}=\hat{\bm{B}}_\lambda$.
\end{proposition}

\begin{proof}
Since $\bm S^{(t)}$ is the gradient of $\ell$ at $\bm B^{(t)}$, $Q_\lambda'(\bm B^{(t)};\bm D^\ast)=-\frac1n\langle\bm S^{(t)},\bm D^\ast\rangle+P'(\bm B^{(t)};\bm D^\ast)$. Convexity of $P$ gives $P(\bm{B}^{(t)}+\alpha\bm{D}^\ast)\le P(\bm{B}^{(t)})+\alpha\{P(\bm{B}^\ast)-P(\bm{B}^{(t)})\}$ for $\alpha\in[0,1]$, hence $P'(\bm B^{(t)};\bm D^\ast)\le P(\bm{B}^\ast)-P(\bm{B}^{(t)})$. The gradient of the quadratic part of \eqref{eq:wls} at $\bm B^\ast$ is $-\frac1n\{\bm S^{(t)}-\tilde{\bm{\mathcal I}}^{(t)}\bm D^\ast\}$, where $\tilde{\bm{\mathcal{I}}}\bm{D}$ denotes the $(p+1)\times2$ matrix form of $\tilde{\bm{\mathcal{I}}}\vect(\bm{D})$, so optimality of $\bm B^\ast$ gives $\bm{G}:=\frac1n\{\bm{S}^{(t)}-\tilde{\bm{\mathcal{I}}}^{(t)}\bm{D}^\ast\}\in\partial P(\bm{B}^\ast)$. The subgradient inequality $P(\bm B^{(t)})\ge P(\bm B^\ast)+\langle\bm G,\bm B^{(t)}-\bm B^\ast\rangle$ gives $P(\bm{B}^\ast)-P(\bm{B}^{(t)})\le\langle\bm{G},\bm{D}^\ast\rangle$. Combining,
\[
Q_\lambda'(\bm{B}^{(t)};\bm{D}^\ast)\le-\frac1n\langle\bm{S}^{(t)},\bm{D}^\ast\rangle+P(\bm{B}^\ast)-P(\bm{B}^{(t)})
\le-\frac1n\langle\bm{S}^{(t)},\bm{D}^\ast\rangle+\langle\bm G,\bm D^\ast\rangle
=-\frac1n\vect(\bm{D}^\ast)^\top\tilde{\bm{\mathcal{I}}}^{(t)}\vect(\bm{D}^\ast),
\]
which is negative unless $\bm D^\ast=\bm 0$, because $\tilde{\bm{\mathcal I}}^{(t)}\succ\bm 0$.

If $\bm{D}^\ast=\bm{0}$, then $\bm B^\ast=\bm B^{(t)}$ and the optimality condition of \eqref{eq:wls} reads $\bm{0}\in-\frac1n\bm{S}^{(t)}+\partial P(\bm{B}^{(t)})$, which is the KKT condition of \eqref{eq:Q} at $\bm B^{(t)}$. Conversely, if $\bm B^{(t)}$ satisfies the KKT conditions, then $\bm D=\bm 0$ satisfies the optimality condition of \eqref{eq:wls}; that problem is strictly convex because $\tilde{\bm{\mathcal I}}^{(t)}\succ\bm 0$, so its minimizer is unique and $\bm D^\ast=\bm 0$. Finally, $Q_\lambda$ is convex, so its KKT points are exactly its minimizers, and it is strictly convex when $\bm X$ has full column rank, so the minimizer is unique and equals $\hat{\bm B}_\lambda$.
\end{proof}

If $\bm X$ does not have full column rank (in particular when $p+1>n$), $\tilde{\bm{\mathcal I}}^{(t)}$ and $-\nabla^2\ell$ are only positive semi--definite. The bound of Proposition~\ref{prop:descent} still gives $Q_\lambda'(\bm B^{(t)};\bm D^\ast)\le0$, with strict inequality whenever $\bm X\bm D^\ast\neq\bm 0$, and a KKT point is still a minimizer of $Q_\lambda$, but the minimizer of \eqref{eq:Q} (and the glmnet solution of \eqref{eq:wls}) need not be unique.

Proposition~\ref{prop:descent} guarantees that the objective decreases monotonically and that the only fixed point is the penalized MLE. Convergence of the iterates to $\hat{\bm{B}}_\lambda$ follows from the general theory of proximal Newton--type and coordinate gradient descent methods with a positive definite, bounded Hessian approximation and an Armijo line search \citep{tseng2009,lee2014}. Strictly, those results use the sufficient--decrease condition
$Q_\lambda(\bm{B}^{(t)}+\alpha\bm{D}^\ast)\le Q_\lambda(\bm{B}^{(t)})+\sigma\alpha\Delta^{(t)}$, with $\Delta^{(t)}=-\frac{1}{n}\langle\bm{S}^{(t)},\bm{D}^\ast\rangle+P(\bm{B}^\ast)-P(\bm{B}^{(t)})<0$ and $\sigma\in(0,1)$; the code uses the simple-decrease version ($\sigma=0$), and taking a small $\sigma$ such as $10^{-4}$ gives the formal guarantee.

For a given $\lambda$ the iterations stop when
$|Q_\lambda(\bm{B}^{(t+1)})-Q_\lambda(\bm{B}^{(t)})|<\varepsilon_{\text{tol}}\{|Q_\lambda(\bm{B}^{(t+1)})|+\varepsilon_{\text{tol}}\}$, or when no step size in the halving sequence decreases $Q_\lambda$. A stricter alternative is to stop when the KKT conditions hold to a tolerance. This is preferable when the $\kappa_i$ are large, where the model is conservative along the concentration direction and the steps become short before the optimum is reached.

\subsection{The grid of $\lambda$ values and the final estimates}
When all slopes are zero the model reduces to an i.i.d. vM sample, whose MLE is
$\hat{\bm{\beta}}_0=\hat\kappa_0\,\hat{\bm{u}}_0$ with $\hat{\bm{u}}_0=(\bar C,\bar S)^\top/\bar R$, $\bar C=n^{-1}\sum_i\cos\theta_i$, $\bar S=n^{-1}\sum_i\sin\theta_i$,
$\bar R=(\bar C^2+\bar S^2)^{1/2}$, and $\hat\kappa_0$ the solution of $A(\kappa)=\bar R$
\citep{mardia2000}. Let $\bm{B}_0=(\hat{\bm{\beta}}_0,\bm{0},\dots,\bm{0})^\top$. At $\bm{B}_0$ the intercept score is zero and, since $\bm{m}_i=A(\hat\kappa_0)\hat{\bm{u}}_0=(\bar C,\bar S)^\top=\bar{\bm{y}}$ for all $i$,
\[
\bm{s}_j(\bm{B}_0)=\sum_{i=1}^n x_{ij}\left(\bm{y}_i-\bar{\bm{y}}\right),\qquad j=1,\dots,p .
\]
$\bm{B}_0$ is the solution if and only if $\|\bm{s}_j(\bm{B}_0)\|/n\le\lambda$
for all $j$. Hence
\begin{equation}\label{eq:lmax}
\lambda_{\max}=\frac{1}{n}\max_{1\le j\le p}\left\|\sum_{i=1}^n x_{ij}\left(\bm{y}_i-\bar{\bm{y}}\right)\right\|
\end{equation}
is the smallest value of $\lambda$ for which all variables are excluded. Because the variables are standardized, \eqref{eq:lmax} is the largest Euclidean norm of the sample covariances between a variable and $(\cos\theta,\sin\theta)$, and it is invariant to rotations of the circle. Following \citet{friedman2010}, the grid consists of $K$ values equally spaced on the log scale from $\lambda_{\max}$ down to $\lambda_{\min}=\epsilon\lambda_{\max}$,
\[
\lambda_k=\lambda_{\max}\,\epsilon^{(k-1)/(K-1)},\qquad k=1,\dots,K,
\]
with $\epsilon=0.01$ if $n>p$ and $\epsilon=0.05$ otherwise. When $p\ge n$ the unpenalized MLE does not exist (the $\bm{y}_i$ can be interpolated with $\kappa_i\to\infty$), so the path must stop well above zero. The path is computed with warm starts \citep{friedman2007}: the solution at $\lambda_1=\lambda_{\max}$ is $\bm{B}_0$, and the solution at $\lambda_{k-1}$ is the (warm) starting value for $\lambda_k$.

However, if we choose to parallelize the algorithm so as to obtain multiple solutions at different values of $\lambda$, we may do so. In this case we do not have warm starts for the subsequent value of $\lambda$, and the starting values of the regression coefficients are always to equal $\bm{B}_0$ for every value of $\lambda$. This adds more iterations until convergence, and hence more computational cost, for each value of $\lambda$, but the overall computational cost is lower.

Finally, let $\tilde{\bm{\beta}}_j$ denote the final coefficients of the standardized variables. We return them back on the original scale by using
\[
\hat{\bm{\beta}}_j=\frac{\tilde{\bm{\beta}}_j}{s_j}\quad(j=1,\dots,p) \ \ \text{and} \ \
\hat{\bm{\beta}}_0=\tilde{\bm{\beta}}_0-\sum_{j=1}^p\bar{x}_j\hat{\bm{\beta}}_j .
\]

The proximal LASSO vM regression is summarized in Algorithm \ref{algo:lasso} below.

\begin{algorithm}[H]
\caption{\texttt{LASSO vM regression}}
\label{algo:lasso}
\begin{algorithmic}[1]
\State Standardize the variables; set $\bm{X}=[\bm{1},\bm{x}_s]$.
\State Fit the intercept--only model: $\bm{B}\gets\bm{B}_0$.
\State Compute $\lambda_{\max}$ by \eqref{eq:lmax} and the grid $\lambda_1>\dots>\lambda_{K}$.
\For{$k=1,\dots,K$} \Comment{warm start: $\bm{B}$ from $\lambda_{k-1}$}
  \Repeat
    \State $\bm{\eta}_i\gets\bm{B}^\top\bm{x}_i$,\; $\kappa_i\gets\|\bm{\eta}_i\|$,\; $\bm{u}_i\gets\bm{\eta}_i/\kappa_i$,\; $w_i\gets A(\kappa_i)/\kappa_i$
    \State $\bm{z}_i\gets\bm{\eta}_i+\left[\bm{y}_i-A(\kappa_i)\bm{u}_i\right]/w_i$
    \State $\bm{B}^\ast\gets$ \textsf{glmnet}$(\bm{x}_s,\bm{Z},\textit{weights}=\bm{w},\lambda_g=n\lambda_k/\textstyle\sum_iw_i)$ with \textit{mgaussian} family
    \State $\alpha\gets1$; \textbf{while} $Q_{\lambda_k}\bigl(\bm{B}+\alpha(\bm{B}^\ast-\bm{B})\bigr)>Q_{\lambda_k}(\bm{B})$ \textbf{do} $\alpha\gets\alpha/2$
    \State $\bm{B}\gets\bm{B}+\alpha(\bm{B}^\ast-\bm{B})$
  \Until{the relative change in $Q_{\lambda_k}$ is below $\varepsilon_{\text{tol}}$, or no decrease is possible}
  \State Store $\hat{\bm{B}}_{\lambda_k}$ on the original scale and $\ell(\hat{\bm{B}}_{\lambda_k})$.
\EndFor
\end{algorithmic}
\end{algorithm}

\subsection{The adaptive LASSO}\label{sec:alasso}
The LASSO estimator \eqref{eq:Q} applies the same penalty to every variable. For a fixed number of variables this produces biased estimates of the large coefficients and, for a value of $\lambda$ that is optimal for prediction, but it does not select the true model with probability tending to 1  \citep{knight2000,zou2006}. The adaptive LASSO (ALASSO) of \citet{zou2006}, extended to grouped coefficients by \citet{wang2008}, removes this drawback by penalizing each group with its own data-driven weight, so that variables with a large initial effect are penalized lightly and variables with a small initial effect are penalized heavily.

Let $\check{\bm{B}}$ be an initial estimate of $\bm{B}$, computed on the standardized variables. When $n>p$ we use the unpenalized maximum likelihood estimate of the vM regression. When $p\ge n$, an initial estimator that is small for the irrelevant and bounded away from zero for the relevant variables \citep{huang2008} is needed. A LASSO fit is the usual choice in theory, and the ridge vM regression is a practical alternative. As with all oracle results, the convergence is pointwise in $\bm{B}$, and it does not by itself justify standard confidence intervals after selection.

For $\gamma>0$, usually $\gamma=1$, and the adaptive weights are
\begin{equation}\label{eq:adw}
v_j=\frac{1}{\|\check{\bm{\beta}}_j\|^{\gamma}},\qquad j=1,\dots,p .
\end{equation}

Both initial estimators used here (the unpenalized MLE and the ridge fit) give $\check{\bm{\beta}}_j\neq\bm{0}$ with probability one, so the weights are finite. A LASSO initial estimator, by contrast, can return $\check{\bm\beta}_j=\bm 0$; then $v_j=\infty$ and variable $j$ is excluded from the outset. Since the weights depend on $\check{\bm{\beta}}_j$ only through its Euclidean norm, they, and hence the selected model, are invariant to the choice of the zero direction (Remark~\ref{rem:rot}). The ALASSO estimator is
\begin{equation}\label{eq:Qad}
\hat{\bm{B}}^{\text{ad}}_\lambda=\argmin_{\bm{B}}\;-\frac{1}{n}\ell(\bm{B})+\lambda\sum_{j=1}^{p}v_j\|\bm{\beta}_j\|_2 ,
\end{equation}
and setting $v_1=\dots=v_p=1$ recovers \eqref{eq:Q}. The objective remains convex (strictly convex when $\bm X$ has full column rank), and its KKT conditions are those of \eqref{eq:Q} with $\lambda$ replaced by $\lambda v_j$ for the $j$--th variable:
\[
\bm{s}_0(\hat{\bm{B}})=\bm{0},\qquad
\frac{1}{n}\bm{s}_j(\hat{\bm{B}})=\lambda v_j\frac{\hat{\bm{\beta}}_j}{\|\hat{\bm{\beta}}_j\|}\ \text{ if }\hat{\bm{\beta}}_j\neq\bm{0},\qquad
\left\|\frac{1}{n}\bm{s}_j(\hat{\bm{B}})\right\|\le\lambda v_j\ \text{ if }\hat{\bm{\beta}}_j=\bm{0}.
\]
A variable with a large weight therefore needs a correspondingly large score to enter the model. Equivalently, writing $\bm{\beta}_j^\ast=v_j\bm{\beta}_j$ and $x_{ij}^\ast=x_{ij}/v_j$, problem \eqref{eq:Qad} is the group LASSO \eqref{eq:Q} on the rescaled variables $x_{ij}^\ast$, followed by  $\hat{\bm{\beta}}_j=\hat{\bm{\beta}}_j^\ast/v_j$.

The proximal Newton--type algorithm of the previous subsections applies unchanged, because only the penalty is modified. The working response \eqref{eq:z}, the scalar weights $w_i$, the step halving and the warm starts are the same, and the penalty term in the line search becomes $\lambda\sum_j v_j\|\bm{\beta}_j\|$. In the \textit{R} package \textsf{glmnet} the weights are passed as \texttt{penalty.factor} inside the function \textit{glmnet()}. Since the function \textit{glmnet()} rescales the penalty factors to sum to the number of variables $p$, the value passed in place of \eqref{eq:lamg} is \begin{equation}\label{eq:lamgad}
\lambda_g=\frac{n\lambda}{\sum_{k=1}^n w_k}\cdot\frac{1}{p}\sum_{j=1}^p v_j .
\end{equation}
By the same argument that led to \eqref{eq:lmax}, the smallest value of $\lambda$ for which all variables are excluded is
\begin{equation}\label{eq:lmaxad}
\lambda_{\max}^{\text{ad}}=\frac{1}{n}\max_{1\le j\le p}\frac{1}{v_j}\left\|\sum_{i=1}^n x_{ij}\left(\bm{y}_i-\bar{\bm{y}}\right)\right\| ,
\end{equation}
and the grid of $\lambda$ values is formed from $\lambda_{\max}^{\text{ad}}$ exactly as before. When $\lambda$ is selected by $K$--fold cross--validation (CV), the initial estimator and the weights \eqref{eq:adw} are recomputed within each training set, so that the held--out observations do not influence the penalty. The resulting procedure is summarized in Algorithm~\ref{algo:alasso}.

Model \eqref{eq:loglik} is a regular, canonical exponential family in $\bm{\eta}_i$, whose log--likelihood is strictly concave with a bounded score, so the arguments of \citet[Thm.~4]{zou2006} for generalized linear models and of \citet{wang2008} for grouped coefficients carry over. Let $S=\{j:\bm{\beta}^{\star}_j\neq\bm{0}\}$ denote the set of relevant variables, $\hat S=\{j:\hat{\bm{\beta}}_j^{\text{ad}}\neq\bm{0}\}$ its estimate, $\bm\beta_S$ the vector that stacks the intercept $\bm\beta_0$ and the $\bm\beta_j$, $j\in S$, and $\bm{\mathcal{I}}_S$ the corresponding block of the limiting per--observation Fisher information $\bm{\mathcal I}(\bm\beta^\star)$ of Proposition~\ref{prop:vm_asymptotics}.

\begin{proposition}[Oracle property]\label{prop:oracle}
Assume (A0)--(A2) of Proposition~\ref{prop:vm_asymptotics}, that $p$ is fixed, that the initial estimator is $\sqrt{n}$--consistent and that
\[
\sqrt{n}\,\lambda\to0\qquad\text{and}\qquad n^{(1+\gamma)/2}\lambda\to\infty .
\]
Then $\hat{\bm{B}}^{\text{ad}}_\lambda$ has the oracle property \citep{fan2001}:
$P(\hat S=S)\to1$, and
\[
\sqrt{n}\left(\hat{\bm{\beta}}_S^{\text{ad}}-\bm{\beta}^{\star}_S\right)\xrightarrow{d}N\left(\bm{0},\bm{\mathcal{I}}_S^{-1}\right),
\]
so that the relevant coefficients are estimated as efficiently as if $S$ were known in advance.
\end{proposition}

\begin{proof}[Sketch of proof]
Put $\lambda_n=n\lambda$, so that $n$ times \eqref{eq:Qad} is $-\ell(\bm B)+\lambda_n\sum_jv_j\|\bm\beta_j\|$ and the two rate conditions read $\lambda_n/\sqrt n\to0$ and $\lambda_n n^{(\gamma-1)/2}\to\infty$, as in \citet[Thm.~4]{zou2006}. Write $\bm\beta=\bm\beta^\star+\bm u/\sqrt n$ and
\[
V_n(\bm u)=-\{\ell(\bm\beta^\star+\bm u/\sqrt n)-\ell(\bm\beta^\star)\}+\lambda_n\sum_{j=1}^p v_j\bigl(\|\bm\beta^\star_j+\bm u_j/\sqrt n\|-\|\bm\beta^\star_j\|\bigr),
\]
which is convex in $\bm u$ and minimized at $\hat{\bm u}=\sqrt n(\hat{\bm\beta}^{\text{ad}}-\bm\beta^\star)$. By a Taylor expansion and Proposition~\ref{prop:vm_asymptotics}, the first term equals $-\bm u^\top\bm s_n(\bm\beta^\star)/\sqrt n+\tfrac12\bm u^\top\bm{\mathcal I}(\bm\beta^\star)\bm u+o_p(1)$, with $\bm s_n(\bm\beta^\star)/\sqrt n\xrightarrow{d}\bm\zeta\sim N(\bm 0,\bm{\mathcal I}(\bm\beta^\star))$. For $j\in S$, $v_j\to\|\bm\beta^\star_j\|^{-\gamma}$ in probability and $\sqrt n(\|\bm\beta^\star_j+\bm u_j/\sqrt n\|-\|\bm\beta^\star_j\|)\to\bm u_j^\top\bm\beta^\star_j/\|\bm\beta^\star_j\|$, so the penalty terms are $O_p(\lambda_n/\sqrt n)\to0$. For $j\notin S$, $\sqrt n\|\check{\bm\beta}_j\|=O_p(1)$ and the penalty term is $\lambda_n n^{(\gamma-1)/2}\|\bm u_j\|/(\sqrt n\|\check{\bm\beta}_j\|)^\gamma\to\infty$ unless $\bm u_j=\bm 0$. Hence $V_n$ converges to $V(\bm u)=-\bm u_S^\top\bm\zeta_S+\tfrac12\bm u_S^\top\bm{\mathcal I}_S\bm u_S$ if $\bm u_j=\bm 0$ for all $j\notin S$, and to $+\infty$ otherwise. Since the $V_n$ are convex and $V$ has a unique minimizer, the argmin theorem for convex processes \citep{knight2000} gives $\hat{\bm u}_S\xrightarrow{d}\bm{\mathcal I}_S^{-1}\bm\zeta_S\sim N(\bm 0,\bm{\mathcal I}_S^{-1})$ and $\hat{\bm u}_j\to\bm 0$ for $j\notin S$; the first statement gives $P(S\subseteq\hat S)\to1$. For $j\notin S$, if $\hat{\bm\beta}^{\text{ad}}_j\neq\bm 0$ the KKT conditions give $\|\bm s_j(\hat{\bm B})\|/\sqrt n=\lambda_n v_j/\sqrt n=\lambda_n n^{(\gamma-1)/2}/(\sqrt n\|\check{\bm\beta}_j\|)^\gamma\to\infty$, whereas $\bm s_j(\hat{\bm B})/\sqrt n=O_p(1)$ by the expansion above; hence $P(j\in\hat S)\to0$ and $P(\hat S=S)\to1$.
\end{proof}

The unpenalized maximum likelihood estimator satisfies the condition on the initial estimator by Proposition~\ref{prop:vm_asymptotics}. The ridge initial estimator used when $p\ge n$ is not covered by Proposition~\ref{prop:oracle}, which assumes $p$ fixed. Algorithm \ref{algo:alasso} contains the pseudocode of ALASSO.

\begin{algorithm}[H]
\caption{\texttt{ALASSO vM regression}}
\label{algo:alasso}
\begin{algorithmic}[1]
\State Standardize the variables; set $\bm{X}=[\bm{1},\bm{x}_s]$.
\State Compute the initial estimate $\check{\bm{B}}$ (vM regression $n>p$, ridge vM regression otherwise) and the weights $v_j$ by \eqref{eq:adw}.
\State Fit the intercept--only model: $\bm{B}\gets\bm{B}_0$.
\State Compute $\lambda_{\max}^{\text{ad}}$ by \eqref{eq:lmaxad} and the grid $\lambda_1>\dots>\lambda_{K}$.
\For{$k=1,\dots,K$} \Comment{warm start: $\bm{B}$ from $\lambda_{k-1}$}
  \Repeat
    \State $\bm{\eta}_i\gets\bm{B}^\top\bm{x}_i$,\; $\kappa_i\gets\|\bm{\eta}_i\|$,\; $\bm{u}_i\gets\bm{\eta}_i/\kappa_i$,\; $w_i\gets A(\kappa_i)/\kappa_i$
    \State $\bm{z}_i\gets\bm{\eta}_i+\left[\bm{y}_i-A(\kappa_i)\bm{u}_i\right]/w_i$
    \State $\bm{B}^\ast\gets$ \textsf{glmnet}$(\bm{x}_s,\bm{Z},\text{weights}=\bm{w},\text{penalty.factor}=\bm{v},\lambda_g)$ with $\lambda_g$ given by \eqref{eq:lamgad}
    \State $\alpha\gets1$; \textbf{while} the objective of \eqref{eq:Qad} at $\bm{B}+\alpha(\bm{B}^\ast-\bm{B})$ exceeds its value at $\bm{B}$ \textbf{do} $\alpha\gets\alpha/2$
    \State $\bm{B}\gets\bm{B}+\alpha(\bm{B}^\ast-\bm{B})$
  \Until{the relative change in the objective is below $\varepsilon_{\text{tol}}$, or no decrease is possible}
  \State Store $\hat{\bm{B}}^{\text{ad}}_{\lambda_k}$ on the original scale and $\ell(\hat{\bm{B}}^{\text{ad}}_{\lambda_k})$.
\EndFor
\end{algorithmic}
\end{algorithm}

\section{The circular $\gamma$--OMP algorithm}
The $\gamma$--OMP algorithm \citep{tsagris2022b} is a generalized version of the conventional Orthogonal Matching Pursuit (OMP) algorithm. It is an iterative greedy search procedure which can effectively select an optimally predictive subset of coefficients/variables. In this section we aim to adapt $\gamma$--OMP and introduce the circular $\gamma$--OMP variable selection algorithm utilizing the vM regression. The pseudocode of this algorithm is given in Algorithm \ref{algo:gomp}.

\subsection{The fitted model at each step}
Let $\mathcal S\subseteq\{1,\dots,p\}$ be the current set of selected variables. The model with the variables in $\mathcal S$ uses the $n\times(|\mathcal S|+1)$ design matrix $\bm X_{\mathcal S}$ (consisting of a column of ones while the remaining columns are the standardized candidate variables $\bm x_j$, $j\in\mathcal S$) and the $(|\mathcal S|+1)\times 2$ coefficient matrix $\bm B_{\mathcal S}$. For simplicity, in order to avoid any confusion in the rest of this Section the same notation shall be kept: $x_{ij}$, $\bm x_j$ and $\bm X_{\mathcal S}$ are refereed to the standardized variables.

For a given subset $\mathcal S$, the coefficient matrix is estimated by maximizing the log--likelihood (\ref{eq:loglik}),
\[
\widehat{\bm B}_{\mathcal S}=\arg\max_{\bm B_{\mathcal S}}\ \ell(\bm B_{\mathcal S}),
\]
using the Newton--Raphson algorithm with the gradient and the Hessian matrix of the previous subsection (with $\bm X$ replaced by $\bm X_{\mathcal S}$). Given a candidate subset $\mathcal S$, for every observation, the model output, for $\bm x_{i,\mathcal S}^\top$ (i.e  the $i$--th row of $\bm X_{\mathcal S}$), provides the fitted values,
\[
\widehat{\bm\eta}_i=\widehat{\bm B}_{\mathcal S}^\top\bm x_{i,\mathcal S},\qquad
\widehat\kappa_i=\|\widehat{\bm\eta}_i\|,\qquad
\widehat{\bm u}_i=\frac{\widehat{\bm\eta}_i}{\widehat\kappa_i}=(\cos\widehat\mu_i,\sin\widehat\mu_i)^\top,
\]
and the maximized log--likelihood $\widehat\ell_{\mathcal S}=\ell(\widehat{\bm B}_{\mathcal S})$. The vector $\widehat{\bm u}_i$ corresponds to the predicted direction (a unit vector, equivalent to the predicted angle $\widehat\mu_i$). After every fit, the  \textit{score residual} of the $i$--th observation  are defined as:
\[
\bm r_i=\bm y_i-\widehat{\bm m}_i=\bm y_i-A(\widehat\kappa_i)\,\widehat{\bm u}_i\in\mathbb R^2,\qquad
\bm{\mathcal R}=(\bm r_1,\dots,\bm r_n)^\top\in\mathbb R^{n\times 2},
\]
where
$\widehat{\bm m}_i=A(\widehat\kappa_i)\,\widehat{\bm u}_i$, and $A(\kappa)=\frac{I_1(\kappa)}{I_0(\kappa)}$.

For $\mathcal S=\emptyset$ the model contains only the intercept, i.e. $\bm\eta_i\equiv\bm\eta$ is constant and $\bm y_i$ are i.i.d. vM observations. The maximum likelihood estimates are $\widehat{\bm u}=\bar{\bm y}/\|\bar{\bm y}\|$ and $\widehat\kappa$ solving $A(\widehat\kappa)=\bar R=\|\bar{\bm y}\|$, so that
$\widehat{\bm m}_i=A(\widehat\kappa)\widehat{\bm u}=\bar{\bm y}$ for all $i$, and
\[
\widehat\ell_{\emptyset}=n\left\{\widehat\kappa\bar R-\log I_0(\widehat\kappa)-\log(2\pi)\right\}.
\]
In the first step ($\mathcal S=\emptyset$) the residuals may be $\bm r_i=\bm y_i-\bar{\bm y}$, i.e. the centered response.


\subsection{Association measure and choice of the candidate}
Considering the conventional  OMP approach, the candidate selected feature, should be the one that is most correlated with the   comprehending  residual. However, using the $\gamma$--OMP algorithm, since here the  score residual is a two--dimensional vector, for every variable $j\notin\mathcal S$ the computation of a vector is needed, which is basically the  inner products of $\bm x_j$  , with the two columns of $\bm{\mathcal R}$,
\[
\bm s_j=\sum_{i=1}^n\bm x_{ij}\,\bm r_i=\bm{\mathcal R}^\top\bm x_j\in\mathbb R^2 ,
\]
and the association of variable $j$ with the residuals is its squared Euclidean norm,
\[
g_j=\|\bm s_j\|^2=\big(\bm x_j^\top\bm r^{(1)}\big)^2+\big(\bm x_j^\top\bm r^{(2)}\big)^2,\qquad j\notin\mathcal S,
\]
where $\bm r^{(1)},\bm r^{(2)}$ are the columns of $\bm{\mathcal R}$. Because $\bm x_j$ has zero mean and unit variance and the residuals sum to zero, $\bm s_j$ is proportional to the sample covariance between the $j$--th variable and the residual vector, so $g_j$ is a squared (multivariate) covariance. The measure has a simple likelihood interpretation. If the $j$--th variable is added to the current model with coefficient vector $\bm\beta_j\in\mathbb R^2$, then by considering the expression in \eqref{eq:vm_score_info} the score of $\bm\beta_j$ evaluated at the current fit and at $\bm\beta_j=\bm 0$ is
\[
\left.\frac{\partial\ell}{\partial\bm\beta_j}\right|_{(\widehat{\bm B}_{\mathcal S},\,\bm 0)}=\sum_{i=1}^n\tilde x_{ij}\left(\bm y_i-\widehat{\bm m}_i\right)=\bm s_j ,
\]
so $g_j$ is the squared norm of the score of the new coefficients, and the candidate with the largest $g_j$ is the one for which the log--likelihood increases most steeply when its coefficients move away from zero. The selected candidate is
\[
j^*=\arg\max_{j\notin\mathcal S}g_j .
\]
It is worth stretching the fact that no model has to be fitted in order to rank the candidates: only $p-|\mathcal S|$ inner products with the two columns of $\bm{\mathcal R}$ are needed (cost $O(n\,p)$), whereas  in a classical forward selection algorithm would fit $p-|\mathcal S|$ models at each step. The model is refitted only once for every variable that is actually included.

\subsection{Guarding against collinearity: the QR step}
In least--squares OMP the residual is orthogonal to the column space of $\bm X_{\mathcal S}$, hence any candidate lying in that space has $g_j=0$ and can never be selected. Because the vM regression uses the canonical link, the same holds here at the exact MLE: the score equations \eqref{eq:vm_score_info} read $\bm X_{\mathcal S}^\top\bm{\mathcal R}=\bm 0$, so a candidate in $\mathrm{span}(\bm X_{\mathcal S})$ has $g_j=0$. In practice, however, (i) the MLE is computed only to a tolerance, so $\bm X_{\mathcal S}^\top\bm{\mathcal R}$ is only approximately zero, and (ii) a candidate that is almost, but not exactly, a linear combination of the selected variables has a small but non--zero $g_j$, which can still be the largest when the remaining signal is weak. Such a candidate can therefore still be selected. Adding it would make $\bm X_{\mathcal S\cup\{j\}}$ (nearly) rank--deficient, the Fisher information would become singular, and the fit would fail or return non--finite estimates. The permutation test of $\bm x_j$ given $\bm X_{\mathcal S}$ would also be meaningless, because $\bm x_j$ carries no information beyond $\bm X_{\mathcal S}$.

To address this issue we first compute the QR decomposition $\bm X_{\mathcal S}=\bm Q_{\mathcal S}\bm U_{\mathcal S}$, where $\bm Q_{\mathcal S}\in\mathbb R^{n\times(|\mathcal S|+1)}$ has orthonormal columns and $\bm U_{\mathcal S}$ is upper triangular. The residual of candidate variable $j$ after projecting it onto the column space of $\bm X_{\mathcal S}$ is
\[
\bm v_j=\left(\bm I_n-\bm Q_{\mathcal S}\bm Q_{\mathcal S}^\top\right)\bm x_j .
\]
Since $\bm x_j$ has zero mean and $\|\bm x_j\|^2=n-1$,
\[
\frac{\|\bm v_j\|^2}{n-1}=1-R^2_{j\mid\mathcal S}=\frac{1}{\mathrm{VIF}_{j\mid\mathcal S}},
\]
where $R^2_{j\mid\mathcal S}$ is the coefficient of determination from regressing $\bm x_j$ on $\bm X_{\mathcal S}$. The candidate variable are visited in decreasing order of $g_j$, considering only those with $g_j>0$, and the first variable with $\|\bm v_j\|^2/(n-1)>\delta$, where $\delta=10^{-6}$, is selected as $j^*$. In other words, a variable is rejected if $R^2_{j\mid\mathcal S}\ge 1-10^{-6}$, which is equivalent to a variance inflation factor of at least $10^{6}$.

Using the QR decomposition rather than solving the normal equations $\left(\bm X_{\mathcal S}^\top\bm X_{\mathcal S}\right)^{-1}\bm X_{\mathcal S}^\top\bm x_j$ has two advantages. First, it avoids forming a cross--product matrix that may be ill--conditioned, since the condition number of $\bm X_{\mathcal S}^\top\bm X_{\mathcal S}$ is the square of that of $\bm X_{\mathcal S}$. Second, it is cheap: the decomposition is computed once per step, at a cost of $O\{n(|\mathcal S|+1)^2\}$, and each candidate then costs only $O\left(n(|\mathcal S|+1)\right)$. In practice the top--ranked candidate usually passes, so only one or a few residuals are computed.

If $\mathcal S\subseteq\mathcal S'$, then $\mathrm{span}(\bm X_{\mathcal S})\subseteq\mathrm{span}(\bm X_{\mathcal S'})$. The norm of a projection residual cannot increase when the subspace is enlarged, hence
\[
\left\|\left(\bm I_n-\bm P_{\mathcal S'}\right)\bm x_j\right\|\le
\left\|\left(\bm I_n-\bm P_{\mathcal S}\right)\bm x_j\right\| ,
\]
where $\bm P_{\mathcal S}=\bm Q_{\mathcal S}\bm Q_{\mathcal S}^\top$. A candidate variable that fails the tolerance at one step would fail it at every later step too, so it is removed from the candidate set permanently.

\subsection{Stopping rule: permutation test for the candidate}
At each step the candidate variable $j^*$ is included in the model only if it is statistically significant. Let the null hypothesis defined as
\[
H_0:\ \bm\beta_{j^*}=\bm 0\quad(\text{both components}),
\]
i.e. that, given the variables already in $\mathcal S$, the new variable does not affect the angle. The test statistic been considered is  the difference of the maximized log--likelihoods,
\[
T=\widehat\ell_{\mathcal S\cup\{j^*\}}-\widehat\ell_{\mathcal S}=\tfrac12\,\mathrm{LRT} .
\]
Asymptotically, it can been shown that $2T\sim\chi^2_2$ \citep{vandervaart1998}, since two parameters are added (one for each column of $\bm B$). Nevertheless, in order to avoid relying on this approximation especially in cases where deviation from the true distribution might exist, the null distribution of $T$ will be approximated by permutations.

Under $H_0$, when $\mathcal S=\emptyset$, since  the angles do not depend on the variable and are i.i.d., the rows of $\bm Y$ are exchangeable. For $b=1,\dots,L$ a random permutation $\pi_b$ of $\{1,\dots,n\}$ is drawn, $\bm Y^{(b)}=(\bm y_{\pi_b(1)},\dots,\bm y_{\pi_b(n)})^\top$, the model with the variable $j^*$ is refitted to $\bm Y^{(b)}$ and
\[
T^{(b)}=\widehat\ell_{\{j^*\}}(\bm Y^{(b)})-\widehat\ell_{\emptyset} .
\]
The null log--likelihood $\widehat\ell_\emptyset$ is the same for all permutations, since it depends only on the set of observations and not on their order,
and therefore it is not recomputed.

\subsubsection{Next candidates ($\mathcal S\neq\emptyset$)}
We permute the residuals of the model that does not contain $j^*$ (the reduced model), and rebuild the response around the reduced fit. More specifically, for each observation, let $\widehat\mu_i=\mathrm{atan2}(\widehat\eta_{i2},\widehat\eta_{i1})$ be the predicted angle of the reduced model, and we define the angular residual as:
\[
\epsilon_i=\theta_i-\widehat\mu_i\ (\mathrm{mod}\ 2\pi),\qquad
\bm e_i=(\cos\epsilon_i,\sin\epsilon_i)^\top=\bm R(\widehat\mu_i)^\top\bm y_i ,\qquad
\bm R(\alpha)=\begin{pmatrix}\cos\alpha&-\sin\alpha\\ \sin\alpha&\cos\alpha\end{pmatrix}.
\]
Thus $\bm e_i$ is $\bm y_i$ expressed in the coordinate system whose first axis is the predicted direction $\widehat{\bm u}_i$: its first coordinate is $\bm y_i^\top\widehat{\bm u}_i=\cos\epsilon_i$ and its second one is $y_{i2}\widehat u_{i1}-y_{i1}\widehat u_{i2}=\sin\epsilon_i$. For $b=1,\dots,L$ a random permutation $\pi_b$ is drawn and a new response is constructed,
\[
\bm y_i^{(b)}=\bm R(\widehat\mu_i)\,\bm e_{\pi_b(i)}=\big(\cos(\widehat\mu_i+\epsilon_{\pi_b(i)}),\ \sin(\widehat\mu_i+\epsilon_{\pi_b(i)})\big)^\top ,
\]
that is, the angle predicted by the reduced model plus an angular residual that is randomly reassigned. Finally, both the reduced and the full models are refitted to $\bm Y^{(b)}$ and
\[
T^{(b)}=\widehat\ell_{\mathcal S\cup\{j^*\}}(\bm Y^{(b)})-\widehat\ell_{\mathcal S}(\bm Y^{(b)}) .
\]

In both cases the permutations--based $p$--value is computed as:
\[
p\text{--value}=\frac{1+\#\{b:\ T^{(b)}\ge T\}}{L+1}.
\]
The observed statistic is counted as one of the permutations, so that $p$--value is never zero. For $\mathcal S=\emptyset$ and a variable fixed in advance, the test is then exact for any $L$, because the rows of $\bm Y$ are exchangeable under $H_0$. For $\mathcal S\neq\emptyset$ the residual permutation scheme is only approximate, since the angular residuals $\epsilon_i$ are not exactly exchangeable when the $\kappa_i$ differ. In both cases $j^\ast$ is chosen as the maximizer of $g_j$ before it is tested, so the test is not exact conditionally on this selection and tends to be anti--conservative (see the simulation study). Its smallest possible value is $1/(L+1)$, hence $L$ must be larger than $1/\alpha-1$ in order to be able to reject the null at level $\alpha$ (in practice, a few hundred permutations). If $p\text{--value}<\alpha$ the candidate $j^*$ is included in $\mathcal S$. Otherwise the algorithm stops and the rejected candidate is not included. 


\begin{proposition}[An exact first--step permutation test]\label{prop:reselect}
Let $\mathcal S=\emptyset$ and suppose the global null hypothesis holds: $\bm y_1,\dots,\bm y_n$ are i.i.d.\ and independent of $\bm X$. For a data set $\bm Y$ let $j^\ast(\bm Y)=\arg\max_jg_j(\bm Y)$, $T_j(\bm Y)=\widehat\ell_{\{j\}}(\bm Y)-\widehat\ell_\emptyset$ and $M(\bm Y)=T_{j^\ast(\bm Y)}(\bm Y)$. If the permuted statistics are computed as $T^{(b)}=M(\bm Y^{(b)})$, that is, with the candidate re--selected in every permuted data set, then
\[
P\bigl(p\text{--value}\le\alpha\bigr)\le\alpha\qquad\text{for every }\alpha\in(0,1)\text{ and every }L .
\]
The computational cost is the same as that of the current test: one model fit per permutation, plus $O(np)$ operations to recompute the $g_j$.
\end{proposition}

\begin{proof}
Let $\pi_0$ be the identity, let $\pi_1,\dots,\pi_L$ be the random permutations, and let $\sigma$ be a further uniform permutation independent of everything. Under the null hypothesis $\bm Y_\sigma$ has the same distribution as $\bm Y$ given $\bm X$, so $\bigl(M(\bm Y_{\pi_0}),\dots,M(\bm Y_{\pi_L})\bigr)$ has the same distribution as $\bigl(M(\bm Y_{\sigma\circ\pi_0}),\dots,M(\bm Y_{\sigma\circ\pi_L})\bigr)$. The permutations $\sigma\circ\pi_b$, $b=0,\dots,L$, are i.i.d.\ uniform, so these $L+1$ values are exchangeable, and the rank of the observed value $M(\bm Y)$ among them is uniform (ties only make the $p$--value larger). Hence $P\bigl(1+\#\{b:T^{(b)}\ge T\}\le k\bigr)\le k/(L+1)$, which gives the claim. In the current test the permuted statistics are $T_{j^\ast(\bm Y)}(\bm Y^{(b)})$ rather than $M(\bm Y^{(b)})$, so the observed and permuted values are not computed by the same function and the argument fails.
\end{proof}

\subsection{Choosing the model size with the extended BIC}
The forward procedure produces a nested path of models $\emptyset=\mathcal S_0\subset\mathcal S_1\subset\cdots\subset\mathcal S_K$, with $|\mathcal S_k|=k$, and each $\mathcal S_k$ has maximized log--likelihood $\widehat\ell_{\mathcal S_k}$. For $k=0$ this is the log--likelihood $\widehat\ell_\emptyset$ of the intercept--only model, and for $k\ge 1$ it is the log--likelihood (\ref{eq:loglik}) of the vM regression, so all values are on the same scale. The extended BIC (eBIC) of \cite{chen2012} for generalized linear models is
\[
\mathrm{eBIC}_\gamma(\mathcal S_k)=-2\widehat\ell_{\mathcal S_k}+\nu_k\log n+2\gamma\log\binom{p^\ast}{k},
\qquad 0\le\gamma\le 1 ,
\]
where $p^\ast$ is the number of non--constant candidate variables. Each variable enters the vM regression through the two coefficients $\bm\beta_j=(\beta_{j1},\beta_{j2})^\top$, hence $\nu_k=2k$. The two intercept coefficients appear in every model and cancel out of the comparison. The extra term $2\gamma\log\binom{p^\ast}{k}$ penalizes the size of the model space being searched, which the ordinary BIC ignores and which matters when $p$ is large.

\cite{chen2012} showed that, when $p=O(n^{\tau})$, the eBIC is selection consistent provided that $\gamma>1-1/(2\tau)$. Taking $\tau=\log p^\ast/\log n$ gives the bound $1-\log n/(2\log p^\ast)$, and we set
\[
\gamma=\min\left\{1,\ \max\left\{0,\ 1-\frac{\log n}{2\log p^\ast}+0.05\right\}\right\},
\]
where the margin $0.05$ makes the inequality strict. When $p^\ast\le\sqrt{n}$ the bound is non--positive, so $\gamma\le0.05$; $\gamma=0$, and the criterion reduces to the ordinary BIC, when the bound is at most $-0.05$, i.e.\ when $p^\ast\le n^{1/2.1}$ (for example, $n=500$ and $p^\ast=22\le\sqrt{500}$ give $\gamma\approx0.045$). The eBIC is evaluated only along the forward path and not over all $2^{p^\ast}$ subsets. The selected model is $\mathcal S_{\widehat k}$, where
\[
\widehat k=\argmin_{0\le k\le K}\ \mathrm{eBIC}_\gamma(\mathcal S_k).
\]
Since the path $\mathcal S_0,\ldots,\mathcal S_K$ has already been stopped by the permutation test at level $\alpha$, the eBIC acts as a second, usually stricter, criterion. It can only choose the permutation--based model or a sub--model of it, i.e. $\widehat k\le K$.

\subsection{Theoretical guarantees}\label{sec:omp-theory}
Let $\ell(\bm B)$ be a log--likelihood, or more generally the negative of an M-estimation loss, whose parameter has one block $\bm b_j$ for each variable $j$; the block has one entry per linear variable of a multivariate model. A generalized OMP step selects the variable whose score block is largest, $j^\ast=\arg\max_{j\notin S}\|\nabla_{\bm b_j}\ell(\hat{\bm B}_S)\|_2$, and then refits the model on $S\cup\{j^\ast\}$. For a generalized linear model with canonical link, $\nabla_{\bm b_j}\ell=\bm x_j^\top\bm R$, where $\bm R$ is the matrix of score residuals. Selecting by the inner product with the residuals is thus selecting by the gradient.

Two conditions over (group--)sparse directions $\bm\Delta$ underlie all of these results. The first is restricted strong convexity (RSC), $-\bm\Delta^\top\nabla^2\ell\,\bm\Delta\ge m_s\|\bm\Delta\|_2^2$; the second is restricted smoothness (RSM), $-\bm\Delta^\top\nabla^2\ell\,\bm\Delta\le M_s\|\bm\Delta\|_2^2$. Together they generalize the restricted eigenvalue condition of the linear model \citep{negahban2012}. In the linear model, \citet{daskempe2018} showed that the $R^2$ of a subset is weakly submodular. Its submodularity ratio $\gamma$ is bounded below by the smallest $2k$-sparse eigenvalue of the covariance matrix, and greedy selection achieves a $(1-e^{-\gamma})$-approximation to the best subset of size $k$. \cite{elenberg2018} extended this result to arbitrary likelihoods. They showed that under RSC the set function $f(S)=\max_{\mathrm{supp}(\bm B)\subseteq S}\ell(\bm B)-\ell(\bm 0)$ (here, with an unpenalized intercept, $\ell(\bm 0)$ is replaced by $\widehat\ell_\emptyset$) is weakly submodular with $\gamma\ge m_{2k}/M_{k+1}$, and that OMP and forward selection satisfy $f(\hat S_k)\ge(1-e^{-m_{2k}/M_{k+1}})\max_{|S|\le k}f(S)$. This covers generalized linear models, and general M--estimators. \citet{khanna2017} showed that the same multiplicative guarantees hold for stochastic and distributed approximations of greedy selection, which matters when $p$ is large. \citet{somani2018} complemented the approximation result with support recovery and prediction error bounds, together with matching lower bounds. These hold under a minimum-signal condition, provided OMP runs for $O(s^\ast\tilde\kappa\log\tilde\kappa)$ steps, where $\tilde\kappa=M/m$ is the restricted condition number and $s^\ast$ the number of active variables.
Exact recovery in exactly $s^\ast$ steps requires, as in the linear case, an irrepresentability--type condition \citep{zhang2009}. All of these arguments extend to grouped coefficients and multivariate responses \citep{lozano2011}.

With $\bm\eta_i=\bm B^\top\bm x_i$, $\kappa_i=\|\bm\eta_i\|$ and $A=I_1/I_0$, the log-likelihood $\ell(\bm B)=\sum_i[\bm\eta_i^\top\bm y_i-\log I_0(\kappa_i)]$ is concave.
The eigenvalues of the Hessian of $\log I_0(\|\bm\eta\|)$ are $A'(\kappa)$ and $A(\kappa)/\kappa$; both lie in $(0,1/2]$ and decrease in $\kappa$ \citep{amos1974}.
Hence, whenever $\max_i\kappa_i\le\kappa_{\max}$, $A'(\kappa_{\max})(\bm I_2\otimes\bm X^\top\bm X)\preceq-\nabla^2\ell\preceq\tfrac12(\bm I_2\otimes\bm X^\top\bm X)$.
It follows that $m_s=A'(\kappa_{\max})\,n\rho_-(s)$ and $M_s=n\rho_+(s)/2$, where $\rho_\pm(s)$ are the extreme $s$--sparse eigenvalues of $\bm X^\top\bm X/n$, and that $\tilde\kappa\approx\kappa_{\max}^2\rho_+/\rho_-$. Highly concentrated responses therefore weaken the guarantees.

\subsection{Computational details}

\begin{itemize}
\item Each step requires one maximum likelihood fit for the included variable, $p-|\mathcal S|$ inner products of the standardized variables with the two residual columns, and the permutation test, which dominates the computing time ($L$ fits for the first candidate and $2L$ fits for the next ones). The number of fits does not depend on $p$, which makes the algorithm suitable when the number of variables is large.
\item To enhance the computational cost we may also perform parallel computations during the vM regression fitting, but mainly to address the computationally heavy burden of the computation of the permutation--based $p$--values.
\item The computational cost of the permutation testing increases with increasing set of selected variables $S$. To further address this we may use a variant of the sequential $p$--values algorithm of \cite{besag1991}. Instead of $L$ permutations, perform 199 and compute number of times the values of the permuted log--likelihood ratio test statistics exceeds the value of the observed test statistic. If this number is zero, report a $p$--value equal to 1/200\footnote{With $L=499$, the probability that the permuted log--likelihood ratio test values exceed the observed log--likelihood ratio test values 25 times is practically 0, while if $L=999$, the probability is at the order of $10^{-12}$.}, or if this number is at least $\alpha(L+1)$ report that $p$--value, otherwise perform the remaining $L-199$ permutations and compute the $p$--value.
\item For large $\kappa$, $I_0(\kappa)$ overflows. For this reason all computations use the exponentially scaled Bessel functions $\tilde I_\nu(\kappa)=e^{-\kappa}I_\nu(\kappa)$, so that $\log I_0(\kappa)=\log\tilde I_0(\kappa)+\kappa$ and $A(\kappa)=\tilde I_1(\kappa)/\tilde I_0(\kappa)$.
\item Following Remark~\ref{rem:rot}, a rotation $\bm y_i\mapsto\bm R\bm y_i$ of the response gives $\widehat{\bm B}\mapsto\widehat{\bm B}\bm R^\top$, $\widehat\kappa_i$ unchanged, $\widehat{\bm u}_i\mapsto\bm R\widehat{\bm u}_i$ and $\widehat\ell_{\mathcal S}$ unchanged. Hence $\bm r_i\mapsto\bm R\bm r_i$ and $\bm s_j=\sum_i\tilde x_{ij}\bm r_i\mapsto\bm R\bm s_j$, so $g_j=\|\bm s_j\|^2$ does not change. The statistic $T$ does not change either, and the angular residuals $\epsilon_i=\theta_i-\widehat\mu_i$ are unaffected (both angles are shifted by the same amount), so with the same permutations the $p$--values are identical. Therefore the whole selection path is invariant to the choice of the zero direction of the circle.
\end{itemize}

\begin{algorithm}[!ht]
\caption{\texttt{$\gamma$-OMP for vM regression }}
\label{algo:gomp}
\begin{algorithmic}[1]
\Require Angles $\theta_1,\dots,\theta_n$ (or $\bm Y$), variables $\bm X\in\mathbb R^{n\times p}$, significance level $\alpha$, number of permutations $L$, collinearity tolerance $\delta$ (default $10^{-6}$), indicator \texttt{ebic} for the use of the eBIC.
\Ensure Selected set $\mathcal S$, log--likelihood path $\widehat\ell_{\mathcal S_k}$, $p$--values, final model $\widehat{\bm B}_{\mathcal S}$; if \texttt{ebic} is true, also the eBIC values and the eBIC--selected set $\mathcal S_{\widehat k}$.
\State \textbf{Pre--processing:} $\bm y_i\gets(\cos\theta_i,\sin\theta_i)^\top$; standardize the variables to obtain $\tilde{\bm x}_1,\dots,\tilde{\bm x}_p$; set the candidate set $\mathcal C$ to the non--constant variables and $p^\ast\gets|\mathcal C|$.
\State \textbf{Initialisation:} $\mathcal S\gets\emptyset$. Fit the intercept-only model and set
$\bm r_i\gets\bm y_i-\bar{\bm y}$, \quad $\widehat\ell_\emptyset\gets n\{\widehat\kappa\bar R-\log I_0(\widehat\kappa)-\log 2\pi\}$.
\State \textbf{First candidate:} $g_j\gets\|\bm{\mathcal R}^\top\tilde{\bm x}_j\|^2$ for $j\in\mathcal C$; \; $j^*\gets\arg\max_{j\in\mathcal C} g_j$.
\State Compute $\widehat p$ with the permutation test of the rows of $\bm Y$.
\While{$\widehat p<\alpha$ \textbf{and} $|\mathcal S|<\min(p-1,\,n-2)$}
  \State $\mathcal S\gets\mathcal S\cup\{j^*\}$, \; $\mathcal C\gets\mathcal C\setminus\{j^*\}$ \Comment{include}
  \State Fit the vM regression with the variables in $\mathcal S$ (Newton--Raphson); record $\widehat\ell_{\mathcal S}$, $\widehat{\bm\eta}_i$, $\widehat\kappa_i$, $\widehat{\bm u}_i$ \Comment{refit}
  \State $\bm r_i\gets\bm y_i-A(\widehat\kappa_i)\widehat{\bm u}_i$ \Comment{residuals}
  \State $g_j\gets\|\bm{\mathcal R}^\top\tilde{\bm x}_j\|^2$ for all $j\in\mathcal C$ \Comment{association}
  \State Compute the QR decomposition $\bm X_{\mathcal S}=\bm Q_{\mathcal S}\bm U_{\mathcal S}$; \; $j^*\gets$ none \Comment{QR step}
  \ForAll{$j\in\mathcal C$ with $g_j>0$, in decreasing order of $g_j$}
    \State $\bm v_j\gets\left(\bm I_n-\bm Q_{\mathcal S}\bm Q_{\mathcal S}^\top\right)\tilde{\bm x}_j$
    \If{$\|\bm v_j\|^2/(n-1)>\delta$}
      \State $j^*\gets j$; \textbf{exit} the loop \Comment{new candidate}
    \Else
      \State $\mathcal C\gets\mathcal C\setminus\{j\}$ \Comment{permanent removal}
    \EndIf
  \EndFor
  \If{$j^*$ is none}
    \State $\widehat p\gets 1$ \Comment{no admissible candidate, stop}
  \Else
    \State Compute $\widehat p$ for $j^*$ given $\mathcal S$ with the residual permutation test \Comment{test}
  \EndIf
\EndWhile
\If{\texttt{ebic}} \Comment{optional eBIC step}
  \State $K\gets|\mathcal S|$; \; $\gamma\gets\min\left\{1,\max\left\{0,\,1-\log n/(2\log p^\ast)+0.05\right\}\right\}$
  \State $\mathrm{eBIC}_\gamma(\mathcal S_k)\gets-2\widehat\ell_{\mathcal S_k}+2k\log n+2\gamma\log\binom{p^\ast}{k}$ for $k=0,\dots,K$
  \State $\widehat k\gets\argmin_{0\le k\le K}\mathrm{eBIC}_\gamma(\mathcal S_k)$; \; $\mathcal S\gets\mathcal S_{\widehat k}$ (the first $\widehat k$ variables in order of entry)
\EndIf
\State \textbf{return} $\mathcal S$ (in order of entry), $\{\widehat\ell_{\mathcal S_k}\}$, the $p$-values of the included variables, the eBIC values (if computed), and $\widehat{\bm B}_{\mathcal S}$.
\end{algorithmic}
\end{algorithm}

\section{Simulation studies}
We performed simulation studies\footnote{The simulations were run using \textit{R} 4.6.2 on a desktop with Intel Core i9--14900K at 3.2GHz with 128 GB RAM and Windows 11 Pro installed.} to see the effectiveness of the $\gamma$--OMP using the $p$--value and the eBIC filtering and of the LASSO and ALASSO estimators. For all cases we used combinations of sample sizes $n=(500, 1000, 2000, 5000)$ and number of variables $p=(50, 100, 150)$. The responses were always generated from a vM distribution with $\kappa=10$, while the variables were generated from a multivariate normal distribution. For all combinations of $n$ and $p$ we applied the proposed VS algorithms 200 times and computed the number of selected variables, assessed the predictive performance of the vM regression using the 10--fold CV protocol\footnote{For LASSO, this 10--fold CV is also used to select the optimal value of $\lambda$.}. The predictive performance was measured by the mean angular error using the set selected of variables $S$
\begin{equation*}
\text{Err}(S)=\frac{180}{\pi}\,\frac{1}{n_{\text{test}}}\sum_{i=1}^{n_{\text{test}}}\arccos\!\big(\bm{y}_i^\top\hat{\bm{\mu}}_i\big),
\end{equation*}
where $\bm{y}_i^\top\hat{\bm{\mu}}_i=\cos(\theta_i-\hat\theta_i)$, so each term is the geodesic distance between the observed and predicted directions on the circle, and $n_test$ denotes the test set sample size. The criterion is therefore the circular analogue of the mean absolute error and takes values in $[0^\circ,180^\circ]$: $0^\circ$ means perfect prediction and $180^\circ$ means every prediction points in the opposite direction. When $S=\emptyset$, or the fit fails, every test set observation is predicted by the training set mean direction $\hat{\bm{\mu}}_0=\sum_{j=1}^{n_{\text{train}}}\bm{y}_j\big/\big\|\sum_{j=1}^{n_{\text{train}}}\bm{y}_j\big\|$. The results are aggregated over the 200 repetitions.

\subsection{No important variables}
In the first case scenario, no variables are related to the circular responses. The  variables are either generated by a multivariate normal with identity covariance matrix or a by a multivariate normal with correlations ranging between $(-0.6,-0.1)\cup(0.1,0.6)$. The correlated variables seems a more realistic scenario than the non--correlated ones. Since none of them is related to the response, every selected variable is a false positive and the ideal number of selected variables is zero.

Table~\ref{a0sel} reports the average number of selected variables when the variables are uncorrelated; since none of them is related to the response, every selected variable is a false positive and the ideal value is zero. The circular $\gamma$--OMP without the eBIC filter selects on average about one variable when $p=50$ and about two when $p=100$, irrespective of $n$. The permutation test is applied to the candidate $j^*$ only after it has been chosen as the variable with the largest association $g_j$, yet its null distribution is that of a single fixed variable. The test is therefore anti--conservative, and the inflation grows with the number of candidates. The eBIC filter removes almost all of these false selections (at most $0.04$ variables on average). This agrees with a simple heuristic: under $H_0$, $2T\approx\chi^2_2$, and adding a variable lowers the eBIC only if $2T>2\log n+2\gamma\log p^\ast$, so the probability of a false inclusion is at most about ${p^\ast}^{1-\gamma}/n$ (about $0.04$ for $n=500$). The circular LASSO selects between $1.5$ and $2.8$ variables, with no clear decrease in $n$, because $\lambda$ is tuned by 10--fold CV, which targets prediction rather than correct selection. Under the null the CV curve is nearly flat close to $\lambda_{\max}$, so admitting a few heavily shrunk noise variables costs almost nothing. The circular ALASSO reduces this to between $0.8$ and $1.5$ variables, and the number decreases with $n$, since under the null the unpenalized initial estimates are $O_p(n^{-1/2})$ and all variables receive heavy penalties. These false selections hardly affect prediction. All methods attain a mean angular error between $14^\circ$ and $15^\circ$, which is the intrinsic error of a vM distribution with $\kappa=10$ ($E|\theta-\mu|\approx 15^\circ$).

Table~\ref{a0sel} also presents the corresponding results when the variables are correlated. The circular $\gamma$--OMP without the eBIC filter now selects between $0.40$ and $0.77$ variables on average, roughly a third to a half of the uncorrelated case. Correlated candidates have correlated association measures $g_j$, so their maximum behaves like a maximum over fewer effectively independent variables and the selection effect is weaker. The number of false selections still increases with $p$ and remains unaffected by $n$. With the eBIC filter the circular $\gamma$--OMP again selects virtually nothing (at most $0.01$ variables). Correlation also reduces the false selections of the circular LASSO, to between $0.85$ and $1.64$ variables, and for $p=50$ they decrease steadily with $n$. The circular ALASSO, on the other hand, loses its advantage. It performs similarly to the LASSO for $p=50$, and for $p=100$ it selects more variables ($1.10$--$1.55$) without improving as $n$ grows. Collinearity inflates the variance of the unpenalized MLE that provides the adaptive weights, so some irrelevant variables obtain large initial estimates, and hence small penalties, by chance. Overall, in the absence of signal, the circular $\gamma$--OMP with the eBIC filter is the only procedure that effectively avoids false selections, regardless of $n$, $p$ and the correlation structure.

\begin{table}[H]
\centering
\caption{Average number of selected variables using $\gamma$--OMP and LASSO when the variables are either non--correlated or correlated and no important variable exists.}
\label{a0sel}
\begin{tabular}{l|rrr|rrr}
\toprule
& \multicolumn{6}{c}{Non--correlated variables} \\ \midrule
Sample & \multicolumn{3}{c}{$\gamma$--OMP without eBIC} & \multicolumn{3}{c}{$\gamma$--OMP with eBIC} \\
\midrule
size   & $p=50$ & $p=100$ & $p=150$ & $p=50$ & $p=100$ & $p=150$ \\  \midrule
$n=500$  & 1.20   & 2.04    & 2.88    & 0.01   & 0.02    & 0.02    \\
$n=1000$ & 1.14   & 1.99    & 2.90    & 0.04   & 0.01    & 0.02    \\
$n=2000$ & 0.98   & 1.80    & 2.86    & 0.00   & 0.01    & 0.04    \\
$n=5000$ & 1.16   & 1.78    & 2.92    & 0.00   & 0.01    & 0.00    \\  \midrule
       & \multicolumn{3}{c}{LASSO}  & \multicolumn{3}{c}{ALASSO} \\ \midrule
       & $p=50$ & $p=100$ & $p=150$ & $p=50$ & $p=100$ & $p=150$ \\  \midrule
$n=500$  & 2.31   & 2.14    & 4.26    & 1.53   & 1.44    & 1.40    \\
$n=1000$ & 1.94   & 2.75    & 2.02    & 1.39   & 1.20    & 1.60    \\
$n=2000$ & 1.48   & 1.99    & 2.08    & 1.32   & 1.31    & 1.12    \\
$n=5000$ & 1.74   & 1.66    & 2.18    & 1.14   & 0.76    & 1.78    \\
\toprule
       & \multicolumn{6}{c}{Correlated variables} \\ \midrule
Sample & \multicolumn{3}{c}{$\gamma$--OMP without eBIC} & \multicolumn{3}{c}{$\gamma$--OMP with eBIC} \\  \midrule
size     & $p=50$ & $p=100$ & $p=150$ & $p=50$ & $p=100$ & $p=150$ \\  \midrule
$n=500$  & 0.44   & 0.58    & 1.08    & 0.00   & 0.00    & 0.00    \\
$n=1000$ & 0.40   & 0.77    & 0.70    & 0.01   & 0.01    & 0.00    \\
$n=2000$ & 0.43   & 0.58    & 0.50    & 0.01   & 0.00    & 0.00    \\
$n=5000$ & 0.41   & 0.65    & 0.82    & 0.00   & 0.00    & 0.00    \\ \midrule
         & \multicolumn{3}{c}{LASSO}  & \multicolumn{3}{c}{ALASSO} \\ \midrule
         & $p=50$ & $p=100$ & $p=150$ & $p=50$ & $p=100$ & $p=150$ \\  \midrule
$n=500$  & 1.64   & 1.47    & 1.98    & 1.50   & 1.10    & 2.32    \\
$n=1000$ & 1.29   & 1.32    & 1.52    & 1.34   & 1.55    & 1.36    \\
$n=2000$ & 0.95   & 0.97    & 0.62    & 0.91   & 1.18    & 0.92    \\
$n=5000$ & 0.85   & 1.16    & 1.08    & 0.90   & 1.36    & 1.44     \\
\bottomrule
\end{tabular}
\end{table}

\subsection{Important variables}
We repeated the same experiment but this time we set 5 predictors to be significant. The values of the relevant coefficients were drawn from a $N(0,3)$, while all other coefficients were set equal to zero.

Table \ref{a2sel} presents the average number of selected variables and, within parentheses, the average number of true selected variables, when the predictor variables are correlated and 5 of them are truly associated with the response. $\gamma$--OMP with eBIC clearly outperforms the other methods. The number of variables it selects is always very close to 5, ranging from 4.51 to 5.05, and nearly all of them are true variables. As the sample size increases, it identifies the true model almost exactly for all values of $p$; for $n=5000$ it selects, on average, between 5.00 and 5.02 variables, of which between 4.98 and 5.00 are true.

Without the eBIC, $\gamma$--OMP finds the true variables equally well or slightly better, especially for small sample sizes, but it also selects a number of false positives. This number does not decrease as the sample size grows and increases with the dimensionality: about 1.5 false variables for $p=50$, about 2.5 for $p=100$, and about 4 for $p=150$. The eBIC therefore removes almost all the false positives at a negligible cost in true positives, a cost that disappears as $n$ grows.

LASSO finds the true variables about as well as $\gamma$--OMP without eBIC, but it selects far too many variables: on average between 16 and 30, that is, between 11 and 25 false positives. This tendency of the LASSO to overfit is stronger as $p$ grows, and it does not go away with larger samples. The adaptive LASSO selects somewhat fewer variables than the LASSO (between 13 and 26), but it also finds fewer true variables. It never recovers all 5 true variables on average, and for $p=150$ it finds only about 3.2 to 3.6 of them, regardless of the sample size.

Overall, $\gamma$--OMP with eBIC gives the best balance between finding the true variables and avoiding false ones, and it is the only method that converges to the true model as the sample size increases.

\begin{table}[H]
\centering
\caption{Average number of true selected variables using $\gamma$--OMP and LASSO when the variables are correlated and 5 important variable exist. The numbers within parentheses are the average number of selected variables for each algorithm.}
\label{a2sel}
\begin{tabular}{l|rrr|rrr}
\toprule
Sample & \multicolumn{3}{c}{$\gamma$--OMP without eBIC} & \multicolumn{3}{c}{$\gamma$--OMP with eBIC} \\
\midrule
size     & $p=50$      & $p=100$     & $p=150$     & $p=50$      & $p=100$     & $p=150$ \\  \midrule
$n=500$  & 4.29 (6.31) & 5.00 (7.38) & 4.68 (9.26) & 4.06 (4.66) & 5.00 (5.02) & 4.39 (4.66) \\
$n=1000$ & 4.35 (6.40) & 5.00 (7.72) & 5.00 (8.75) & 4.17 (4.51) & 5.00 (5.04) & 4.94 (4.99) \\
$n=2000$ & 4.83 (6.51) & 5.00 (7.75) & 5.00 (8.99) & 4.60 (4.82) & 5.00 (5.02) & 5.00 (5.04) \\
$n=5000$ & 4.98 (6.39) & 5.00 (7.73) & 5.00 (8.82) & 4.98 (5.02) & 5.00 (5.00) & 5.00 (5.02) \\
\midrule
& \multicolumn{3}{c}{LASSO}  & \multicolumn{3}{c}{ALASSO} \\ \midrule
$n=500$  & 3.97 (20.02) & 5.00 (16.90) & 4.88 (29.40) & 3.48 (14.64) & 4.48 (23.97) & 3.20 (25.50) \\
$n=1000$ & 4.07 (19.80) & 5.00 (18.16) & 4.99 (28.81) & 3.50 (14.31) & 4.60 (20.88) & 3.31 (24.14) \\
$n=2000$ & 4.17 (19.85) & 5.00 (16.96) & 5.00 (29.62) & 3.59 (13.96) & 4.53 (20.12) & 3.57 (23.57) \\
$n=5000$ & 4.49 (19.15) & 5.00 (15.89) & 5.00 (25.08) & 3.65 (13.45) & 4.63 (17.34) & 3.53 (23.19) \\
\bottomrule
\end{tabular}
\end{table}

\section{Real data analysis}
\begin{figure}[!ht]
\centering
\begin{minipage}[c]{0.45\textwidth}
  \centering
  \captionof{table}{Distribution of weekday bedtime hour--intervals.}
  \label{tab:bedtime}
  \begin{tabular}{lr}
  \toprule
  Bedtime & Share (\%) \\
  \midrule
  18:00--19:59 & 1.2 \\
  20:00--23:59 & 70.8 \\
  00:00--00:59 & 13.6 \\
  01:00--03:59 & 10.6 \\
  04:00--17:59 & 3.8 \\
  \bottomrule
  \end{tabular}
\end{minipage}\hfill
\begin{minipage}[c]{0.55\textwidth}
  \centering
  \includegraphics[width = \linewidth, trim = 0 50 0 0, clip]{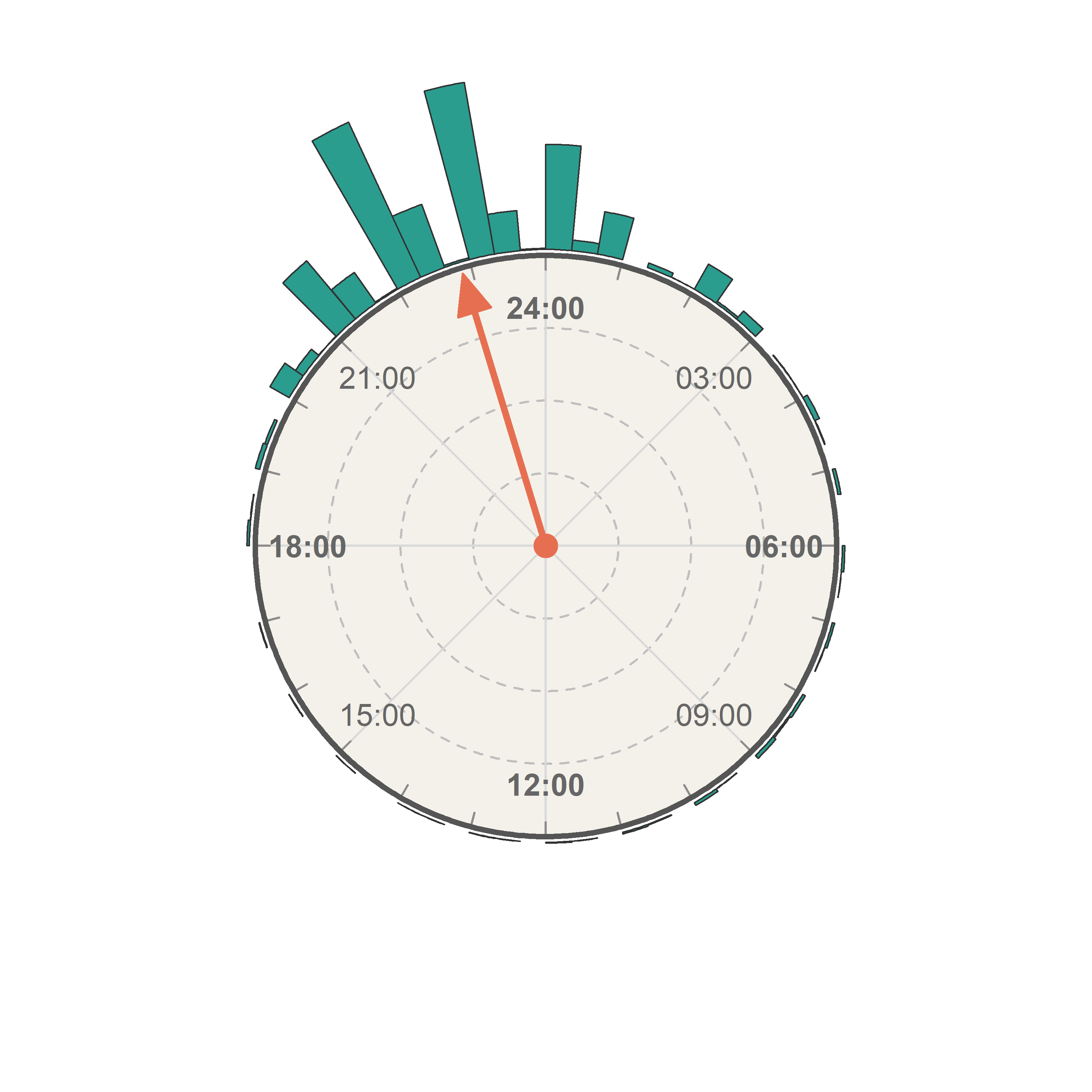}
  \captionof{figure}{Clock plot of the sleep times. The orange arrow shows the
  estimated mean bedtime.}
  \label{clock}
\end{minipage}
\end{figure}

The NHANES dataset contains $p=59$ variables (47 continuous and 12 binary). The circular mean bedtime is 22:52, the mean resultant length is $\bar{R} = 0.874$ (circular standard deviation about 2 hours) and the middle half of the bedtimes lies between 22:00 and 24:00. Reported times are rounded: 78\% are on the hour and 21\% on the half hour. Table~\ref{tab:bedtime} gives the distribution, while Figure \ref{clock} is the clock (histogram) of the bedtime hours. Bedtime is later among evening and night workers (circular mean 02:28) than among employed participants overall (22:50), and night workers account for 68\% of those who fall asleep between 04:00 and 18:00. Bedtime also becomes earlier with age: 23:10 for ages 20--39, 22:47 for 40--59 and 22:43 for 60 and over.

The 59 variables were taken from the demographic, body measures, blood pressure, complete blood count, standard biochemistry, smoking, alcohol, physical activity and occupation files, summarized in Table \ref{tab:covariates}. Blood pressure is the mean of three oscillometric readings. From the occupation file we derived an employment indicator and three work--schedule indicators (evenings or nights, early mornings, variable schedule), with the traditional daytime schedule and no job as the reference.

\begin{table}[ht]
\centering
\caption{The $59$ variables grouped by their category.}
\label{tab:covariates}
\begin{tabular}{lrl}
\toprule
Group & No of variables & Examples \\
\midrule
Demographics          & 4  & Age, sex, income--to--poverty ratio, exam season \\
Body measures         & 7  & Weight, height, waist, hip, limb measures \\
Complete blood count  & 12 & Differential counts, red cells, haemoglobin, MCV, platelets \\
Biochemistry          & 22 & Liver enzymes, electrolytes, glucose, lipids, kidney markers \\
Lifestyle             & 8  & Smoking, alcohol, physical activity, sedentary minutes \\
Work                  & 4  & Employed; evening/night, early-morning, variable schedule \\
Blood pressure        & 2  & Systolic, diastolic \\
\bottomrule
\end{tabular}
\end{table}

We excluded all other sleep variables (wake times, weekend times, sleep duration, snoring and sleepiness), survey weights and design variables, administrative and comment codes, and laboratory values duplicated in SI units. Categorical variables with three or more levels were removed. To avoid exact or near-exact linear dependence we also removed variables computed from other variables: globulin (total protein minus albumin), osmolality, white cell count (the sum of the differential counts), the five differential percentages, haematocrit, mean cell haemoglobin and its concentration, and body mass index. Refused and don't--know answers were treated as missing, predictors with more than 20\% missing values were removed, only complete cases were analyzed.

\subsection{Estimated predictive performance}
To assess the predictive performance of the competing methods, a 10-fold
cross-validation (CV) protocol was employed and repeated 20 times. Within
each repetition, the circular $\gamma$--OMP algorithm, as well as the
circular LASSO and its adaptive counterpart (ALASSO), were applied to the
data, and predictive accuracy was quantified by means of the mean angular
error. The circular $\gamma$--OMP yielded an average mean angular error of
$19.618^\circ$ when the $p$--value based stopping criterion was adopted and
$19.627^\circ$ when the eBIC based criterion was adopted, with both variants
retaining, on average, 12 predictor variables. The circular LASSO and ALASSO
attained marginally lower average errors of $19.526^\circ$ and
$19.540^\circ$, respectively, while selecting, on average, 23.4 and 8.75
predictor variables, respectively; the corresponding average values of the
regularisation parameter $\lambda$ were 0.001 and 0.005. Overall, the four
methods exhibited practically indistinguishable predictive performance,
with the largest discrepancy in average mean angular error not exceeding
$0.11^\circ$. Notably, however, the circular $\gamma$--OMP attained this
level of accuracy while retaining approximately half the number of
predictors selected by the circular LASSO, thereby yielding a considerably
more parsimonious model.

\begin{figure}[!ht]
\centering
\includegraphics[scale = 0.75]{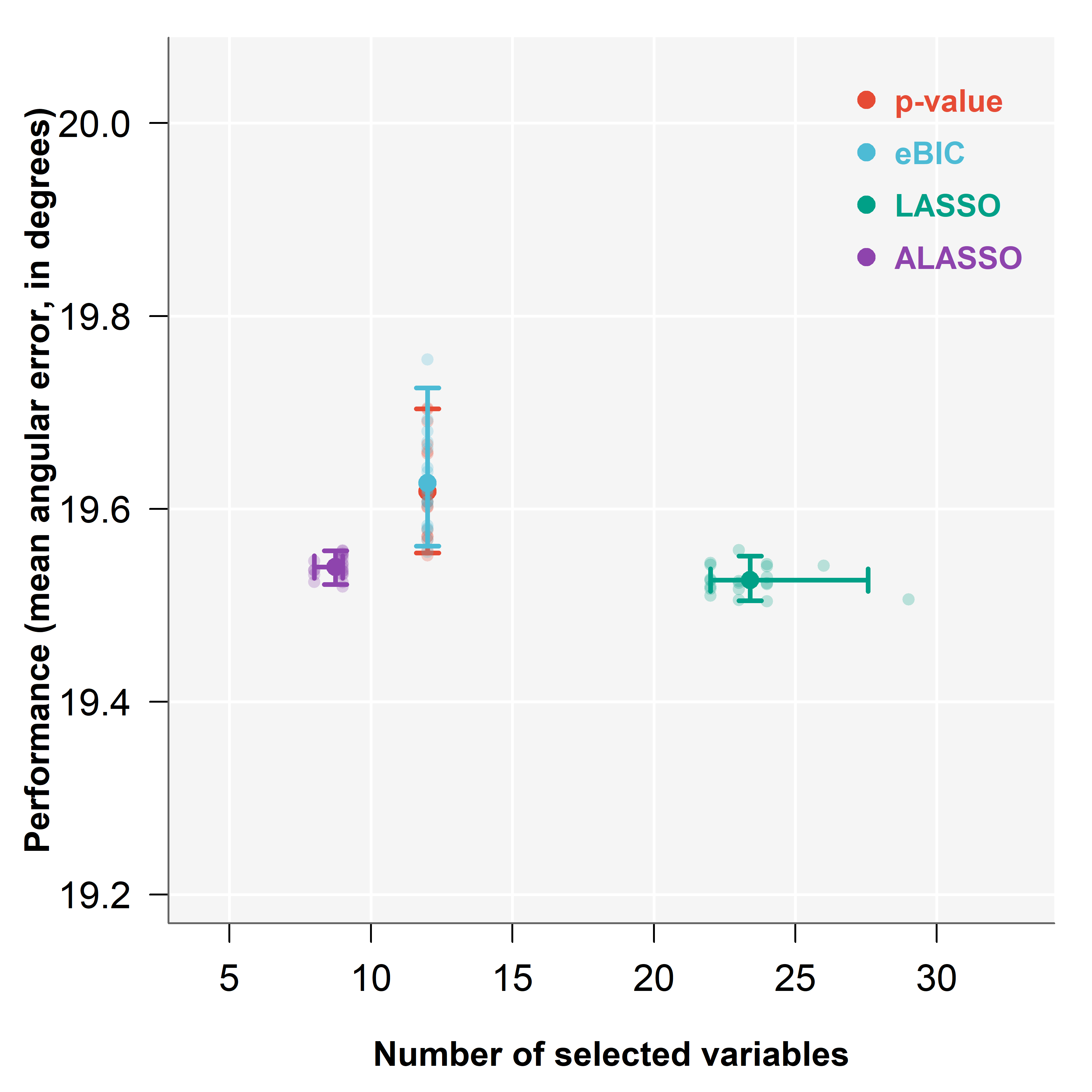}
\caption{
Mean number of selected variables versus mean performance (mean angular error, in degrees) for each method. The horizontal and vertical bars show the 2.5\% and 97.5\% empirical quantiles across the 20 replications of the 10--fold CV. Faint points are the individual replications. The $p$--value and eBIC based intervals for the number of selected variables of the circular $\gamma$--OMP has zero width, since it selected 12 variables in every replication.}
\label{perf1}
\end{figure}

\subsection{Estimated regression coefficients}
To gain further insight into the variables selected, Table \ref{tab:coefs}
reports the estimated coefficients obtained from the unpenalized circular $\gamma$--OMP, as well as from the circular LASSO and ALASSO. Since the eBIC based filtering step did not eliminate any of the variables selected by the $p$--value based criterion, the two variants of the circular $\gamma$--OMP coincide and therefore yield a single set of coefficients.
By contrast, the circular LASSO and ALASSO produced two markedly different models: the former retained 25 predictor variables, whereas the latter retained only 9, fewer than those selected by the circular $\gamma$--OMP (12), thus rendering ALASSO the most parsimonious among the competing models. Moreover, ALASSO was the only algorithm to identify body weight (BMXWT) as an important predictor.

\begin{table}[H]
\centering
\caption{Estimated coefficients of the three models based on the variables selected by the circular $\gamma$--OMP, LASSO and ALASSO algorithms.}
\label{tab:coefs}
\begin{tabular}{l rr rr rr}
\toprule
 & \multicolumn{2}{c}{$\gamma$--OMP} & \multicolumn{2}{c}{LASSO} & \multicolumn{2}{c}{ALASSO} \\
\cmidrule(lr){2-3} \cmidrule(lr){4-5} \cmidrule(lr){6-7}
Variable & cos & sin & cos & sin & cos & sin \\
\midrule
Constant                 &  8.079 & $-$2.134 &  7.369 & $-$2.452 &  6.349 & $-$1.494 \\
RIAGENDR                 &     -- &       -- & $-$0.002 &  0.010 & $-$0.021 &  0.093 \\
RIDAGEYR                 &  0.011 & $-$0.025 &  0.000 & $-$0.013 &  0.000 & $-$0.014 \\
RIDEXMON                 &     -- &       -- & $-$0.017 & $-$0.034 &     -- &       -- \\
INDFMPIR                 &     -- &       -- &  0.069 & $-$0.035 &     -- &       -- \\
BMXWT                    &     -- &       -- &     -- &       -- & $-$0.005 &  0.003 \\
BMXLEG                   &     -- &       -- & $-$0.008 &  0.006 &     -- &       -- \\
BMXARMC                  &     -- &       -- & $-$0.005 &  0.005 &     -- &       -- \\
LBDMONO                  & $-$0.539 &  1.186 & $-$0.222 &  0.512 &     -- &       -- \\
LBDNENO                  &  0.041 & $-$0.118 & $-$0.005 & $-$0.023 &     -- &       -- \\
LBDBANO                  &     -- &       -- & $-$0.290 &  0.104 &     -- &       -- \\
LBXRBCSI                 &     -- &       -- &  0.003 &  0.013 &     -- &       -- \\
LBXRDW                   &     -- &       -- & $-$0.004 &  0.011 &     -- &       -- \\
LBXSCK                   &     -- &       -- &  0.000 &  0.000 &     -- &       -- \\
LBXSGL                   & $-$0.009 &  0.005 & $-$0.003 &  0.002 &  0.000 &  0.001 \\
LBXSLDSI                 & $-$0.008 &  0.000 & $-$0.002 & $-$0.001 &     -- &       -- \\
LBXSKSI                  &     -- &       -- &  0.002 & $-$0.008 &     -- &       -- \\
SMQ020                   &     -- &       -- & $-$0.028 &  0.055 &     -- &       -- \\
ALQ111                   & $-$0.071 &  0.516 &  0.015 &  0.206 &     -- &       -- \\
PAQ605                   & $-$0.743 &  0.216 & $-$0.271 &  0.061 &     -- &       -- \\
PAQ620                   &     -- &       -- & $-$0.096 &  0.055 &     -- &       -- \\
PAD680                   & $-$0.001 &  0.001 &  0.000 &  0.001 &  0.000 &  0.001 \\
EMPLOYED                 &  4.640 & $-$2.802 &  0.118 & $-$0.693 &  2.111 & $-$1.693 \\
WORK\_EVENING\_NIGHT     & $-$9.437 &  4.919 & $-$5.154 &  3.014 & $-$7.052 &  3.900 \\
WORK\_EARLY\_MORNING     & $-$4.161 &  0.667 & $-$0.270 & $-$0.768 & $-$1.098 & $-$0.613 \\
WORK\_VARIABLE           & $-$5.304 &  2.817 & $-$0.524 &  0.772 & $-$2.812 &  1.824 \\
\bottomrule
\end{tabular}
\end{table}

\subsection{Bootstrap based stability}
Converting the mean angular errors back to the time scale (with $360^\circ$ corresponding to 24 hours, so that $1^\circ$ corresponds to 4 minutes), all methods give a mean prediction error of approximately 78 minutes, and the differences between them amount to only a few seconds. Consequently, all algorithms predict bedtime with practically identical accuracy, and they differ mainly in the number of variables they select. To compare the selected models on an equal footing, we followed the post-LASSO approach \citep{meinshausen2007,belloni2013}: the unpenalized vM regression model was refitted on the variables selected by the circular LASSO and ALASSO, and the Bayesian information criterion (BIC) was computed for each model. The vM regression model fitted on the variables selected by the circular $\gamma$--OMP, which involves no penalization, attained a BIC value of 6375.761. The corresponding values for the models based on the variables selected by the circular LASSO and ALASSO were 6634.827 and 6500.500, respectively. The circular
$\gamma$--OMP therefore yields the best-supported model, and we consequently examined the stability of its variable selection. To this end, 100 bootstrap samples were drawn, the circular $\gamma$--OMP algorithm was applied to each, and the selection frequency of every variable was
recorded.

The results of this procedure are presented in Table \ref{tab:selection}. The same 12 variables were selected in at least 53\% of the bootstrap samples, whereas only 6 variables were selected in every bootstrap sample. Furthermore, the selection frequencies under the eBIC criterion never exceeded those under the $p$--value criterion.

\begin{table}[H]
\centering
\setlength{\tabcolsep}{2pt}
\renewcommand{\arraystretch}{1}
\caption{Bootstrap selection frequencies (\%) of the variables for the $p$--value and the eBIC based circular $\gamma$--OMP. Frequencies of at least 80\% are shown in bold.}
\label{tab:selection}
\begin{tabular}{@{}l r r@{}}
\toprule
Variable & $p$--value & eBIC \\
\midrule
\texttt{RIDAGEYR} & \textbf{100} & \textbf{100} \\
\addlinespace[2pt]
\texttt{LBDMONO} & \textbf{81} & 73 \\
\texttt{LBDNENO} & 78 & 67 \\
\addlinespace[2pt]
\texttt{LBXSGL} & \textbf{80} & 75 \\
\texttt{LBXSLDSI} & 65 & 53 \\
\addlinespace[2pt]
\texttt{ALQ111} & \textbf{81} & 69 \\
\texttt{PAQ605} & 59 & 55 \\
\texttt{PAD680} & \textbf{100} & \textbf{100} \\
\addlinespace[2pt]
\texttt{EMPLOYED} & \textbf{100} & \textbf{100} \\
\texttt{WORK\_EVENING\_NIGHT} & \textbf{100} & \textbf{100} \\
\texttt{WORK\_EARLY\_MORNING} & \textbf{100} & \textbf{100} \\
\texttt{WORK\_VARIABLE} & \textbf{100} & \textbf{100} \\
\bottomrule
\end{tabular}
\end{table}

\section{Conclusions}
We proposed variable selection algorithms for the regression of a circular response on Euclidean predictors, a problem that has received little attention in the literature. The circular LASSO, its adaptive version (ALASSO) and the circular $\gamma$--OMP all rely on the anisotropic parameterization of the vM regression model, in which the predictors affect both the mean direction and the concentration. Under this parameterization the log--likelihood is concave, each predictor is selected or removed as a pair of coefficients, and the selected set does not depend on the choice of the zero direction.

On the theoretical side, we gave a necessary and sufficient condition for the existence of the maximum likelihood estimator, which can be checked via linear programming, and established the estimator's consistency and asymptotic normality. For the circular LASSO, we showed that the scalar--weighted quadratic approximation majorizes the penalized objective, so every full step decreases it and step--halving is not required. The ALASSO possesses the oracle property when the number of variables is fixed and the penalty parameter converges to zero at an appropriate rate. For the circular $\gamma$--OMP, we showed that re--selecting the candidate variable within every permuted dataset yields a valid first--step permutation test at no additional model fitting cost.

The simulation studies favoured the circular $\gamma$--OMP with the eBIC filter. In the absence of signal it selected at most 0.04 variables on average, whereas with five important variables the size of the selected model approached the true one as the sample size increased. Without the eBIC filter, false selections persisted regardless of the sample size, because the permutation test does not account for the candidate being the best among many. The LASSO recovered most of the important variables, but at the cost of 11 to 25 false selections on average. The ALASSO did not exhibit its oracle property in the settings examined, as it missed important variables and retained many irrelevant ones even with $n=5,000$. This does not contradict the theory, which is asymptotic and requires a specific rate for $\lambda$, whereas we selected $\lambda$ via cross--validation, which targets prediction and not variable selection. The variability of the initial estimates under collinearity is a further plausible cause.

In the NHANES bedtime data all methods predicted equally well, with a mean angular error of about $19.6^\circ$, or 78 minutes, and hence they differed mainly in the variables they selected. The circular $\gamma$--OMP selected 12 of the 59 variables, about half as many as the LASSO, and its model had the lowest BIC among the refitted models. The ALASSO selected fewer variables, but its model had a higher BIC. Age, sedentary time, employment status and the three work schedule indicators were selected in every bootstrap sample, and by all three algorithms. The evidence for the blood count, biochemistry, alcohol and vigorous work activity variables was weaker, with selection frequencies between 53\% and 81\%. These findings are associations and not causal effects, since the data are cross--sectional. Further, bedtime was self--reported and mostly rounded to the hour or half hour, and the survey weights were not used, so the results describe the analysed sample and not necessarily the US adult population.

Our work has some limitations that suggest directions for future research. The residual permutation test used after the first step is only approximate, because the angular residuals are not exchangeable when the concentrations differ, and extending the re--selection scheme to these steps is a natural next step. Selecting $\lambda$ with an information criterion, such as the eBIC, instead of cross--validation could reduce the false selections of the LASSO and ALASSO. The oracle property was established for a fixed number of variables, and the simulations covered only cases with $n>p$, so the high--dimensional setting requires further theoretical and empirical study. Finally, the algorithms could be extended to other circular distributions, to spherical responses, and to circular predictors.

\bibliography{biblio}

@article{qasim2021phase,
  title={Phase precession in the human hippocampus and entorhinal cortex},
  author={Qasim, Salman E and Fried, Itzhak and Jacobs, Joshua},
  journal={Cell},
  volume={184},
  number={12},
  pages={3242--3255},
  year={2021},
  publisher={Elsevier}
}

@article{jammalamadaka2006effect,
  title={The effect of wind direction on ozone levels: a case study},
  author={Jammalamadaka, Sreenivasa R and Lund, Ulric J},
  journal={Environmental and Ecological Statistics},
  volume={13},
  number={3},
  pages={287--298},
  year={2006},
  publisher={Springer}
}

@article{pabon2020ecosystem,
  title={Ecosystem physio-phenology revealed using circular statistics},
  author={Pabon-Moreno, Daniel E and Musavi, Talie and Migliavacca, Mirco and Reichstein, Markus and R{\"o}mermann, Christine and Mahecha, Miguel D},
  journal={Biogeosciences},
  volume={17},
  number={15},
  pages={3991--4006},
  year={2020},
  publisher={Copernicus Publications, G{\"o}ttingen, Germany}
}

@article{Camli10122023,
author = {Camli, Onur and Kalaylioglu, Zeynep and SenGupta, Ashis},
title = {Variable selection in linear-circular regression models},
journal = {Journal of Applied Statistics},
volume = {50},
number = {16},
pages = {3337--3361},
year = {2023},
publisher = {Taylor \& Francis},
doi = {10.1080/02664763.2022.2110860},
}

@article{guevara2025bayesian,
  title={Bayesian model selection for analyzing predictor-dependent directional data: I. Guevara et al.},
  author={Guevara, Ingrid and Inacio, Vanda and Guti{\'e}rrez, Luis},
  journal={Statistics and Computing},
  volume={35},
  number={5},
  pages={119},
  year={2025},
  publisher={Springer}
}

@article{amos1974,
  author  = {Amos, Donald E.},
  title   = {Computation of modified {B}essel functions and their ratios},
  journal = {Mathematics of Computation},
  year    = {1974},
  volume  = {28},
  number  = {125},
  pages   = {239--251}
}

@article{bohning1988,
  author  = {B{\"o}hning, Dankmar and Lindsay, Bruce G.},
  title   = {Monotonicity of quadratic-approximation algorithms},
  journal = {Annals of the Institute of Statistical Mathematics},
  year    = {1988},
  volume  = {40},
  number  = {4},
  pages   = {641--663}
}

@article{friedman2007,
  author  = {Friedman, Jerome and Hastie, Trevor and H{\"o}fling, Holger and Tibshirani, Robert},
  title   = {Pathwise coordinate optimization},
  journal = {The Annals of Applied Statistics},
  year    = {2007},
  volume  = {1},
  number  = {2},
  pages   = {302--332}
}

@article{friedman2010,
  author  = {Friedman, Jerome and Hastie, Trevor and Tibshirani, Robert},
  title   = {Regularization paths for generalized linear models via coordinate descent},
  journal = {Journal of Statistical Software},
  year    = {2010},
  volume  = {33},
  number  = {1},
  pages   = {1--22}
}

@article{gould1969,
  author  = {Gould, A. L.},
  title   = {A regression technique for angular variates},
  journal = {Biometrics},
  volume  = {25},
  pages   = {683--700},
  year    = {1969}
}

@article{johnsonwehrly1978,
  author  = {Johnson, R. A. and Wehrly, T. E.},
  title   = {Some angular-linear distributions and related regression models},
  journal = {Journal of the American Statistical Association},
  volume  = {73},
  pages   = {602--606},
  year    = {1978}
}

@article{lee2014,
  author  = {Lee, Jason D. and Sun, Yuekai and Saunders, Michael A.},
  title   = {{Proximal Newton-type methods for minimizing composite functions}},
  journal = {SIAM Journal on Optimization},
  year    = {2014},
  volume  = {24},
  number  = {3},
  pages   = {1420--1443}
}

@article{mardia1976,
  author  = {Mardia, K. V.},
  title   = {Linear-circular correlation coefficients and rhythmometry},
  journal = {Biometrika},
  volume  = {63},
  number  = {2},
  pages   = {403--405},
  year    = {1976},
  doi     = {10.2307/2335637}
}

@book{mardia2000,
  author    = {Mardia, Kanti V. and Jupp, Peter E.},
  title     = {Directional Statistics},
  publisher = {Wiley},
  address   = {Chichester},
  year      = {2000}
}

@article{meier2008,
  author  = {Meier, Lukas and van de Geer, Sara and B{\"u}hlmann, Peter},
  title   = {The group lasso for logistic regression},
  journal = {Journal of the Royal Statistical Society: Series B},
  year    = {2008},
  volume  = {70},
  number  = {1},
  pages   = {53--71}
}

@misc{simon2013,
  author        = {Simon, Noah and Friedman, Jerome and Hastie, Trevor},
  title         = {A blockwise descent algorithm for group-penalized multiresponse and multinomial regression},
  year          = {2013},
  eprint        = {1311.6529},
  archivePrefix = {arXiv},
  primaryClass  = {stat.CO},
  note          = {arXiv:1311.6529}
}

@article{sra2012,
  title={{A short note on parameter approximation for von Mises-Fisher distributions: and a fast implementation of $I_s(x)$}},
  author={Sra, Suvrit},
  journal={Computational Statistics},
  volume={27},
  number={1},
  pages={177--190},
  year={2012},
  publisher={Springer}
}

@article{tseng2009,
  author  = {Tseng, Paul and Yun, Sangwoon},
  title   = {A coordinate gradient descent method for nonsmooth separable minimization},
  journal = {Mathematical Programming},
  year    = {2009},
  volume  = {117},
  number  = {1--2},
  pages   = {387--423}
}

@article{paine2020,
  title={Spherical regression models with general covariates and anisotropic errors},
  author={Paine, Phillip J and Preston, SP and Tsagris, Michail and Wood, Andrew TA},
  journal={Statistics and Computing},
  volume={30},
  number={1},
  pages={153--165},
  year={2020},
  publisher={Springer}
}

@article{tsagris2022b,
  title={{The $\gamma$-OMP Algorithm for Feature Selection With Application to Gene Expression Data}},
  author={Tsagris, Michail and Papadovasilakis, Zacharias and Lakiotaki, Kleanthi and Tsamardinos, Ioannis},
  journal={IEEE/ACM Transactions on Computational Biology and Bioinformatics},
  volume={19},
  number={2},
  pages={1214--1224},
  year={2022},
  publisher={IEEE}
}

@article{yang2015,
  author  = {Yang, Yi and Zou, Hui},
  title   = {A fast unified algorithm for solving group-lasso penalized learning problems},
  journal = {Statistics and Computing},
  year    = {2015},
  volume  = {25},
  number  = {6},
  pages   = {1129--1141}
}

@article{yuan2006,
  author  = {Yuan, Ming and Lin, Yi},
  title   = {Model selection and estimation in regression with grouped variables},
  journal = {Journal of the Royal Statistical Society: Series B},
  year    = {2006},
  volume  = {68},
  number  = {1},
  pages   = {49--67}
}

@article{zou2006,
  author  = {Zou, Hui},
  title   = {The adaptive lasso and its oracle properties},
  journal = {Journal of the American Statistical Association},
  year    = {2006},
  volume  = {101},
  number  = {476},
  pages   = {1418--1429}
}

@article{wang2008,
  author  = {Wang, Hansheng and Leng, Chenlei},
  title   = {A note on adaptive group lasso},
  journal = {Computational Statistics \& Data Analysis},
  year    = {2008},
  volume  = {52},
  number  = {12},
  pages   = {5277--5286}
}

@article{huang2008,
  author  = {Huang, Jian and Ma, Shuangge and Zhang, Cun-Hui},
  title   = {Adaptive lasso for sparse high-dimensional regression models},
  journal = {Statistica Sinica},
  year    = {2008},
  volume  = {18},
  number  = {4},
  pages   = {1603--1618}
}

@article{fan2001,
  author  = {Fan, Jianqing and Li, Runze},
  title   = {Variable selection via nonconcave penalized likelihood and its oracle properties},
  journal = {Journal of the American Statistical Association},
  year    = {2001},
  volume  = {96},
  number  = {456},
  pages   = {1348--1360}
}

@article{knight2000,
  author  = {Knight, Keith and Fu, Wenjiang},
  title   = {Asymptotics for lasso-type estimators},
  journal = {The Annals of Statistics},
  year    = {2000},
  volume  = {28},
  number  = {5},
  pages   = {1356--1378}
}

@book{vandervaart1998,
  author    = {van der Vaart, A. W.},
  title     = {{Asymptotic Statistics}},
  publisher = {Cambridge University Press},
  address   = {Cambridge},
  year      = {1998},
  isbn      = {978-0-521-49603-2}
}

@inproceedings{lee2006,
  author    = {Lee, Su-In and Lee, Honglak and Abbeel, Pieter and Ng, Andrew Y.},
  title     = {{Efficient $L_1$ Regularized Logistic Regression}},
  booktitle = {Proceedings of the Twenty-First National Conference on Artificial Intelligence (AAAI-06)},
  volume    = {1},
  pages     = {401--408},
  publisher = {AAAI Press},
  address   = {Boston, MA},
  year      = {2006}
}

@inproceedings{kuhn1951,
  author    = {Kuhn, Harold W. and Tucker, Albert W.},
  title     = {{Nonlinear Programming}},
  booktitle = {Proceedings of the Second Berkeley Symposium on Mathematical Statistics and Probability},
  editor    = {Neyman, Jerzy},
  pages     = {481--492},
  publisher = {University of California Press},
  address   = {Berkeley, CA},
  year      = {1951}
}

@mastersthesis{karush1939,
  author    = {Karush, William},
  title     = {{Minima of Functions of Several Variables with Inequalities as Side Constraints}},
  school    = {Department of Mathematics, University of Chicago},
  address   = {Chicago, IL},
  year      = {1939}
}

@article{chen2012,
  title={{Extended BIC for small-n-large-P sparse GLM}},
  author={Chen, Jiahua and Chen, Zehua},
  journal={Statistica Sinica},
  volume={2},
  number={2},
  pages={555--574},
  year={2012},
  publisher={JSTOR}
}

@article{elenberg2018,
  author  = {Elenberg, Ethan R. and Khanna, Rajiv and Dimakis, Alexandros G. and Negahban, Sahand},
  title   = {Restricted strong convexity implies weak submodularity},
  journal = {The Annals of Statistics},
  year    = {2018},
  volume  = {46},
  number  = {6B},
  pages   = {3539--3568}
}

@inproceedings{somani2018,
  author    = {Somani, Raghav and Gupta, Chirag and Jain, Prateek and Netrapalli, Praneeth},
  title     = {Support recovery for orthogonal matching pursuit: upper and lower bounds},
  booktitle = {Advances in Neural Information Processing Systems},
  volume    = {31},
  year      = {2018}
}

@article{zhang2009,
  author  = {Zhang, Tong},
  title   = {On the consistency of feature selection using greedy least squares regression},
  journal = {Journal of Machine Learning Research},
  year    = {2009},
  volume  = {10},
  pages   = {555--568}
}

@article{negahban2012,
  author  = {Negahban, Sahand N. and Ravikumar, Pradeep and Wainwright, Martin J. and Yu, Bin},
  title   = {{A unified framework for high-dimensional analysis of M-estimators with decomposable regularizers}},
  journal = {Statistical Science},
  year    = {2012},
  volume  = {27},
  number  = {4},
  pages   = {538--557}
}

@inproceedings{lozano2011,
  author    = {Lozano, Aur{\'e}lie and Swirszcz, Grzegorz and Abe, Naoki},
  title     = {Group orthogonal matching pursuit for logistic regression},
  booktitle = {Proceedings of the 14th International Conference on Artificial Intelligence and Statistics},
  series    = {PMLR},
  volume    = {15},
  pages     = {452--460},
  year      = {2011}
}

@article{daskempe2018,
  author  = {Das, Abhimanyu and Kempe, David},
  title   = {Approximate submodularity and its applications: subset selection, sparse approximation and dictionary selection},
  journal = {Journal of Machine Learning Research},
  year    = {2018},
  volume  = {19},
  number  = {3},
  pages   = {1--34}
}

@inproceedings{khanna2017,
  author    = {Khanna, Rajiv and Elenberg, Ethan R. and Dimakis, Alexandros G. and Negahban, Sahand and Ghosh, Joydeep},
  title     = {Scalable greedy feature selection via weak submodularity},
  booktitle = {Proceedings of the 20th International Conference on Artificial Intelligence and Statistics},
  series    = {PMLR},
  volume    = {54},
  pages     = {1560--1568},
  year      = {2017}
}

@article{besag1991,
  author  = {Besag, Julian and Clifford, Peter},
  title   = {{Sequential Monte Carlo $p$-values}},
  journal = {Biometrika},
  volume  = {78},
  number  = {2},
  pages   = {301--304},
  year    = {1991},
  doi     = {10.1093/biomet/78.2.301}
}

@misc{nhanes2021,
  author = {{National Center for Health Statistics}},
  title  = {{National Health and Nutrition Examination Survey Data, 2017--March 2020 Pre-pandemic}},
  howpublished = {U.S. Department of Health and Human Services, Hyattsville, MD},
  note = {\url{https://wwwn.cdc.gov/nchs/nhanes/}}
 }

@article{roenneberg2003,
  author = {Roenneberg, Till and Wirz-Justice, Anna and Merrow, Martha},
  title = {Life between clocks: daily temporal patterns of human chronotypes},
  journal = {Journal of Biological Rhythms},
  year    = {2003},
  volume  = {18},
  number  = {1},
  pages   = {80--90}
}

@article{di2022,
 author  = {Di, Hongkun and Guo, Yanjun and Daghlas, Iyas and Wang, Liang and
           Liu, Gang and Pan, An and Liu, Liegang and Shan, Zhilei},
  title = {{Evaluation of Sleep Habits and Disturbances Among US Adults, 2017--2020}},
   journal = {JAMA Network Open},
   year    = {2022},
   volume  = {5},
   number  = {11},
   pages   = {e2240788}
}

@article{downsmardia2002,
  author  = {Downs, T. D. and Mardia, K. V.},
  title   = {Circular regression},
  journal = {Biometrika},
  volume  = {89},
  number  = {3},
  pages   = {683--698},
  year    = {2002}
}

@article{kato2008,
  author  = {Kato, S. and Shimizu, K. and Shieh, G. S.},
  title   = {A circular-circular regression model},
  journal = {Statistica Sinica},
  volume  = {18},
  number  = {2},
  pages   = {633--645},
  year    = {2008}
}

@misc{biswas2024,
  author       = {Biswas, S. and Banerjee, B.},
  title        = {Semi-parametric least-area linear-circular regression through {M}{\"o}bius transformation},
  howpublished = {arXiv:2411.15822},
  year         = {2024}
}

@inproceedings{cohen2025,
  author    = {Cohen, Y. and Navarro, A. K. W. and Frellsen, J. and Turner, R. E. and Riemer, R. and Pakman, A.},
  title     = {Bayesian circular regression with von {M}ises quasi-processes},
  booktitle = {Proceedings of the 28th International Conference on Artificial Intelligence and Statistics (AISTATS), PMLR 258},
  year      = {2025},
  note      = {arXiv:2406.13151}
}

@article{alonso2025review,
  title={A review on nonparametric circular regression},
  author={Alonso-Pena, Mar{\'\i}a and Crujeiras, Rosa M},
  journal={Directional and Multivariate Statistics: A Volume in Honour of Ashis SenGupta},
  pages={159--176},
  year={2025},
  publisher={Springer}
}

@article{chen2013new,
  title={A new method for identification of flood seasons using directional statistics},
  author={Chen, Lu and Singh, Vijay P and Guo, Shenglian and Fang, Bin and Liu, Pan},
  journal={Hydrological Sciences Journal},
  volume={58},
  number={1},
  pages={28--40},
  year={2013},
  publisher={Taylor \& Francis}
}

@inproceedings{senanayake2018directional,
  title={Directional grid maps: modeling multimodal angular uncertainty in dynamic environments},
  author={Senanayake, Ransalu and Ramos, Fabio},
  booktitle={2018 IEEE/RSJ International Conference on Intelligent Robots and Systems (IROS)},
  pages={3241--3248},
  year={2018},
  organization={IEEE}
}

@article{geraci2023joint,
  title={Joint regression modelling of intensity and timing of accelerometer counts},
  author={Geraci, Marco},
  journal={Statistics in Medicine},
  volume={42},
  number={4},
  pages={579--595},
  year={2023},
  publisher={Wiley Online Library}
}

@article{meinshausen2007,
  author  = {Meinshausen, Nicolai},
  title   = {Relaxed lasso},
  journal = {Computational Statistics \& Data Analysis},
  year    = {2007},
  volume  = {52},
  number  = {1},
  pages   = {374--393}
}

@article{belloni2013,
  author  = {Belloni, Alexandre and Chernozhukov, Victor},
  title   = {Least squares after model selection in high-dimensional sparse models},
  journal = {Bernoulli},
  year    = {2013},
  volume  = {19},
  number  = {2},
  pages   = {521--547}
}

@article{presnell1998,
  title={Projected multivariate linear models for directional data},
  author={Presnell, Brett and Morrison, Scott P and Littell, Ramon C},
  journal={Journal of the American Statistical Association},
  volume={93},
  number={443},
  pages={1068--1077},
  year={1998},
  publisher={Taylor \& Francis Group}
}

@article{fahrmeir1985,
  author  = {Fahrmeir, Ludwig and Kaufmann, Heinz},
  title   = {Consistency and Asymptotic Normality of the Maximum Likelihood Estimator in Generalized Linear Models},
  journal = {The Annals of Statistics},
  year    = {1985},
  volume  = {13},
  number  = {1},
  pages   = {342--368},
  doi     = {10.1214/aos/1176346597}
}

@article{haberman1977,
  author  = {Haberman, Shelby J.},
  title   = {Maximum Likelihood Estimates in Exponential Response Models},
  journal = {The Annals of Statistics},
  year    = {1977},
  volume  = {5},
  number  = {5},
  pages   = {815--841},
  doi     = {10.1214/aos/1176343941}
}

@article{fisherlee1992,
  author  = {Fisher, Nicholas I. and Lee, Alan J.},
  title   = {Regression Models for an Angular Response},
  journal = {Biometrics},
  year    = {1992},
  volume  = {48},
  number  = {3},
  pages   = {665--677},
  doi     = {10.2307/2532334}
}

@article{cordeiro1999,
  author  = {Cordeiro, Gauss M. and Vasconcellos, Klaus L. P.},
  title   = {Second-Order Biases of the Maximum Likelihood Estimates in von {M}ises Regression Models},
  journal = {Australian \& New Zealand Journal of Statistics},
  year    = {1999},
  volume  = {41},
  number  = {2},
  pages   = {189--198},
  doi     = {10.1111/1467-842X.00073}
}

@book{abramowitz1964,
  author    = {Abramowitz, Milton and Stegun, Irene A.},
  title     = {Handbook of Mathematical Functions with Formulas, Graphs, and Mathematical Tables},
  series    = {Applied Mathematics Series},
  volume    = {55},
  publisher = {National Bureau of Standards},
  address   = {Washington, DC},
  year      = {1964}
}

@article{deleeuw2009,
  author  = {de Leeuw, Jan and Lange, Kenneth},
  title   = {Sharp quadratic majorization in one dimension},
  journal = {Computational Statistics \& Data Analysis},
  volume  = {53},
  number  = {7},
  pages   = {2471--2484},
  year    = {2009}
}

@article{freedman1983,
  author  = {Freedman, David and Lane, David},
  title   = {A nonstochastic interpretation of reported significance levels},
  journal = {Journal of Business \& Economic Statistics},
  volume  = {1},
  number  = {4},
  pages   = {292--298},
  year    = {1983}
}

@article{hemerik2018,
  author  = {Hemerik, Jesse and Goeman, Jelle},
  title   = {Exact testing with random permutations},
  journal = {TEST},
  volume  = {27},
  number  = {4},
  pages   = {811--825},
  year    = {2018}
}

@misc{hjort2011,
  author = {Hjort, Nils Lid and Pollard, David},
  title  = {Asymptotics for minimisers of convex processes},
  year   = {2011},
  note   = {arXiv:1107.3806 (statistical research report, University of Oslo, 1993)}
}

@article{hunter2004,
  author  = {Hunter, David R. and Lange, Kenneth},
  title   = {A tutorial on {MM} algorithms},
  journal = {The American Statistician},
  volume  = {58},
  number  = {1},
  pages   = {30--37},
  year    = {2004}
}

@book{westfall1993,
  author    = {Westfall, Peter H. and Young, S. Stanley},
  title     = {Resampling-Based Multiple Testing: Examples and Methods for $p$-Value Adjustment},
  publisher = {Wiley},
  address   = {New York},
  year      = {1993}
}
\bibliographystyle{plainnat}   

\clearpage

\appendix
\counterwithin{figure}{section}
\counterwithin{table}{section}
\counterwithin{equation}{section}
\section{Implementation details and the NHANES data}\label{app:impl}
We emphasize that $\gamma$--OMP is programmed using \textit{R}, but the computationally heavy parts of $\gamma$--OMP (vM regression, and permutation based testing) are implemented in \textit{C++}. LASSO and ALASSO are implemented in \textit{R} and call the \textit{glmnet()} function, which is written in \textit{C++}, repetitively, at each value of $\lambda$.

Table \ref{tab:dictionary} presents some information regarding the predictor variables used in the NHANES bedtime study. The correlations among the pairs of variables range between -0.5 and 0.9, with only 1.11\% of them being greater than 0.5, in absolute value, and 65.5\% of them being statistically significant.

\begin{table}[p]
\centering
\scriptsize
\setlength{\tabcolsep}{3.5pt}
\renewcommand{\arraystretch}{0.9}
\caption{Predictor variables of the NHANES bedtime data ($n = 5,586$, $p = 59$). For continuous variables the mean (SD) and range are given; for binary variables the percentage of values coded as 1.}
\label{tab:dictionary}
\makebox[\textwidth][c]{%
\begin{tabularx}{1.0\textwidth}{@{}l X l r r@{}}
\toprule
Variable & Description & Coding & Mean (SD) / \% & Range \\
\midrule
\multicolumn{5}{@{}l}{\textit{Demographics}} \\
\texttt{RIAGENDR} & Gender & 1 = male & 49.2\% &  \\
\texttt{RIDAGEYR} & Age in years at screening & -- & 50.48 (17.26) & 20--80 \\
\texttt{RIDEXMON} & Six month time period & 1 = Nov--Apr & 52.1\% &  \\
\texttt{INDFMPIR} & Ratio of family income to poverty & -- & 2.67 (1.64) & 0--5 \\
\addlinespace[2pt]
\multicolumn{5}{@{}l}{\textit{Body measures}} \\
\texttt{BMXWT} & Weight (kg) & -- & 83.81 (22.00) & 36.9--204.6 \\
\texttt{BMXHT} & Standing Height (cm) & -- & 167.13 (9.93) & 139.7--198.7 \\
\texttt{BMXLEG} & Upper Leg Length (cm) & -- & 39.22 (3.76) & 26--52.5 \\
\texttt{BMXARML} & Upper Arm Length (cm) & -- & 37.69 (2.85) & 29.6--49.9 \\
\texttt{BMXARMC} & Arm Circumference (cm) & -- & 33.73 (5.21) & 17.9--57.2 \\
\texttt{BMXWAIST} & Waist Circumference (cm) & -- & 101.08 (16.84) & 57.9--178 \\
\texttt{BMXHIP} & Hip Circumference (cm) & -- & 107.50 (14.17) & 77--179 \\
\addlinespace[2pt]
\multicolumn{5}{@{}l}{\textit{Blood pressure}} \\
\texttt{SBP} & Systolic BP, mean of 3 readings (mm Hg) & -- & 124.20 (18.57) & 78.67--218.67 \\
\texttt{DBP} & Diastolic BP, mean of 3 readings (mm Hg) & -- & 74.58 (11.34) & 41.33--128 \\
\addlinespace[2pt]
\multicolumn{5}{@{}l}{\textit{Complete blood count}} \\
\texttt{LBDLYMNO} & Lymphocyte number (1000 cells/$\mu$L) & -- & 2.26 (4.93) & 0.2--358.8 \\
\texttt{LBDMONO} & Monocyte number (1000 cells/$\mu$L) & -- & 0.58 (0.21) & 0.1--6.7 \\
\texttt{LBDNENO} & Segmented neutrophils num (1000 cell/$\mu$L) & -- & 4.18 (1.70) & 0.4--35.2 \\
\texttt{LBDEONO} & Eosinophils number (1000 cells/$\mu$L) & -- & 0.20 (0.16) & 0--3.2 \\
\texttt{LBDBANO} & Basophils number (1000 cells/$\mu$L) & -- & 0.05 (0.05) & 0--0.4 \\
\texttt{LBXRBCSI} & Red blood cell count (million cells/$\mu$L) & -- & 4.72 (0.49) & 2.85--7.97 \\
\texttt{LBXHGB} & Hemoglobin (g/dL) & -- & 14.02 (1.53) & 5.4--19.9 \\
\texttt{LBXMCVSI} & Mean cell volume (fL) & -- & 88.54 (6.12) & 35.4--113.1 \\
\texttt{LBXRDW} & Red cell distribution width (\%) & -- & 13.87 (1.38) & 11.3--29.6 \\
\texttt{LBXPLTSI} & Platelet count (1000 cells/$\mu$L) & -- & 244.73 (64.95) & 48--662 \\
\texttt{LBXMPSI} & Mean platelet volume (fL) & -- & 8.27 (0.90) & 5.4--13 \\
\texttt{LBXNRBC} & Nucleated red blood cells (/100 WBC) & -- & 0.08 (0.08) & 0--2.3 \\
\addlinespace[2pt]
\multicolumn{5}{@{}l}{\textit{Biochemistry}} \\
\texttt{LBXSATSI} & Alanine Aminotransferase (ALT) (U/L) & -- & 22.25 (18.69) & 3--682 \\
\texttt{LBXSAL} & Albumin, refrigerated serum (g/dL) & -- & 4.07 (0.34) & 2.1--5.3 \\
\texttt{LBXSAPSI} & Alkaline Phosphatase (ALP) (IU/L) & -- & 77.33 (26.67) & 16--638 \\
\texttt{LBXSASSI} & Aspartate Aminotransferase (AST) (U/L) & -- & 21.82 (13.66) & 7--489 \\
\texttt{LBXSC3SI} & Bicarbonate (mmol/L) & -- & 25.44 (2.43) & 15--38 \\
\texttt{LBXSBU} & Blood Urea Nitrogen (mg/dL) & -- & 14.87 (5.81) & 2--71 \\
\texttt{LBXSCLSI} & Chloride (mmol/L) & -- & 101.35 (2.83) & 84--117 \\
\texttt{LBXSCK} & Creatine Phosphokinase (CPK) (IU/L) & -- & 169.32 (291.25) & 11--12795 \\
\texttt{LBXSCR} & Creatinine, refrigerated serum (mg/dL) & -- & 0.90 (0.46) & 0.25--14.97 \\
\texttt{LBXSGL} & Glucose, refrigerated serum (mg/dL) & -- & 101.56 (35.99) & 39--626 \\
\texttt{LBXSGTSI} & Gamma Glutamyl Transferase (GGT) (IU/L) & -- & 31.53 (42.72) & 4--1192 \\
\texttt{LBXSIR} & Iron, refrigerated serum ($\mu$g/dL) & -- & 86.65 (35.62) & 8--476 \\
\texttt{LBXSLDSI} & Lactate Dehydrogenase (LDH) (IU/L) & -- & 158.22 (35.07) & 51--779 \\
\texttt{LBXSPH} & Phosphorus (mg/dL) & -- & 3.56 (0.53) & 1.6--9.6 \\
\texttt{LBXSKSI} & Potassium (mmol/L) & -- & 4.08 (0.36) & 2.8--7.1 \\
\texttt{LBXSNASI} & Sodium (mmol/L) & -- & 140.52 (2.60) & 124--150 \\
\texttt{LBXSTB} & Total Bilirubin (mg/dL) & -- & 0.46 (0.28) & 0.1--3.8 \\
\texttt{LBXSCA} & Total Calcium (mg/dL) & -- & 9.27 (0.38) & 6.6--12.3 \\
\texttt{LBXSCH} & Cholesterol, refrigerated serum (mg/dL) & -- & 186.26 (40.98) & 72--438 \\
\texttt{LBXSTP} & Total Protein (g/dL) & -- & 7.14 (0.45) & 4.4--10 \\
\texttt{LBXSTR} & Triglycerides, refrig serum (mg/dL) & -- & 135.78 (89.86) & 25--1529 \\
\texttt{LBXSUA} & Uric acid (mg/dL) & -- & 5.40 (1.46) & 1.6--15.1 \\
\addlinespace[2pt]
\multicolumn{5}{@{}l}{\textit{Lifestyle}} \\
\texttt{SMQ020} & Smoked at least 100 cigarettes in life & 1 = yes & 42.0\% &  \\
\texttt{ALQ111} & Ever had a drink of any kind of alcohol & 1 = yes & 91.6\% &  \\
\texttt{PAQ605} & Vigorous work activity & 1 = yes & 26.3\% &  \\
\texttt{PAQ620} & Moderate work activity & 1 = yes & 46.2\% &  \\
\texttt{PAQ635} & Walk or bicycle & 1 = yes & 22.7\% &  \\
\texttt{PAQ650} & Vigorous recreational activities & 1 = yes & 25.0\% &  \\
\texttt{PAQ665} & Moderate recreational activities & 1 = yes & 42.5\% &  \\
\texttt{PAD680} & Minutes sedentary activity & -- & 336.77 (201.66) & 0--1200 \\
\addlinespace[2pt]
\multicolumn{5}{@{}l}{\textit{Work}} \\
\texttt{EMPLOYED} & Employed: has a job or business (from OCD150) & 1 = employed & 60.2\% &  \\
\texttt{WORK\_EVENING\_NIGHT} & Works evenings or nights (from OCQ670) & 1 = yes & 6.7\% &  \\
\texttt{WORK\_EARLY\_MORNING} & Works early mornings (from OCQ670) & 1 = yes & 9.1\% &  \\
\texttt{WORK\_VARIABLE} & Variable work schedule (from OCQ670) & 1 = yes & 20.9\% &  \\
\bottomrule
\end{tabularx}}

\vspace{2pt}
\parbox{\linewidth}{\scriptsize Binary covariates: 1 = male for sex, 1 = examined November--April
for the six-month period, 1 = yes otherwise. Work-schedule indicators are 0 for other schedules
and for participants without a job. Blood pressure is the mean of three readings.}
\end{table}

\begin{figure}[!ht]
\centering
\includegraphics[scale = 0.75]{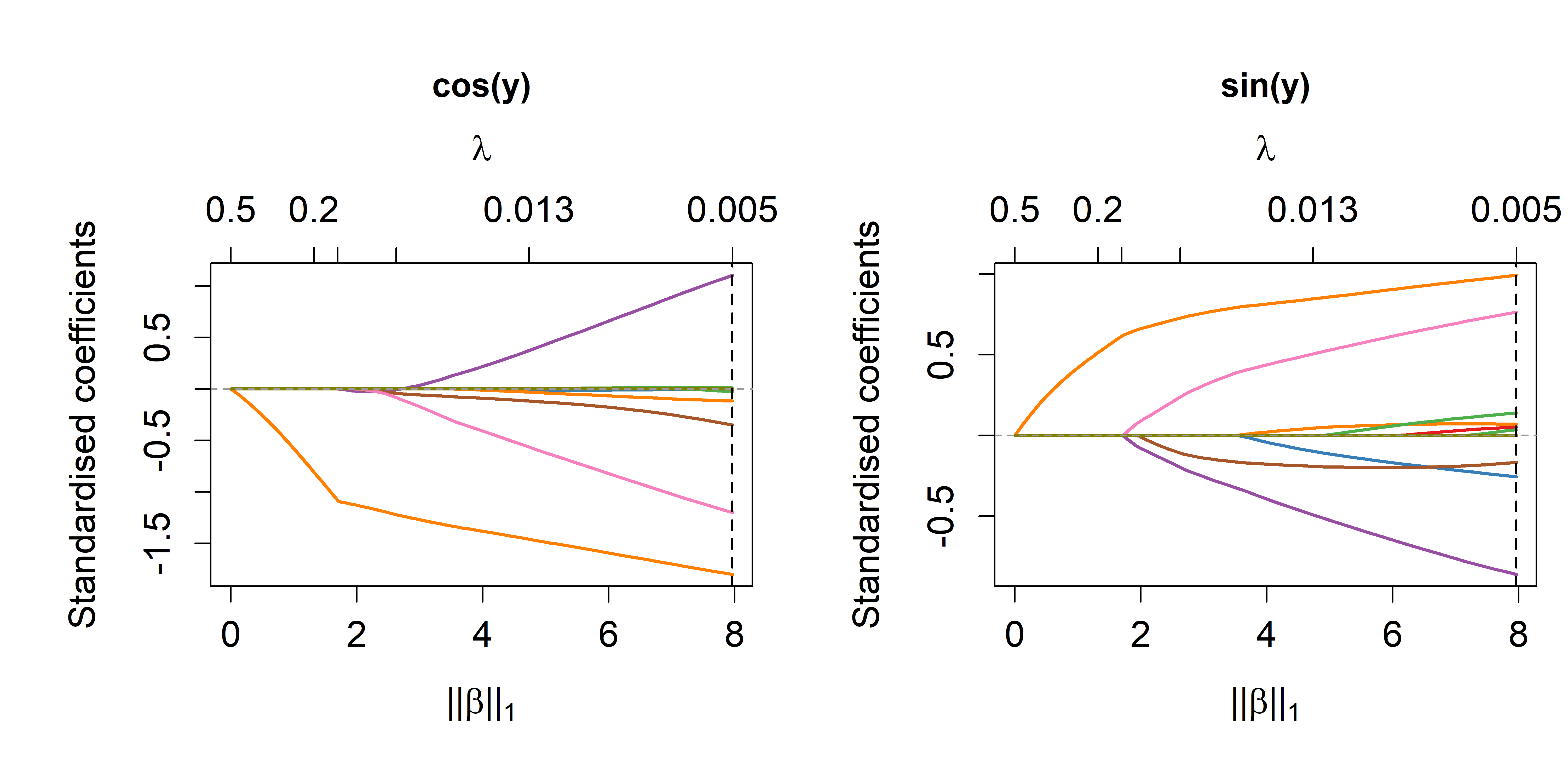}
\caption{
Path plot of ALASSO as a function of $\lambda$ for the NHANES dataset.}
\label{app:pathplot}
\end{figure}

\begin{table}[p]
\centering
\scriptsize
\setlength{\tabcolsep}{2pt}
\renewcommand{\arraystretch}{1}
\caption{Bootstrap selection frequencies (\%, 100 bootstrap samples) of the variables for the $p$--value and the eBIC based circular $\gamma$--OMP. Frequencies of at least 80\% are shown in bold.}
\label{app:selection}
\begin{tabular}{@{}l p{7cm} r r@{}}
\toprule
Variable & Description & $p$--value & eBIC \\
\midrule
\multicolumn{4}{@{}l}{\textit{Demographics}} \\
\texttt{RIAGENDR} & Gender & 20 & 18 \\
\texttt{RIDAGEYR} & Age in years at screening & \textbf{100} & \textbf{100} \\
\texttt{RIDEXMON} & Six month time period & 40 & 22 \\
\texttt{INDFMPIR} & Ratio of family income to poverty & 21 & 19 \\
\addlinespace[2pt]
\multicolumn{4}{@{}l}{\textit{Body measures}} \\
\texttt{BMXWT} & Weight (kg) & 0 & 0 \\
\texttt{BMXHT} & Standing Height (cm) & 1 & 1 \\
\texttt{BMXLEG} & Upper Leg Length (cm) & 10 & 10 \\
\texttt{BMXARML} & Upper Arm Length (cm) & 5 & 2 \\
\texttt{BMXARMC} & Arm Circumference (cm) & 13 & 9 \\
\texttt{BMXWAIST} & Waist Circumference (cm) & 3 & 1 \\
\texttt{BMXHIP} & Hip Circumference (cm) & 1 & 1 \\
\addlinespace[2pt]
\multicolumn{4}{@{}l}{\textit{Blood pressure}} \\
\texttt{SBP} & Systolic BP, mean of 3 readings (mm Hg) & 1 & 0 \\
\texttt{DBP} & Diastolic BP, mean of 3 readings (mm Hg) & 16 & 14 \\
\addlinespace[2pt]
\multicolumn{4}{@{}l}{\textit{Complete blood count}} \\
\texttt{LBDLYMNO} & Lymphocyte number (1000 cells/$\mu$L) & 3 & 1 \\
\texttt{LBDMONO} & Monocyte number (1000 cells/$\mu$L) & \textbf{81} & 73 \\
\texttt{LBDNENO} & Segmented neutrophils num (1000 cell/$\mu$L) & 78 & 67 \\
\texttt{LBDEONO} & Eosinophils number (1000 cells/$\mu$L) & 4 & 1 \\
\texttt{LBDBANO} & Basophils number (1000 cells/$\mu$L) & 29 & 22 \\
\texttt{LBXRBCSI} & Red blood cell count (million cells/$\mu$L) & 14 & 13 \\
\texttt{LBXHGB} & Hemoglobin (g/dL) & 2 & 2 \\
\texttt{LBXMCVSI} & Mean cell volume (fL) & 1 & 0 \\
\texttt{LBXRDW} & Red cell distribution width (\%) & 30 & 25 \\
\texttt{LBXPLTSI} & Platelet count (1000 cells/$\mu$L) & 16 & 7 \\
\texttt{LBXMPSI} & Mean platelet volume (fL) & 4 & 2 \\
\texttt{LBXNRBC} & Nucleated red blood cells (/100 WBC) & 6 & 3 \\
\addlinespace[2pt]
\multicolumn{4}{@{}l}{\textit{Biochemistry}} \\
\texttt{LBXSATSI} & Alanine Aminotransferase (ALT) (U/L) & 4 & 3 \\
\texttt{LBXSAL} & Albumin, refrigerated serum (g/dL) & 1 & 1 \\
\texttt{LBXSAPSI} & Alkaline Phosphatase (ALP) (IU/L) & 6 & 5 \\
\texttt{LBXSASSI} & Aspartate Aminotransferase (AST) (U/L) & 3 & 0 \\
\texttt{LBXSC3SI} & Bicarbonate (mmol/L) & 20 & 16 \\
\texttt{LBXSBU} & Blood Urea Nitrogen (mg/dL) & 1 & 0 \\
\texttt{LBXSCLSI} & Chloride (mmol/L) & 13 & 9 \\
\texttt{LBXSCK} & Creatine Phosphokinase (CPK) (IU/L) & 43 & 27 \\
\texttt{LBXSCR} & Creatinine, refrigerated serum (mg/dL) & 1 & 1 \\
\texttt{LBXSGL} & Glucose, refrigerated serum (mg/dL) & \textbf{80} & 75 \\
\texttt{LBXSGTSI} & Gamma Glutamyl Transferase (GGT) (IU/L) & 14 & 10 \\
\texttt{LBXSIR} & Iron, refrigerated serum ($\mu$g/dL) & 13 & 7 \\
\texttt{LBXSLDSI} & Lactate Dehydrogenase (LDH) (IU/L) & 65 & 53 \\
\texttt{LBXSPH} & Phosphorus (mg/dL) & 8 & 4 \\
\texttt{LBXSKSI} & Potassium (mmol/L) & 25 & 11 \\
\texttt{LBXSNASI} & Sodium (mmol/L) & 0 & 0 \\
\texttt{LBXSTB} & Total Bilirubin (mg/dL) & 2 & 1 \\
\texttt{LBXSCA} & Total Calcium (mg/dL) & 5 & 2 \\
\texttt{LBXSCH} & Cholesterol, refrigerated serum (mg/dL) & 5 & 2 \\
\texttt{LBXSTP} & Total Protein (g/dL) & 13 & 7 \\
\texttt{LBXSTR} & Triglycerides, refrig serum (mg/dL) & 0 & 0 \\
\texttt{LBXSUA} & Uric acid (mg/dL) & 21 & 15 \\
\addlinespace[2pt]
\multicolumn{4}{@{}l}{\textit{Lifestyle}} \\
\texttt{SMQ020} & Smoked at least 100 cigarettes in life & 36 & 28 \\
\texttt{ALQ111} & Ever had a drink of any kind of alcohol & \textbf{81} & 69 \\
\texttt{PAQ605} & Vigorous work activity & 59 & 55 \\
\texttt{PAQ620} & Moderate work activity & 18 & 14 \\
\texttt{PAQ635} & Walk or bicycle & 10 & 5 \\
\texttt{PAQ650} & Vigorous recreational activities & 13 & 8 \\
\texttt{PAQ665} & Moderate recreational activities & 12 & 7 \\
\texttt{PAD680} & Minutes sedentary activity & \textbf{100} & \textbf{100} \\
\addlinespace[2pt]
\multicolumn{4}{@{}l}{\textit{Work}} \\
\texttt{EMPLOYED} & Employed: has a job or business (from OCD150) & \textbf{100} & \textbf{100} \\
\texttt{WORK\_EVENING\_NIGHT} & Works evenings or nights (from OCQ670) & \textbf{100} & \textbf{100} \\
\texttt{WORK\_EARLY\_MORNING} & Works early mornings (from OCQ670) & \textbf{100} & \textbf{100} \\
\texttt{WORK\_VARIABLE} & Variable work schedule (from OCQ670) & \textbf{100} & \textbf{100} \\
\bottomrule
\end{tabular}
\end{table}

\clearpage
\section{Theory: detailed statements, proofs and illustrations}\label{app:theory}

This appendix collects every theorem, lemma, proposition and theoretical claim of the paper, restates each one with all of its assumptions, and proves it step by step. Where the paper cites a general result, this appendix states that result in the form needed here and shows how the von Mises model meets its conditions. Each part is illustrated by a figure, drawn either from the exact functions involved or from a small simulation whose design is given in the caption. Along the way five results go beyond the paper. First, the quadratic model with scalar weights $w_i=A(\kappa_i)/\kappa_i$ used by the circular LASSO is a \emph{global} upper bound of the objective, so every full step decreases it and the step-halving safeguard is never triggered (Theorem~\ref{tc:thm:major}). Second, the maximum likelihood estimator exists if and only if the data admit no ``recession direction'', which can be checked by a linear programme (Theorem~\ref{tc:thm:exist}). Third, the first permutation test of the circular $\gamma$--OMP becomes exact, at no extra cost, if the candidate is re-selected inside every permutation (Proposition~\ref{tc:prop:reselect}). Fourth, $A=I_1/I_0$ is strictly concave, so both curvature eigenvalues decrease in $\kappa$ (Theorem~\ref{tc:thm:Aconc}). Fifth, the greedy approximation guarantees, checked against \citet{elenberg2018}, hold for grouped coefficients on the restricted domain where the fitted concentrations are bounded, with a sharper constant than the one stated in the paper (Theorem~\ref{tc:thm:greedy}).
\subsection{How to read this appendix}\label{tc:sec:intro}

Each section below treats one result of the paper. A result is first stated precisely, followed by a short \emph{intuition}, a \emph{plan of the proof} when the proof has several steps, the proof itself, and a figure. Table~\ref{tc:tab:map} lists where each statement of the paper is treated here.

\begin{table}[ht]
\centering
\footnotesize
\caption{Where each result of the paper is treated in this appendix.}\label{tc:tab:map}
\begin{tabular}{@{}lll@{}}
\toprule
Paper & Content & Here \\
\midrule
Remark 1 & rotation equivariance & Proposition~\ref{tc:prop:rot} \\
Lemma 1 & gradient and Hessian of $\log I_0(\|\beeta\|)$ & Lemma~\ref{tc:lem:hess}, Corollaries~\ref{tc:cor:expfam}--\ref{tc:cor:concave} \\
Lemma 2 & $A'(\kappa)<A(\kappa)/\kappa\le 1/2$ & Lemma~\ref{tc:lem:eig} \\
\S2.1.2 & both eigenvalues decrease in $\kappa$ & Lemma~\ref{tc:lem:eig}, Theorem~\ref{tc:thm:Aconc} (new) \\
\S2.1.2 & curvature bounds, condition numbers & Proposition~\ref{tc:prop:curv}, Corollaries~\ref{tc:cor:smooth}--\ref{tc:cor:cond} \\
\S2.1.2 & non-existence of the MLE (``separation'') & Theorem~\ref{tc:thm:exist} \\
Proposition 1 & consistency and asymptotic normality of the MLE & Theorem~\ref{tc:thm:asym} \\
\S3.1 & working response, \textsf{glmnet} penalty conversion & Lemmas~\ref{tc:lem:quad}--\ref{tc:lem:glmnet} \\
Remark 3 & scalar weights $w_i$ & Theorem~\ref{tc:thm:major} (new: global majoriser) \\
Proposition 2 & descent direction and fixed points & Proposition~\ref{tc:prop:descent}, Theorem~\ref{tc:thm:conv} \\
\S3.3 & $\lambda_{\max}$, back-transformation & Proposition~\ref{tc:prop:lmax}, Lemma~\ref{tc:lem:back} \\
\S3.4 & adaptive LASSO: rescaling, KKT, \textsf{glmnet} & Lemmas~\ref{tc:lem:adresc}--\ref{tc:lem:adglm} \\
Proposition 3 & oracle property of the adaptive LASSO & Theorem~\ref{tc:thm:oracle} \\
\S4.2 & association measure equals the score & Lemma~\ref{tc:lem:score} \\
\S4.3 & QR step, VIF, permanent removal & Lemmas~\ref{tc:lem:vif}--\ref{tc:lem:mono} \\
\S4.4 & permutation $p$--values & Propositions~\ref{tc:prop:perm}--\ref{tc:prop:reselect} \\
\S4.5 & extended BIC & Lemma~\ref{tc:lem:ebic}, Proposition~\ref{tc:prop:gamma} \\
\S4.6 & greedy approximation guarantees & Theorems~\ref{tc:thm:elen}--\ref{tc:thm:greedy}, Corollary~\ref{tc:cor:greedy} \\
\bottomrule
\end{tabular}
\end{table}

The figures were produced in Python. Exact functions (Bessel ratios, bounds) were evaluated on fine grids. The simulations state their design, sample sizes and number of replicates in the captions, and every number quoted in the text below is one that those computations printed. Figures that show a simulation illustrate a theorem; they are not part of its proof.

\subsection{Setting, notation and facts about Bessel functions}\label{tc:sec:prelim}

\subsubsection{The model}

The responses are angles $\theta_1,\dots,\theta_n$, written as unit vectors $\by_i=(\cos\theta_i,\sin\theta_i)^\top$. The $i$-th row of the design is $\bx_i=(1,x_{i1},\dots,x_{ip})^\top\in\R^{q}$ with $q=p+1$, and $\bX$ is the $n\times q$ matrix with rows $\bx_i^\top$. The coefficient matrix $\bB$ is $q\times2$ with rows $\bbeta_0^\top,\dots,\bbeta_p^\top$, $\bbeta_j\in\R^2$. Throughout,
\begin{equation}\label{tc:eq:defs}
\beeta_i=\bB^\top\bx_i\in\R^2,\qquad \kappa_i=\|\beeta_i\|,\qquad \bu_i=\beeta_i/\kappa_i,\qquad
A(\kappa)=\frac{I_1(\kappa)}{I_0(\kappa)},\qquad \bmm_i=A(\kappa_i)\bu_i ,
\end{equation}
and, given $\bx_i$, $\theta_i$ follows the von Mises distribution with mean direction $\bu_i$ and concentration $\kappa_i$. Its density with respect to arc length is
\begin{equation}\label{tc:eq:dens}
f(\by\mid\beeta)=\frac{\exp(\beeta^\top\by)}{2\pi I_0(\|\beeta\|)},\qquad \by\in\mathbb S^1 ,
\end{equation}
and the log-likelihood is
\begin{equation}\label{tc:eq:ll}
\ell(\bB)=\sum_{i=1}^n\bigl\{\beeta_i^\top\by_i-c(\beeta_i)\bigr\}-n\log(2\pi),\qquad c(\beeta)=\log I_0(\|\beeta\|).
\end{equation}
When $\beeta_i=\bm 0$ the direction $\bu_i$ is undefined, but $\bmm_i=\bm0$ and every formula below that involves $\bu_i$ only through $\bmm_i$ or through $\bW_i$ extends continuously.

\subsubsection{Vectorisation and Kronecker products}

We use the \emph{column-stacked} vectorisation $\vect(\bB)=(\beta_{01},\dots,\beta_{p1},\beta_{02},\dots,\beta_{p2})^\top\in\R^{2q}$, that is, first the column of cosine coefficients, then the column of sine coefficients. With $\bZ_i=\bI_2\otimes\bx_i^\top$ (a $2\times 2q$ matrix),
\begin{equation}\label{tc:eq:Z}
\beeta_i=\bB^\top\bx_i=\begin{pmatrix}\bx_i^\top\bB_{\cdot1}\\ \bx_i^\top\bB_{\cdot2}\end{pmatrix}=\bZ_i\vect(\bB).
\end{equation}
Three rules are used repeatedly: the mixed-product rule $(\bm P\otimes\bQ)(\bR\otimes\bS)=\bm P\bR\otimes\bQ\bS$; the identity $(\bm P\otimes\bQ)\vect(\bV)=\vect(\bQ\bV\bm P^\top)$; and the following lemma.

\begin{aplemma}\label{tc:lem:quadform}
For a $q\times 2$ matrix $\bV$, a vector $\bx\in\R^q$ and a symmetric $2\times2$ matrix $\bW$,
\[
\vect(\bV)^\top(\bW\otimes\bx\bx^\top)\vect(\bV)=(\bV^\top\bx)^\top\bW(\bV^\top\bx).
\]
Consequently $\vect(\bV)^\top(\bI_2\otimes\bX^\top\bX)\vect(\bV)=\sum_i\|\bV^\top\bx_i\|^2=\|\bX\bV\|_F^2$.
\end{aplemma}

\begin{proof}
By the second rule, $(\bW\otimes\bx\bx^\top)\vect(\bV)=\vect(\bx\bx^\top\bV\bW^\top)=\vect(\bx\bx^\top\bV\bW)$. Since $\vect(\bm P)^\top\vect(\bQ)=\tr(\bm P^\top\bQ)$,
the quadratic form equals $\tr(\bV^\top\bx\bx^\top\bV\bW)=\bx^\top\bV\bW\bV^\top\bx=(\bV^\top\bx)^\top\bW(\bV^\top\bx)$, where we used the cyclic property of the trace. The second statement follows with $\bW=\bI_2$, summed over $i$.
\end{proof}

\subsubsection{Facts about modified Bessel functions}

\begin{aplemma}\label{tc:lem:bessel}
Let $I_\nu(\kappa)=\sum_{k\ge0}(\kappa/2)^{2k+\nu}/\{k!\,(k+\nu)!\}$ for integer $\nu\ge0$. Then for $\kappa>0$:
\begin{enumerate}
\item[(i)] $I_0'=I_1$ and $I_1'=I_0-I_1/\kappa$;
\item[(ii)] $A'(\kappa)=1-A(\kappa)/\kappa-A(\kappa)^2$ \quad (a Riccati equation);
\item[(iii)] $I_2(\kappa)=I_0(\kappa)-(2/\kappa)I_1(\kappa)$;
\item[(iv)] $I_\nu(\kappa)=\pi^{-1}\int_0^\pi e^{\kappa\cos t}\cos(\nu t)\,dt$, so $\int_0^{2\pi}e^{\kappa\cos(\theta-\omega)}d\theta=2\pi I_0(\kappa)$;
\item[(v)] $A(\kappa)=\kappa/2-\kappa^3/16+O(\kappa^5)$ as $\kappa\to0$;
\item[(vi)] $A(\kappa)=1-\frac{1}{2\kappa}-\frac{1}{8\kappa^2}+O(\kappa^{-3})$ as $\kappa\to\infty$, hence $A(\kappa)/\kappa=\kappa^{-1}+O(\kappa^{-2})$ and $A'(\kappa)=\frac{1}{2\kappa^2}+O(\kappa^{-3})$.
\end{enumerate}
\end{aplemma}

\begin{proof}
(i) Differentiate the series term by term (it converges uniformly on compacts): $I_0'(\kappa)=\sum_{k\ge1}k(\kappa/2)^{2k-1}/(k!)^2=\sum_{m\ge0}(\kappa/2)^{2m+1}/\{m!(m+1)!\}=I_1$. Similarly $(\kappa I_1)'=\kappa I_0$, i.e.\ $I_1'=I_0-I_1/\kappa$.

(ii) By the quotient rule and (i), $A'=(I_1'I_0-I_1I_0')/I_0^2=(I_0-I_1/\kappa)/I_0-A^2=1-A/\kappa-A^2$.

(iii) From the series,
\[
I_0-\tfrac{2}{\kappa}I_1=\sum_{k\ge0}\Bigl(\frac\kappa2\Bigr)^{2k}\Bigl\{\frac{1}{(k!)^2}-\frac{1}{k!(k+1)!}\Bigr\}=\sum_{k\ge1}\Bigl(\frac\kappa2\Bigr)^{2k}\frac{k}{k!(k+1)!}=\sum_{m\ge0}\frac{(\kappa/2)^{2m+2}}{m!(m+2)!}=I_2 .
\]

(iv) Expand $e^{\kappa\cos t}=\sum_r\kappa^r\cos^r t/r!$ and integrate term by term; this is the standard integral representation \citep[9.6.19]{abramowitz1964}. The second statement follows by periodicity and symmetry of the cosine.

(v) $I_0=1+\kappa^2/4+O(\kappa^4)$ and $I_1=\kappa/2+\kappa^3/16+O(\kappa^5)$, so $A=(\kappa/2+\kappa^3/16)(1-\kappa^2/4)+O(\kappa^5)=\kappa/2-\kappa^3/16+O(\kappa^5)$.

(vi) The large-argument expansion $I_\nu(\kappa)=e^\kappa(2\pi\kappa)^{-1/2}\{1-(\mu-1)/(8\kappa)+(\mu-1)(\mu-9)/(2(8\kappa)^2)-\dots\}$ with $\mu=4\nu^2$ \citep[9.7.1]{abramowitz1964} gives $I_0\propto1+\frac{1}{8\kappa}+\frac{9}{128\kappa^2}$ and $I_1\propto1-\frac{3}{8\kappa}-\frac{15}{128\kappa^2}$, up to $O(\kappa^{-3})$. Dividing, $A=1-\frac{1}{2\kappa}-\frac{1}{8\kappa^2}+O(\kappa^{-3})$. Then $A^2=1-\frac1\kappa+O(\kappa^{-3})$ and $A/\kappa=\frac1\kappa-\frac1{2\kappa^2}+O(\kappa^{-3})$, and (ii) gives $A'=\frac1{2\kappa^2}+O(\kappa^{-3})$.
\end{proof}

\subsubsection{The mean and covariance of a von Mises vector}

\begin{aplemma}\label{tc:lem:moments}
If $\by=(\cos\theta,\sin\theta)^\top$ with $\theta\sim\mathrm{vM}(\omega,\kappa)$, $\kappa>0$, $\bu=(\cos\omega,\sin\omega)^\top$ and $\bu^\perp=(-\sin\omega,\cos\omega)^\top$, then
\[
\E(\by)=A(\kappa)\bu,\qquad
\Cov(\by)=\bW:=A'(\kappa)\,\bu\bu^\top+\frac{A(\kappa)}{\kappa}\,\bu^\perp\bu^{\perp\top}
=A'(\kappa)\,\bu\bu^\top+\frac{A(\kappa)}{\kappa}\bigl(\bI_2-\bu\bu^\top\bigr).
\]
\end{aplemma}

\begin{proof}
Let $\varepsilon=\theta-\omega\sim\mathrm{vM}(0,\kappa)$ and $\bm e=(\cos\varepsilon,\sin\varepsilon)^\top$, so that $\by=\bR(\omega)\bm e$ with $\bR(\omega)=[\bu,\bu^\perp]$ the rotation by $\omega$. By Lemma~\ref{tc:lem:bessel}(iv), $\E\cos(\nu\varepsilon)=I_\nu(\kappa)/I_0(\kappa)$, and $\E\sin(\nu\varepsilon)=0$ because the density of $\varepsilon$ is even. Hence:
\begin{itemize}
\item $\E\cos\varepsilon=A$, $\E\sin\varepsilon=0$, so $\E\by=\bR(\omega)(A,0)^\top=A\bu$.
\item $\Var(\cos\varepsilon)=\E\cos^2\varepsilon-A^2=\tfrac12\{1+I_2/I_0\}-A^2=\tfrac12\{2-2A/\kappa\}-A^2=1-A/\kappa-A^2=A'$, using Lemma~\ref{tc:lem:bessel}(iii) and (ii).
\item $\Var(\sin\varepsilon)=\E\sin^2\varepsilon=\tfrac12\{1-I_2/I_0\}=A/\kappa$.
\item $\Cov(\cos\varepsilon,\sin\varepsilon)=\E\{\cos\varepsilon\sin\varepsilon\}=\tfrac12\E\sin2\varepsilon=0$.
\end{itemize}
So $\Cov(\bm e)=\diag(A',A/\kappa)$ and $\Cov(\by)=\bR(\omega)\diag(A',A/\kappa)\bR(\omega)^\top=A'\bu\bu^\top+(A/\kappa)\bu^\perp\bu^{\perp\top}$. Finally $\bu\bu^\top+\bu^\perp\bu^{\perp\top}=\bI_2$ because $\{\bu,\bu^\perp\}$ is an orthonormal basis.
\end{proof}

\begin{figure}[ht]
\centering
\includegraphics[width=\textwidth]{\figdir 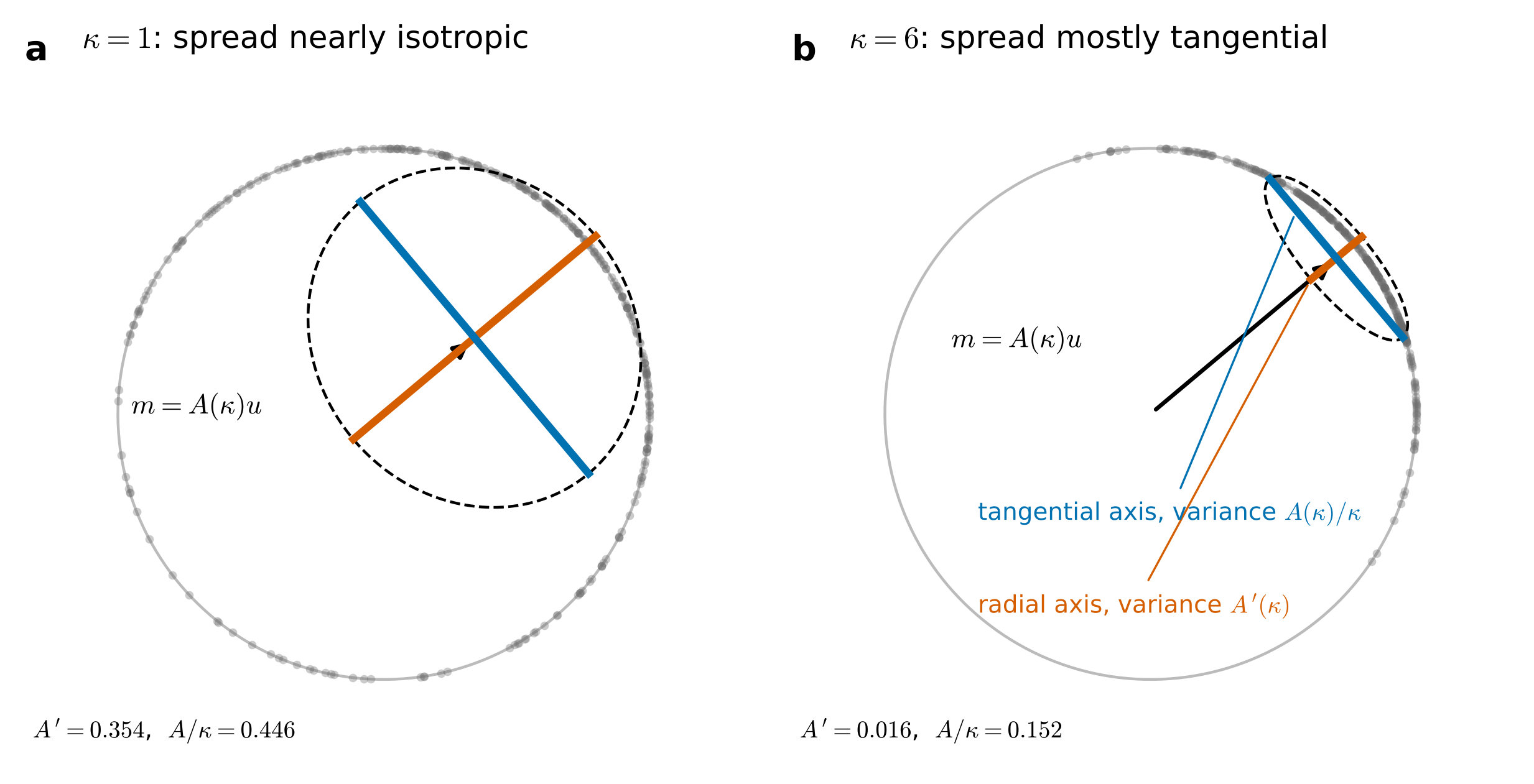}
\caption{Geometry of Lemma~\ref{tc:lem:moments}. Grey points: 300 draws from $\mathrm{vM}(40^\circ,\kappa)$ on the unit circle. Black arrow: the mean vector $\bmm=A(\kappa)\bu$. Dashed ellipse: one standard deviation of $\Cov(\by)$ around $\bmm$, with its radial axis (variance $A'(\kappa)$, vermilion) and tangential axis (variance $A(\kappa)/\kappa$, blue). At $\kappa=1$ the two variances are $0.354$ and $0.446$; at $\kappa=6$ they are $0.016$ and $0.152$, a ratio of almost ten.}
\label{tc:fig:geom}
\end{figure}

\begin{intuition}
The variance of $\by$ splits into a \emph{radial} part, along the mean direction, and a \emph{tangential} part, along the circle (Figure~\ref{tc:fig:geom}). On the unit circle a point can move only a little radially (its projection on $\bu$ is $\cos\varepsilon$, which varies to second order in $\varepsilon$), but a lot tangentially ($\sin\varepsilon$ varies to first order). This is why $A'(\kappa)\approx 1/(2\kappa^2)$ is much smaller than $A(\kappa)/\kappa\approx1/\kappa$ for large $\kappa$. The same two numbers reappear as the eigenvalues of the Hessian (Section~\ref{tc:sec:hess}), as the Fisher information for the concentration and the direction (Remark~\ref{tc:rem:polar}), and as the curvature constants of the greedy guarantees (Section~\ref{tc:sec:greedy}).
\end{intuition}

\subsection{Rotation equivariance}\label{tc:sec:rot}

The zero direction of an angle is a convention (midnight, north, the $x$-axis). A method for circular data should not depend on it.

\begin{approposition}[Paper: Remark 1]\label{tc:prop:rot}
Let $\bR$ be a rotation of the plane by an angle $\phi$ and replace every response by $\by_i'=\bR\by_i$ (that is, $\theta_i'=\theta_i+\phi$). Write $\ell_{\bY}$ and $\ell_{\bY'}$ for the two log-likelihoods. Then:
\begin{enumerate}
\item[(a)] $\ell_{\bY'}(\bB\bR^\top)=\ell_{\bY}(\bB)$ for every $\bB$; the map $\bB\mapsto\bB\bR^\top$ is a bijection that rotates every row, $\bbeta_j\mapsto\bR\bbeta_j$, and keeps $\|\bbeta_j\|$ and every $\kappa_i$;
\item[(b)] $\hat\bB$ maximises $\ell_{\bY}$ if and only if $\hat\bB\bR^\top$ maximises $\ell_{\bY'}$;
\item[(c)] the same holds for the LASSO and adaptive LASSO objectives, provided the adaptive weights come from an equivariant initial estimator (the MLE, or a ridge fit whose penalty depends on $\bB$ only through $\sum_j\|\bbeta_j\|^2$). In particular the selected set is the same, and $\lambda_{\max}$ and $\lambda_{\max}^{\mathrm{ad}}$ are unchanged;
\item[(d)] every quantity used by the circular $\gamma$--OMP is either unchanged or rotated: score residuals $\br_i\mapsto\bR\br_i$, score vectors $\bs_j\mapsto\bR\bs_j$, association measures $g_j=\|\bs_j\|^2$ unchanged, statistics $T$ unchanged, angular residuals $\epsilon_i$ unchanged, so with the same random permutations the $p$-values, the eBIC values and the whole selection path are unchanged.
\end{enumerate}
\end{approposition}

\begin{proof}
(a) For $\bB'=\bB\bR^\top$, $\beeta_i'=\bB'^\top\bx_i=\bR\bB^\top\bx_i=\bR\beeta_i$. Rotations preserve inner products and norms, so $\beeta_i'^\top\by_i'=\beeta_i^\top\bR^\top\bR\by_i=\beeta_i^\top\by_i$ and $\|\beeta_i'\|=\|\beeta_i\|$. Each term of \eqref{tc:eq:ll} is therefore unchanged. The $j$-th row of $\bB\bR^\top$ is $(\bR\bbeta_j)^\top$, of the same length as $\bbeta_j$. The map is a bijection with inverse $\bB'\mapsto\bB'\bR$.

(b) A bijection that preserves objective values maps maximisers to maximisers.

(c) The penalties $\lambda\sum_jv_j\|\bbeta_j\|$ are unchanged under $\bbeta_j\mapsto\bR\bbeta_j$, so (a) carries over to the penalised objectives. For the adaptive weights: if $\check\bB$ is the initial estimate for $\bY$, then by (b) (or by the same argument for the ridge objective) $\check\bB\bR^\top$ is the initial estimate for $\bY'$, and $\|\bR\check\bbeta_j\|=\|\check\bbeta_j\|$. Finally $\bar\by'=\bR\bar\by$, so $\sum_ix_{ij}(\by_i'-\bar\by')=\bR\sum_ix_{ij}(\by_i-\bar\by)$ has the same norm, and $\lambda_{\max}$ in \eqref{tc:eq:lmax} below is unchanged.

(d) By (a)--(b), $\hat\kappa_i'=\hat\kappa_i$ and $\hat\bu_i'=\bR\hat\bu_i$, so $\br_i'=\bR\by_i-A(\hat\kappa_i)\bR\hat\bu_i=\bR\br_i$ and $\bs_j'=\sum_ix_{ij}\bR\br_i=\bR\bs_j$, whose norm is unchanged. Maximised log-likelihoods are unchanged by (a), hence so are $T$ and the eBIC. The predicted angle $\hat\mu_i$ and $\theta_i$ both shift by $\phi$, so $\epsilon_i=\theta_i-\hat\mu_i$ is unchanged. With the same permutations, the permuted responses are the rotations of the original permuted responses, and the same argument applies to each permuted statistic. The QR step uses only $\bX$. Every decision of the algorithm is therefore identical.
\end{proof}

\begin{figure}[ht]
\centering
\includegraphics[width=\textwidth]{\figdir 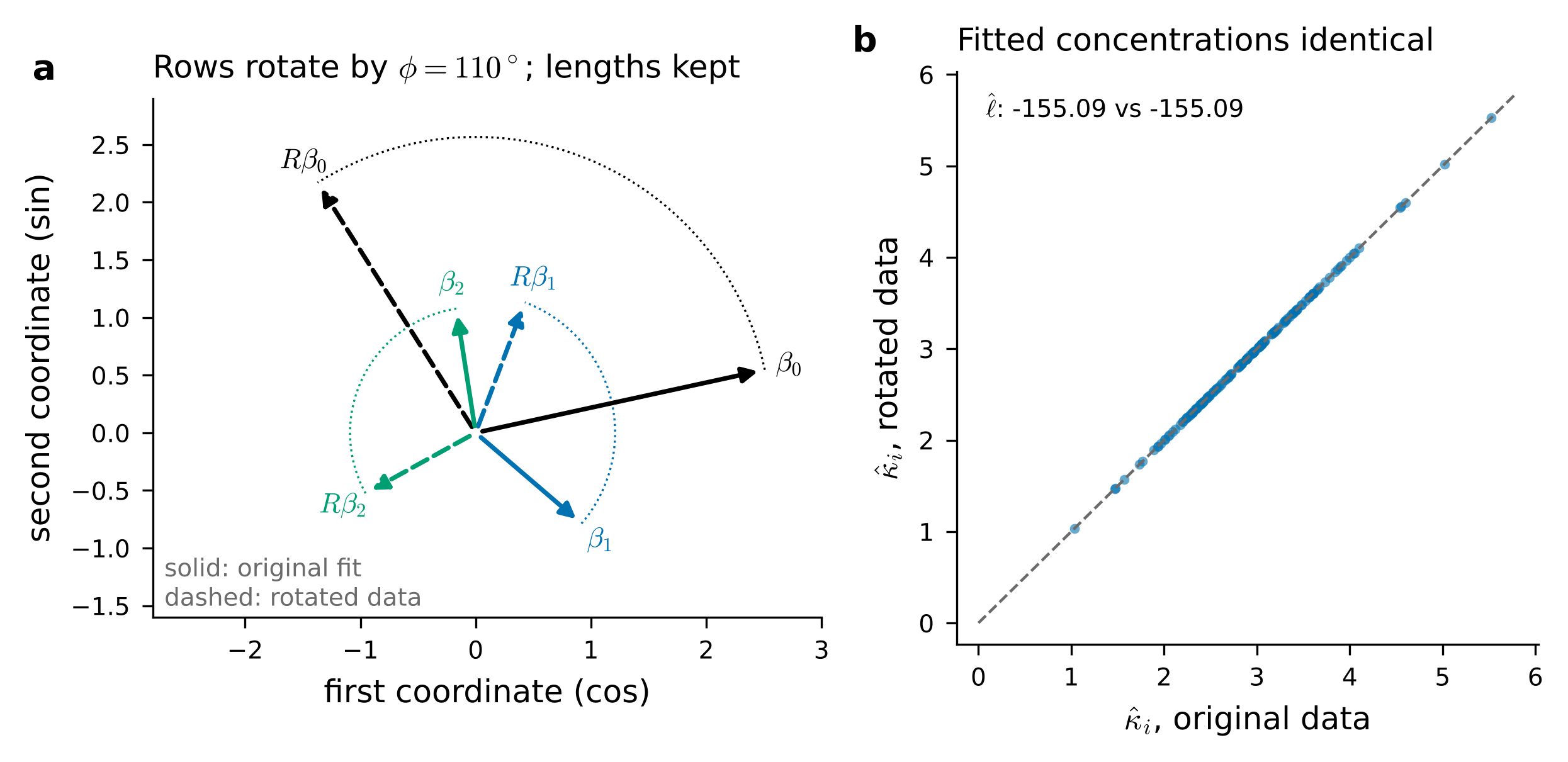}
\caption{Proposition~\ref{tc:prop:rot} on simulated data ($n=150$, intercept and two Gaussian covariates). (a) Fitted rows $\hat\bbeta_0,\hat\bbeta_1,\hat\bbeta_2$ (solid arrows) and the rows refitted after rotating every response by $\phi=110^\circ$ (dashed arrows); dotted arcs show the $110^\circ$ rotation. (b) Fitted concentrations $\hat\kappa_i$ of the two fits. The maximised log-likelihoods are $-155.09$ in both cases; the largest entry of $|\hat\bB'-\hat\bB\bR^\top|$ is $8.9\times10^{-16}$, and that of $|\hat\kappa_i'-\hat\kappa_i|$ is $1.8\times10^{-15}$.}
\label{tc:fig:rot}
\end{figure}

\subsection{Gradient and Hessian}\label{tc:sec:hess}

\begin{aplemma}[Paper: Lemma 1]\label{tc:lem:hess}
Let $c(\beeta)=\log I_0(\|\beeta\|)$, and for $\beeta\neq\bm0$ let $\kappa=\|\beeta\|$ and $\bu=\beeta/\kappa$. Then
\[
\nabla c(\beeta)=A(\kappa)\bu,\qquad
\nabla^2c(\beeta)=\bW(\beeta)=A'(\kappa)\bu\bu^\top+\frac{A(\kappa)}{\kappa}(\bI_2-\bu\bu^\top),
\]
with eigenvalue $A'(\kappa)$ along $\bu$ and $A(\kappa)/\kappa$ along $\bu^\perp$. The function $c$ is real-analytic on all of $\R^2$, with $\nabla c(\bm0)=\bm0$ and $\nabla^2c(\bm0)=\tfrac12\bI_2$, which is the limit of $\bW(\beeta)$ as $\beeta\to\bm0$. With $\vect(\bB)$ column-stacked, the negative Hessian of $\ell$ is
\begin{equation}\label{tc:eq:info}
\Info(\bB)=-\nabla^2_{\vect(\bB)}\ell(\bB)=\sum_{i=1}^n\bZ_i^\top\bW_i\bZ_i=\sum_{i=1}^n\bW_i\otimes\bx_i\bx_i^\top,\qquad \bW_i=\bW(\beeta_i),
\end{equation}
and the gradient is $\nabla_{\vect(\bB)}\ell=\sum_i\bZ_i^\top(\by_i-\bmm_i)$, i.e.\ in matrix form $\bS(\bB)=\bX^\top(\bY-\bm M)$, where the rows of $\bm M$ are $\bmm_i^\top$.
\end{aplemma}

\begin{roadmap}
We differentiate $c$ as a composition $\beeta\mapsto\kappa\mapsto\log I_0(\kappa)$; the second derivative needs the derivative of the unit vector $\bu=\beeta/\|\beeta\|$. Then we lift from $\beeta_i$ to $\vect(\bB)$ through the linear map \eqref{tc:eq:Z}.
\end{roadmap}

\begin{proof}
\emph{Step 1 (gradient).} $\partial\kappa/\partial\beeta=\beeta/\|\beeta\|=\bu$ and $d\log I_0(\kappa)/d\kappa=I_1/I_0=A$ by Lemma~\ref{tc:lem:bessel}(i). The chain rule gives $\nabla c=A(\kappa)\bu$.

\emph{Step 2 (derivative of the unit vector).} $\partial(\beeta/\|\beeta\|)/\partial\beeta^\top=\bI_2/\kappa-\beeta\beeta^\top/\kappa^3=(\bI_2-\bu\bu^\top)/\kappa$.

\emph{Step 3 (Hessian).} By the product rule, $\nabla^2c=\nabla\{A(\kappa)\bu\}=\bu\,\{A'(\kappa)\nabla\kappa\}^\top+A(\kappa)\,\partial\bu/\partial\beeta^\top=A'(\kappa)\bu\bu^\top+A(\kappa)(\bI_2-\bu\bu^\top)/\kappa$.

\emph{Step 4 (eigenvectors).} $\bW\bu=A'\bu$ because $(\bI_2-\bu\bu^\top)\bu=\bm0$, and $\bW\bu^\perp=(A/\kappa)\bu^\perp$ because $\bu^\top\bu^\perp=0$.

\emph{Step 5 (the origin).} $I_0(\kappa)=\sum_k(\kappa^2/4)^k/(k!)^2$ is a power series in $\kappa^2=\eta_1^2+\eta_2^2$, a polynomial in $\beeta$. So $I_0(\|\beeta\|)$ is real-analytic and positive, and $c$ is real-analytic. Near $\bm0$, $c(\beeta)=\|\beeta\|^2/4+O(\|\beeta\|^4)$, so $\nabla c(\bm0)=\bm0$ and $\nabla^2c(\bm0)=\tfrac12\bI_2$. By Lemma~\ref{tc:lem:bessel}(v), $A(\kappa)/\kappa\to\tfrac12$ and $A'(\kappa)\to\tfrac12$ as $\kappa\to0$, so $\bW(\beeta)\to\tfrac12\bI_2$.

\emph{Step 6 (lifting to $\vect(\bB)$).} By \eqref{tc:eq:Z}, $\beeta_i=\bZ_i\vect(\bB)$ is linear, so $\nabla_{\vect(\bB)}c(\beeta_i)=\bZ_i^\top\nabla c(\beeta_i)$ and $\nabla^2_{\vect(\bB)}c(\beeta_i)=\bZ_i^\top\bW_i\bZ_i$. By the mixed-product rule, $\bZ_i^\top\bW_i\bZ_i=(\bI_2\otimes\bx_i)(\bW_i\otimes1)(\bI_2\otimes\bx_i^\top)=\bW_i\otimes\bx_i\bx_i^\top$. The linear term $\beeta_i^\top\by_i=\vect(\bB)^\top\bZ_i^\top\by_i$ has gradient $\bZ_i^\top\by_i$ and zero Hessian. Summing over $i$ gives \eqref{tc:eq:info} and the gradient. In matrix form, $\bZ_i^\top\bm v=\vect(\bx_i\bm v^\top)$, so $\sum_i\bZ_i^\top(\by_i-\bmm_i)=\vect\{\bX^\top(\bY-\bm M)\}$.
\end{proof}

\begin{apremark}[Agreement with the block formulas of the paper]
Writing \eqref{tc:eq:info} in $2\times2$ blocks of size $q\times q$ gives $\Info_{kl}=\bX^\top\bD_{kl}\bX$ with $\bD_{kl}=\diag\{(\bW_i)_{kl}\}$. With $\bu_i=\beeta_i/\kappa_i$, $(\bW_i)_{11}=A'u_{i1}^2+(A/\kappa)(1-u_{i1}^2)$, $(\bW_i)_{22}=A'u_{i2}^2+(A/\kappa)(1-u_{i2}^2)$ and $(\bW_i)_{12}=(A'-A/\kappa)u_{i1}u_{i2}$, which are the paper's $d_{11,i}$, $d_{22,i}$ and $d_{12,i}$. The paper's Hessian $\bm H=-\Info$. Its gradient $\bX^\top\{\bm y^{(k)}-(A(\kappa_i)/\kappa_i)\bm\eta^{(k)}\}$ is the $k$-th column of $\bS$, since $\bmm_i=(A(\kappa_i)/\kappa_i)\beeta_i$. (Numerically, \eqref{tc:eq:info} agreed with a central finite-difference Hessian of \eqref{tc:eq:ll} to within $10^{-4}$ in every entry.)
\end{apremark}

\begin{apcorollary}[Exponential-family identities]\label{tc:cor:expfam}
$\nabla c(\beeta)=\E_{\beeta}(\by)$ and $\nabla^2c(\beeta)=\Cov_{\beeta}(\by)$. Hence $\bW_i=\Cov(\by_i\mid\bx_i)$, which gives a second proof of Lemma~\ref{tc:lem:moments}.
\end{apcorollary}

\begin{proof}
By Lemma~\ref{tc:lem:bessel}(iv), $\int_{\mathbb S^1}e^{\beeta^\top\by}\,ds(\by)=2\pi I_0(\|\beeta\|)=2\pi e^{c(\beeta)}$. The integrand and all its $\beeta$-derivatives are continuous on the compact set $\mathbb S^1$, so we may differentiate under the integral sign. Once: $\int\by e^{\beeta^\top\by}ds=2\pi e^{c}\nabla c$, i.e.\ $\E\by=\nabla c$. Twice: $\int\by\by^\top e^{\beeta^\top\by}ds=2\pi e^c(\nabla^2c+\nabla c\nabla c^\top)$, i.e.\ $\E\by\by^\top-\E\by\E\by^\top=\nabla^2c$.
\end{proof}

\begin{apcorollary}[Concavity]\label{tc:cor:concave}
For every $\bB$, $\Info(\bB)\succeq\bm0$, so $\ell$ is concave. If $\bX$ has full column rank, $\Info(\bB)\succ\bm0$ for every $\bB$ and $\ell$ is strictly concave, so it has at most one maximiser. Since $\Info$ does not depend on $\bY$, observed and expected information coincide, and Newton--Raphson and Fisher scoring are the same algorithm.
\end{apcorollary}

\begin{proof}
By Lemma~\ref{tc:lem:quadform}, $\vect(\bV)^\top\Info\vect(\bV)=\sum_i(\bV^\top\bx_i)^\top\bW_i(\bV^\top\bx_i)\ge\lambda_{\min}\sum_i\|\bV^\top\bx_i\|^2=\lambda_{\min}\|\bX\bV\|_F^2$, where $\lambda_{\min}=\min_i\lambda_{\min}(\bW_i)>0$ by Lemma~\ref{tc:lem:eig} below (and $\bW=\tfrac12\bI_2$ at $\beeta=\bm0$). If $\bX$ has full column rank, $\bX\bV\neq\bm0$ whenever $\bV\neq\bm0$. A strictly concave function has at most one maximiser.
\end{proof}

\subsection{The eigenvalue inequalities}\label{tc:sec:eig}

\begin{aplemma}[Paper: Lemma 2]\label{tc:lem:eig}
For every $\kappa>0$,
\[
0<A'(\kappa)<\frac{A(\kappa)}{\kappa}<\frac12 .
\]
Consequently $\lambda_{\max}(\bW_i)=A(\kappa_i)/\kappa_i$, $\lambda_{\min}(\bW_i)=A'(\kappa_i)$, $\bW_i\preceq\frac12\bI_2$ (with equality only at $\beeta_i=\bm0$), and $\kappa\mapsto A(\kappa)/\kappa$ is strictly decreasing.
\end{aplemma}

\begin{roadmap}
The first inequality is a variance being positive. The last compares power series term by term. The middle one is the heart of the lemma: it is equivalent to the classical lower bound $A(\kappa)>L(\kappa)=\kappa/(1+\sqrt{1+\kappa^2})$ of \citet{amos1974}, which we prove with a comparison argument for the Riccati equation of Lemma~\ref{tc:lem:bessel}(ii).
\end{roadmap}

\begin{proof}
\emph{Step 1: $A'>0$.} By Lemma~\ref{tc:lem:moments}, $A'(\kappa)=\Var(\cos\varepsilon)$ with $\varepsilon\sim\mathrm{vM}(0,\kappa)$. This is positive, because $\cos\varepsilon$ is not almost surely constant (the density of $\varepsilon$ is positive on the whole circle).

\emph{Step 2: $A/\kappa<\tfrac12$.} By the series,
\[
\tfrac\kappa2I_0(\kappa)=\sum_k\frac{(\kappa/2)^{2k+1}}{(k!)^2},\qquad I_1(\kappa)=\sum_k\frac{(\kappa/2)^{2k+1}}{k!(k+1)!}.
\]
Since $k!(k+1)!\ge(k!)^2$, with strict inequality for $k\ge1$, $I_1(\kappa)<\tfrac\kappa2I_0(\kappa)$ for $\kappa>0$, i.e.\ $A(\kappa)/\kappa<\tfrac12$.

\emph{Step 3: reduction of $A'<A/\kappa$.} By Lemma~\ref{tc:lem:bessel}(ii), $A'<A/\kappa$ is equivalent to $1-2A/\kappa-A^2<0$, i.e.\ $h(A)>0$ with $h(r)=r^2+2r/\kappa-1$. The function $h$ is strictly increasing on $r>0$ and has the positive root
\[
L(\kappa)=-\frac1\kappa+\sqrt{\frac1{\kappa^2}+1}=\frac{\sqrt{1+\kappa^2}-1}{\kappa}=\frac{\kappa}{1+\sqrt{1+\kappa^2}} .
\]
Since $A(\kappa)>0$, we have $h(A)>0\iff A(\kappa)>L(\kappa)$.

\emph{Step 4: two properties of $L$.} Write $R(\kappa,r)=1-r/\kappa-r^2$, so $A'=R(\kappa,A)$. Because $L^2+2L/\kappa=1$, we get $R(\kappa,L)=1-L^2-2L/\kappa+L/\kappa=L/\kappa$. Differentiating $L=(\sqrt{1+\kappa^2}-1)/\kappa$,
\[
L'(\kappa)=\frac{\kappa^2/\sqrt{1+\kappa^2}-(\sqrt{1+\kappa^2}-1)}{\kappa^2}
=\frac{\sqrt{1+\kappa^2}-1}{\kappa^2\sqrt{1+\kappa^2}}=\frac{L(\kappa)}{\kappa\sqrt{1+\kappa^2}}<\frac{L(\kappa)}{\kappa}=R(\kappa,L(\kappa)).
\]
In words, $L$ grows more slowly than the Riccati equation would make a solution through the same point grow: $L$ is a strict \emph{subsolution}.

\emph{Step 5: $A>L$ near $0$.} By Lemma~\ref{tc:lem:bessel}(v), $A=\kappa/2-\kappa^3/16+O(\kappa^5)$. Also $L=\kappa/(2+\kappa^2/2+O(\kappa^4))=\kappa/2-\kappa^3/8+O(\kappa^5)$. Hence $A-L=\kappa^3/16+O(\kappa^5)>0$ on some interval $(0,\delta)$.

\emph{Step 6: no crossing.} Suppose $A(\kappa)\le L(\kappa)$ for some $\kappa>0$, and let $\kappa^\ast$ be the infimum of such $\kappa$. By Step 5, $\kappa^\ast\ge\delta>0$; by continuity $A(\kappa^\ast)=L(\kappa^\ast)$, and $A>L$ on $(0,\kappa^\ast)$. On one hand, since $A=L$ at $\kappa^\ast$, $A'(\kappa^\ast)=R(\kappa^\ast,A(\kappa^\ast))=R(\kappa^\ast,L(\kappa^\ast))$, so by Step 4
\[
(A-L)'(\kappa^\ast)=R(\kappa^\ast,L(\kappa^\ast))-L'(\kappa^\ast)>0 .
\]
On the other hand, $(A-L)(\kappa^\ast-h)>0=(A-L)(\kappa^\ast)$ for small $h>0$, so the left difference quotient $\{(A-L)(\kappa^\ast)-(A-L)(\kappa^\ast-h)\}/h$ is negative, and its limit $(A-L)'(\kappa^\ast)\le0$. This contradiction shows $A>L$ for all $\kappa>0$, and by Step 3, $A'<A/\kappa$.

\emph{Step 7: consequences.} The eigenvalues of $\bW_i$ are $A'(\kappa_i)<A(\kappa_i)/\kappa_i<\tfrac12$, which gives $\lambda_{\max}$, $\lambda_{\min}$ and $\bW_i\preceq\tfrac12\bI_2$; at $\beeta_i=\bm 0$, $\bW_i=\tfrac12\bI_2$. Finally $\frac{d}{d\kappa}\frac{A}{\kappa}=\frac{\kappa A'-A}{\kappa^2}=\frac1\kappa\bigl(A'-\frac A\kappa\bigr)<0$.
\end{proof}

The paper also says that $A'(\kappa)$ itself, the radial eigenvalue, decreases in $\kappa$; equivalently, $A$ is concave. This is what allows every lower curvature bound below to be written with $A'(\kappa_{\max})$. We now prove it, with the same Riccati comparison idea as in Lemma~\ref{tc:lem:eig}, applied this time to the curve on which $A''$ would vanish.

\begin{aptheorem}[New: $A$ is strictly concave]\label{tc:thm:Aconc}
For every $\kappa>0$, $A''(\kappa)<0$. Hence $A$ is strictly concave on $[0,\infty)$, the radial eigenvalue $A'(\kappa)$ is strictly decreasing, and $\min_iA'(\kappa_i)=A'(\max_i\kappa_i)$.
\end{aptheorem}

\begin{roadmap}
(1) The Riccati equation expresses $A''$ through $A$ alone: $\kappa^2A''=-P(\kappa,A)$ for an explicit polynomial $P$, so we must show $P(\kappa,A(\kappa))>0$. (2) This holds near $\kappa=0$. (3) In the $(\kappa,r)$ plane the set $\{P=0\}$ is a single curve, and (4) every solution of the Riccati equation that meets the curve crosses it upwards, from $\{P<0\}$ into $\{P>0\}$. (5) So the solution $A$, which starts in $\{P>0\}$, can never reach the curve.
\end{roadmap}

\begin{proof}
\emph{Step 1 ($A''$ as a polynomial in $A$).} Write $A'=R(\kappa,A)$ with $R(\kappa,r)=1-r/\kappa-r^2$. Differentiating along the solution, $A''=R_\kappa+R_rR=A/\kappa^2-(1/\kappa+2A)(1-A/\kappa-A^2)$. Expanding and multiplying by $\kappa^2$,
\[
\kappa^2A''(\kappa)=-P(\kappa,A(\kappa)),\qquad P(\kappa,r)=\kappa-2r+2\kappa^2r-3\kappa r^2-2\kappa^2r^3 .
\]
So $A''(\kappa)<0$ if and only if $P(\kappa,A(\kappa))>0$.

\emph{Step 2 (near $0$).} By Lemma~\ref{tc:lem:bessel}(v), $A$ is an odd analytic function with
\[
A(\kappa)=\kappa/2-\kappa^3/16+O(\kappa^5).
\] Hence $A''(\kappa)=-3\kappa/8+O(\kappa^3)$, so $P(\kappa,A(\kappa))=3\kappa^3/8+O(\kappa^5)$, which is positive on some interval $(0,\delta)$.

\emph{Step 3 (the curve $P=0$).} Since $A(\kappa)=\E\cos\varepsilon\in(0,1)$ for $\kappa>0$, only $r\in(0,1)$ matters. For such $r$, $P$ is a quadratic in $\kappa$, $P=2r(1-r^2)\kappa^2+(1-3r^2)\kappa-2r$, with positive leading coefficient and negative constant term. So it has exactly one positive root,
\[
\kappa^\ast(r)=\frac{3r^2-1+s(r)}{4r(1-r^2)},\qquad s(r)=\sqrt{1+10r^2-7r^4} .
\]

\emph{Step 4 (crossings are upward).} Let $f(\kappa)=P(\kappa,A(\kappa))$. Then $f'=P_\kappa+A'P_r=P_\kappa+R\,P_r=:Q(\kappa,A)$, and
\[
\kappa Q(\kappa,r)=2\kappa^3(1-4r^2+3r^4)+4\kappa^2r(2r^2-1)+\kappa(5r^2-1)+2r .
\]
Substituting $\kappa=\kappa^\ast(r)$ (we checked the algebra with computer algebra) gives, on the curve,
\[
\kappa Q=\frac{21r^4-4r^2-1+(1-r^2)\,s(r)}{8r^3}.
\]
This is positive for every $r\in(0,1)$. Put $u=r^2$. If $u\ge1/3$, then $21u^2-4u-1=(3u-1)(7u+1)\ge0$, and $(1-u)s>0$. If $u<1/3$, both $(1-u)s$ and $1+4u-21u^2$ are positive, and
\[
(1-u)^2(1+10u-7u^2)-(1+4u-21u^2)^2=64u^3(3-7u)>0 ,
\]
so $(1-u)s>1+4u-21u^2$, i.e.\ the numerator is positive.

\emph{Step 5 (no crossing).} Suppose $f$ vanishes somewhere, and let $\kappa_0$ be its first zero; $\kappa_0\ge\delta$ by Step 2. Since $f>0$ on $(0,\kappa_0)$ and $f(\kappa_0)=0$, $f'(\kappa_0)\le0$. But $(\kappa_0,A(\kappa_0))$ lies on the curve of Step 3 with $A(\kappa_0)\in(0,1)$, so by Step 4, $f'(\kappa_0)=Q>0$, a contradiction. Hence $f>0$, i.e.\ $A''<0$, on $(0,\infty)$. A strictly negative second derivative makes $A'$ strictly decreasing and $A$ strictly concave.
\end{proof}

\begin{figure}[ht]
\centering
\includegraphics[width=\textwidth]{\figdir 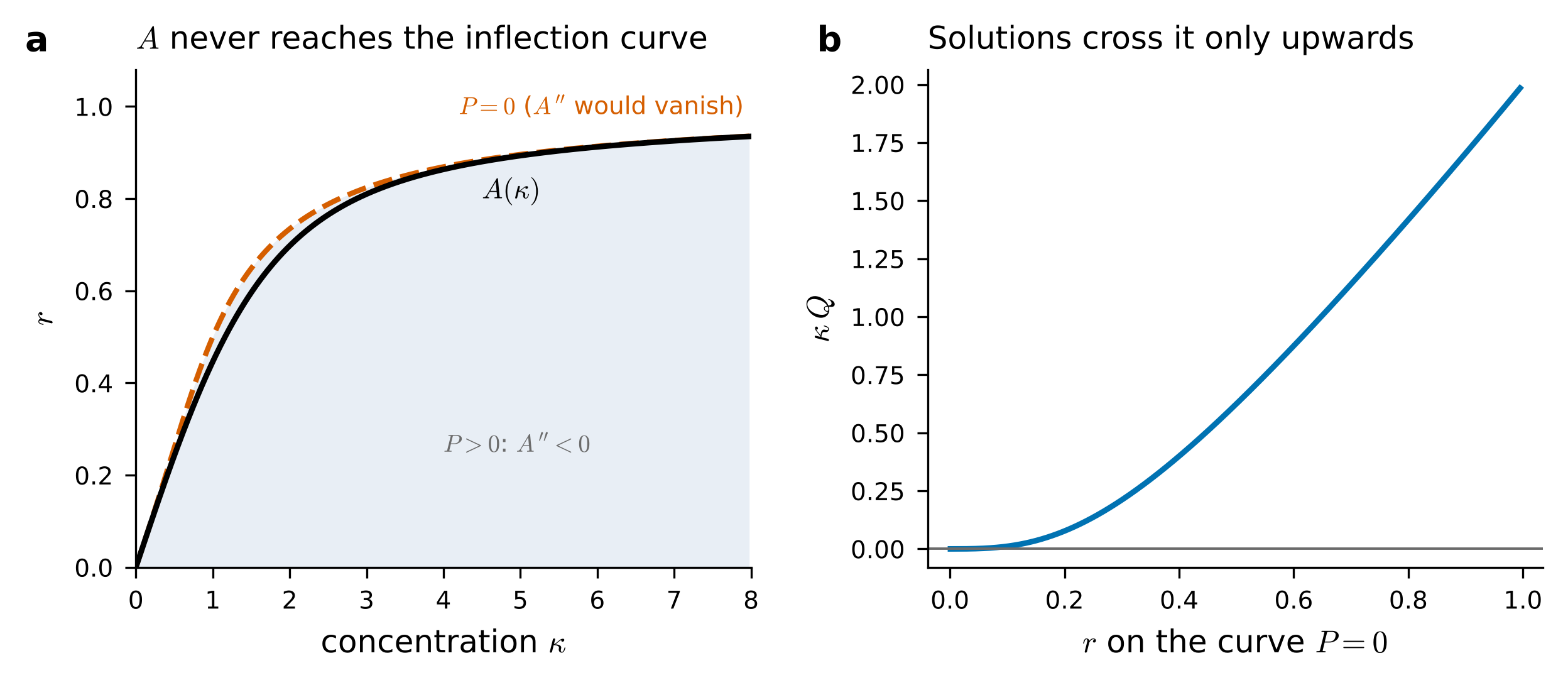}
\caption{Theorem~\ref{tc:thm:Aconc}. (a) The $(\kappa,r)$ plane. Dashed: the curve $P(\kappa,r)=0$ of Step 3, on which a solution of the Riccati equation would have zero second derivative. Below it (shaded) $A''<0$. The function $A(\kappa)$ (black) starts below the curve and stays there; on $(0,8]$ its smallest distance below the curve is $2.5\times10^{-7}$, attained near $\kappa=0$, where both are $\approx\kappa/2$. (b) The crossing rate $\kappa Q$ of Step 4 along the curve, as a function of $r$: positive for every $r\in(0,1)$ ($0.625$ at $r=0.5$), so solutions can cross the curve only upwards.}
\label{tc:fig:conc}
\end{figure}

\begin{apremark}[Direction versus concentration]\label{tc:rem:polar}
In the polar parametrisation $(\omega,\kappa)$ of a single von Mises observation, $\partial_\omega\log f=\kappa\sin(\theta-\omega)$ and $\partial_\kappa\log f=\cos(\theta-\omega)-A(\kappa)$. Lemma~\ref{tc:lem:moments} gives the Fisher information $\mathcal I_{\omega\omega}=\kappa^2\cdot A/\kappa=\kappa A(\kappa)$, $\mathcal I_{\kappa\kappa}=A'(\kappa)$ and $\mathcal I_{\omega\kappa}=0$. For concentrated data, $\mathcal I_{\omega\omega}\approx\kappa$ grows while $\mathcal I_{\kappa\kappa}\approx1/(2\kappa^2)$ vanishes. This is the precise sense in which ``covariate effects on the mean direction are estimated more precisely than their effects on the concentration''.
\end{apremark}

\begin{figure}[ht]
\centering
\includegraphics[width=\textwidth]{\figdir 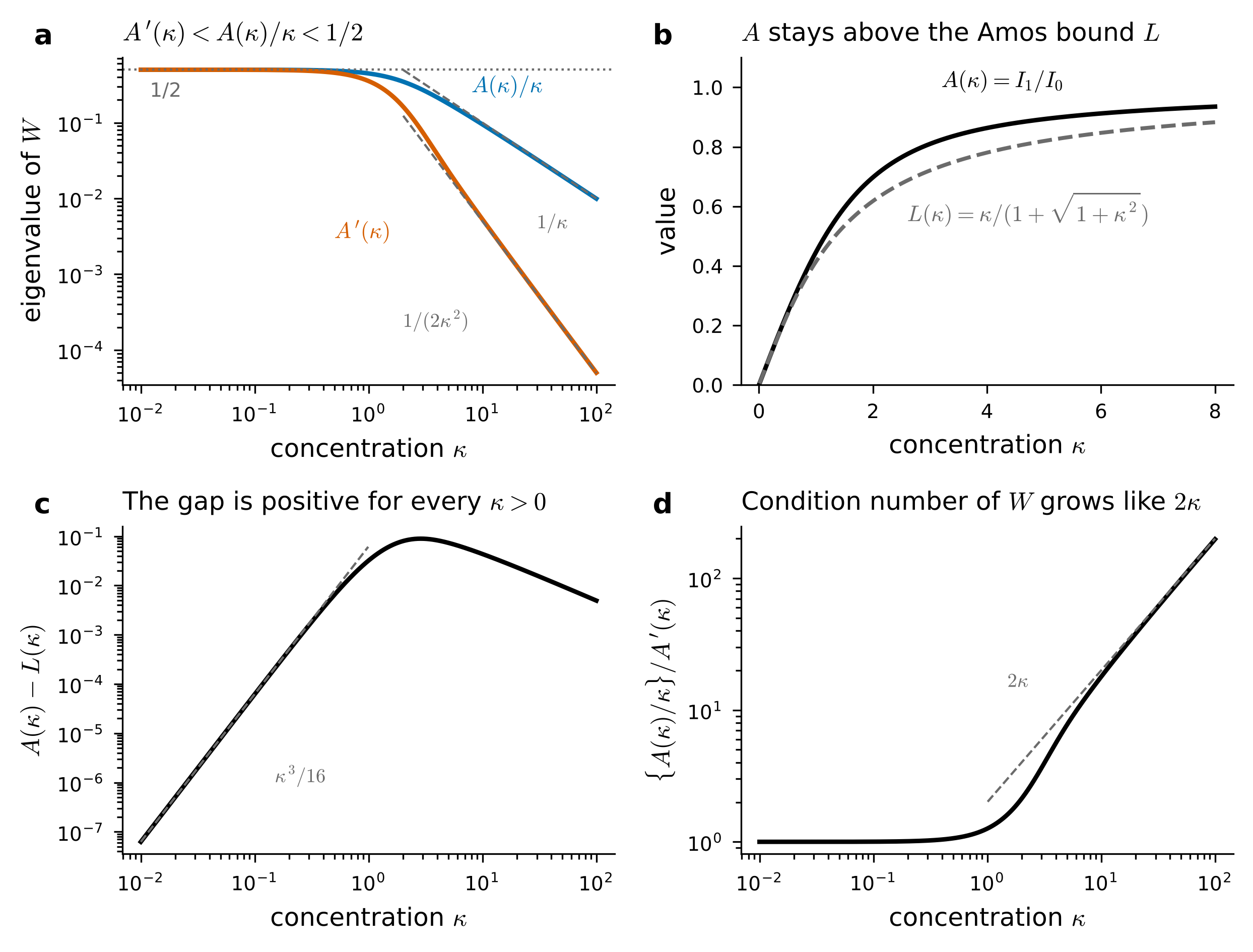}
\caption{Lemma~\ref{tc:lem:eig} and its proof. (a) The two eigenvalues of $\bW$ on log axes, with the bound $1/2$ and the large-$\kappa$ asymptotes $1/\kappa$ and $1/(2\kappa^2)$ of Lemma~\ref{tc:lem:bessel}(vi). (b) $A(\kappa)$ against the Amos bound $L(\kappa)$ of Step 3. (c) The gap $A-L$, positive everywhere and close to $\kappa^3/16$ near $0$ (Step 5); its smallest value on the grid is $6.2\times10^{-8}$, at $\kappa=0.01$. (d) The condition number $\{A(\kappa)/\kappa\}/A'(\kappa)$ of $\bW$, which approaches $2\kappa$ (it is $17.9$ at $\kappa=10$; Corollary~\ref{tc:cor:cond}). Functions evaluated with exponentially scaled Bessel functions on a log grid of $\kappa\in[0.01,100]$.}
\label{tc:fig:eig}
\end{figure}

\subsection{Curvature bounds}\label{tc:sec:curv}

\begin{approposition}[Paper: \S2.1.2]\label{tc:prop:curv}
For every $\bB$, with $c_{\min}(\bB)=\min_iA'(\kappa_i)>0$,
\[
c_{\min}(\bB)\,(\bI_2\otimes\bX^\top\bX)\ \preceq\ \Info(\bB)=-\nabla^2\ell(\bB)\ \preceq\ \tfrac12\,(\bI_2\otimes\bX^\top\bX).
\]
By Theorem~\ref{tc:thm:Aconc}, $c_{\min}(\bB)=A'(\kappa_{\max})$ with $\kappa_{\max}=\max_i\kappa_i$.
\end{approposition}

\begin{proof}
Take any $\bV$. By Lemma~\ref{tc:lem:quadform}, $\vect(\bV)^\top\Info\vect(\bV)=\sum_i(\bV^\top\bx_i)^\top\bW_i(\bV^\top\bx_i)$. By Lemma~\ref{tc:lem:eig} each term lies between $A'(\kappa_i)\|\bV^\top\bx_i\|^2$ and $\tfrac12\|\bV^\top\bx_i\|^2$. Summing, and using $\sum_i\|\bV^\top\bx_i\|^2=\vect(\bV)^\top(\bI_2\otimes\bX^\top\bX)\vect(\bV)$ (Lemma~\ref{tc:lem:quadform}), gives both inequalities.
\end{proof}

\begin{apremark}[Why the Kronecker order matters]
For the column-stacked $\vect(\bB)$, the Gram matrix of the design is $\bI_2\otimes\bX^\top\bX$ (block-diagonal: the cosine and sine columns share $\bX$). The matrix $\bX^\top\bX\otimes\bI_2$ is the same Gram matrix written for the \emph{row}-stacked vector $\vect(\bB^\top)$. The two are related by the commutation matrix, a permutation. A bound must use the ordering in which the Hessian is written. Mixing them, as an earlier draft of the paper did, gives an inequality between matrices in different coordinates, which fails in general. (In 200 random designs, $\tfrac12(\bX^\top\bX\otimes\bI_2)-\Info$ was not positive semi-definite in 192.)
\end{apremark}

\begin{apcorollary}[Smoothness and local strong concavity]\label{tc:cor:smooth}
(i) The gradient of $\ell$ is Lipschitz with constant $\tfrac12\lambda_{\max}(\bX^\top\bX)$:\ $\|\nabla\ell(\bB_1)-\nabla\ell(\bB_2)\|\le\tfrac12\lambda_{\max}(\bX^\top\bX)\|\bB_1-\bB_2\|_F$.
(ii) On $\mathcal B_R=\{\bB:\|\bB\|_{2,1}=\sum_{j\ge0}\|\bbeta_j\|\le R\}$, every $\kappa_i\le\|\bx_i\|_\infty R$, so if $\bX$ has full column rank, $\ell$ is strongly concave on $\mathcal B_R$ with modulus $A'(R\max_i\|\bx_i\|_\infty)\,\lambda_{\min}(\bX^\top\bX)$ (Theorem~\ref{tc:thm:Aconc}).
\end{apcorollary}

\begin{proof}
(i) $\nabla\ell(\bB_1)-\nabla\ell(\bB_2)=-\int_0^1\Info(\bB_2+t(\bB_1-\bB_2))\,dt\,\vect(\bB_1-\bB_2)$, and every $\Info$ has operator norm at most $\tfrac12\lambda_{\max}(\bX^\top\bX)$ by Proposition~\ref{tc:prop:curv}.
(ii) $\kappa_i=\|\sum_jx_{ij}\bbeta_j\|\le\sum_j|x_{ij}|\|\bbeta_j\|\le\|\bx_i\|_\infty\|\bB\|_{2,1}$. Then apply the lower bound of Proposition~\ref{tc:prop:curv}.
\end{proof}

\begin{apcorollary}[Condition numbers]\label{tc:cor:cond}
The condition number of $\bW_i$ is $\{A(\kappa_i)/\kappa_i\}/A'(\kappa_i)=2\kappa_i\{1+O(\kappa_i^{-1})\}$. For $s$-sparse (group-sparse) directions, the restricted condition number of $\Info$ is at most $\tilde\kappa=\rho_+(s)/\{2c_{\min}\rho_-(s)\}$, where $\rho_\pm(s)$ are the extreme eigenvalues of $\bX_T^\top\bX_T/n$ over column sets $T$ of size $s$ (intercept included). For large $\kappa_{\max}$, $\tilde\kappa\approx\kappa_{\max}^2\rho_+(s)/\rho_-(s)$.
\end{apcorollary}

\begin{proof}
The first claim is Lemma~\ref{tc:lem:bessel}(vi): $(1/\kappa)/(1/(2\kappa^2))=2\kappa$. For the second, a group-sparse $\vect(\bV)$ with support rows in $T$ has $\|\bX\bV\|_F^2=\|\bX_T\bV_T\|_F^2\in[n\rho_-(s),n\rho_+(s)]\cdot\|\bV\|_F^2$. Combine with Proposition~\ref{tc:prop:curv}, and use $c_{\min}=A'(\kappa_{\max})\approx1/(2\kappa_{\max}^2)$.
\end{proof}

\begin{intuition}
The upper curvature $1/2$ never changes, but the lower curvature $A'(\kappa)$ collapses like $1/(2\kappa^2)$. A very concentrated sample is therefore an ill-conditioned problem: the likelihood is nearly flat in the direction that rescales all the $\kappa_i$ together (Figure~\ref{tc:fig:eig}d).
\end{intuition}

\subsection{Existence and uniqueness of the maximum likelihood estimator}\label{tc:sec:exist}

Uniqueness is settled by Corollary~\ref{tc:cor:concave}. Existence is subtler, because a concave function need not attain its supremum. The paper describes the failure as ``the circular analogue of separation in logistic regression''. Here is the exact condition.

\begin{apdefinition}
A matrix $\bD\neq\bm0$ (of size $q\times2$) is a \emph{recession direction} for the data if for every $i$ the vector $\bD^\top\bx_i$ is a non-negative multiple of $\by_i$: $\bD^\top\bx_i=c_i\by_i$ with $c_i\ge0$.
\end{apdefinition}

\begin{aptheorem}\label{tc:thm:exist}
Let $\bX$ have full column rank. The MLE exists (and is then unique) if and only if there is no recession direction. If $\bD$ is a recession direction, then $\ell(\bB+t\bD)\to+\infty$ as $t\to\infty$ for every $\bB$, but only logarithmically: $\ell(\bB+t\bD)=\tfrac12|\{i:c_i>0\}|\log t+O(1)$.
\end{aptheorem}

\begin{roadmap}
Along a ray $\bB+t\bD$, each term of $\ell$ behaves for large $t$ like $t(\bd_i^\top\by_i-\|\bd_i\|)+\tfrac12\log t$, where $\bd_i=\bD^\top\bx_i$. By the Cauchy--Schwarz inequality the bracket is $\le0$, with equality exactly when $\bd_i$ points along $\by_i$. So $\ell$ falls to $-\infty$ along every ray unless a recession direction exists. A concave function that falls along every ray has bounded upper level sets and attains its maximum.
\end{roadmap}

\begin{proof}
\emph{Step 1 (behaviour along a ray).} Fix $\bB$ and $\bD$, write $\bd_i=\bD^\top\bx_i$ and $\beeta_i(t)=\beeta_i+t\bd_i$. If $\bd_i=\bm0$ the $i$-th term is constant. If $\bd_i\neq\bm0$, then $\|\beeta_i(t)\|=t\|\bd_i\|+\beeta_i^\top\bd_i/\|\bd_i\|+O(1/t)$. By Lemma~\ref{tc:lem:bessel}(vi) (in the form $\log I_0(\kappa)=\kappa-\tfrac12\log(2\pi\kappa)+O(1/\kappa)$),
\[
\beeta_i(t)^\top\by_i-\log I_0(\|\beeta_i(t)\|)=t\bigl(\bd_i^\top\by_i-\|\bd_i\|\bigr)+\tfrac12\log t+O(1).
\]
By Cauchy--Schwarz, $\bd_i^\top\by_i\le\|\bd_i\|\|\by_i\|=\|\bd_i\|$, with equality iff $\bd_i=c_i\by_i$, $c_i>0$.

\emph{Step 2 (if a recession direction exists).} Then every bracket vanishes, and $\ell(\bB+t\bD)=\tfrac12|\{i:c_i>0\}|\log t+O(1)\to\infty$, since $\bD\neq\bm0$ and full rank force some $\bd_i\neq\bm0$. So $\sup\ell=\infty$ and no maximiser exists.

\emph{Step 3 (if none exists).} For every $\bD\neq\bm0$ some $\bd_i\neq\bm 0$ (full rank), and some $i$ has $\bd_i^\top\by_i<\|\bd_i\|$ (otherwise $\bD$ would be a recession direction). That term decreases linearly in $t$ and dominates the logarithms, so $\ell(\bB+t\bD)\to-\infty$ along every ray.

\emph{Step 4 (bounded level sets).} Fix $\bB_0$ and let $\mathcal L=\{\bB:\ell(\bB)\ge\ell(\bB_0)\}$, which is closed and convex. Suppose it were unbounded: take $\bB_k\in\mathcal L$ with $\|\bB_k\|\to\infty$, and (passing to a subsequence) $\bD_k=(\bB_k-\bB_0)/\|\bB_k-\bB_0\|\to\bD$ with $\|\bD\|=1$. For fixed $t>0$ and $k$ large, $\bB_0+t\bD_k$ lies on the segment from $\bB_0$ to $\bB_k$, hence in $\mathcal L$. Letting $k\to\infty$ and using closedness, $\bB_0+t\bD\in\mathcal L$ for every $t>0$, which contradicts Step 3. So $\mathcal L$ is compact, the continuous $\ell$ attains its maximum on it, and that point is a global maximiser. Uniqueness is Corollary~\ref{tc:cor:concave}.
\end{proof}

\begin{apcorollary}[A computable check]\label{tc:cor:lp}
A recession direction exists iff the linear programme
\[
\max\ \sum_i\by_i^\top\bD^\top\bx_i\quad\text{s.t.}\quad \by_i^{\perp\top}\bD^\top\bx_i=0,\ \ \by_i^\top\bD^\top\bx_i\ge0\ (i=1,\dots,n),\ \ \sum_i\by_i^\top\bD^\top\bx_i\le1
\]
has a positive optimal value. (The equality constraints say $\bD^\top\bx_i\parallel\by_i$; the inequalities say the multiples are non-negative; the last constraint normalises.)
\end{apcorollary}

\begin{figure}[ht]
\centering
\includegraphics[width=\textwidth]{\figdir 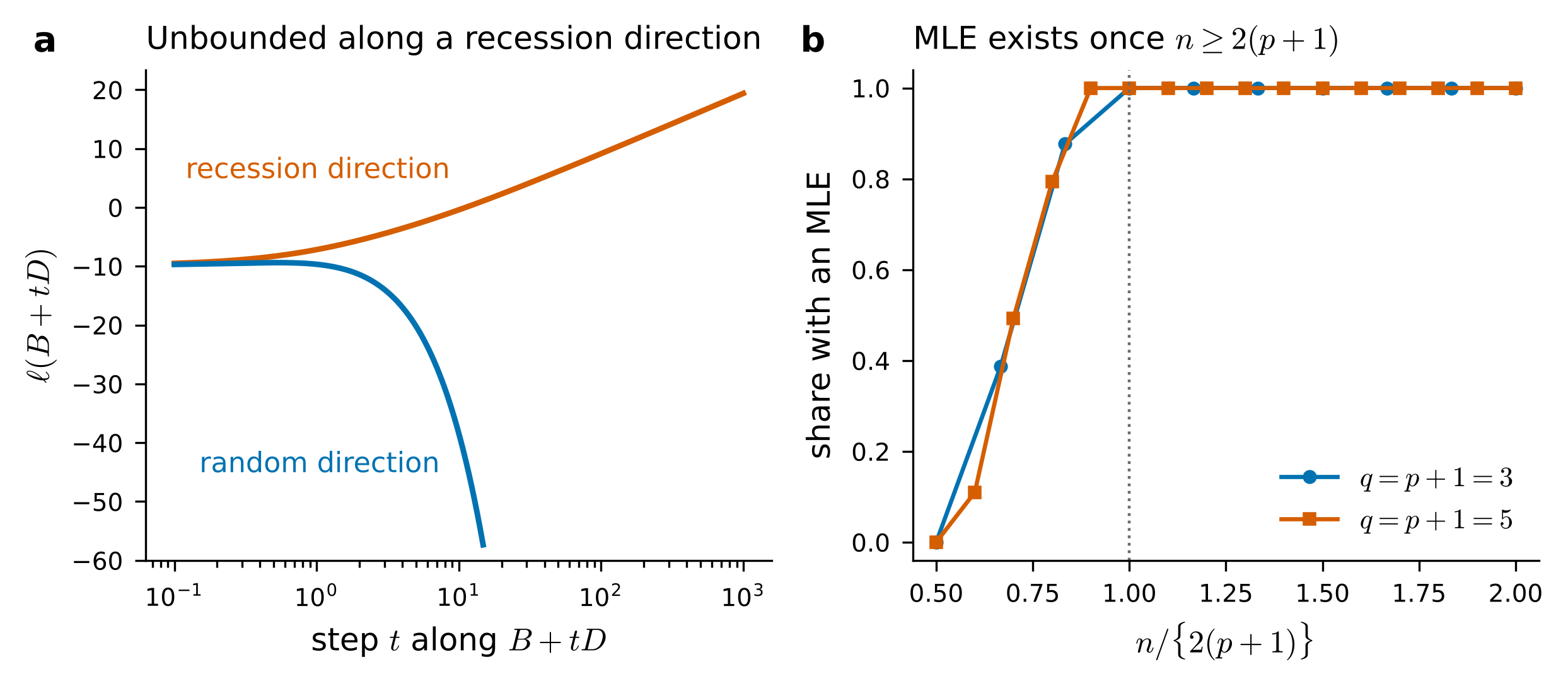}
\caption{Theorem~\ref{tc:thm:exist}. (a) One simulated data set with $n=9$ and $q=5$ (10 parameters) that has a recession direction $\bD$ (found by the linear programme of Corollary~\ref{tc:cor:lp}). The log-likelihood along $\bB+t\bD$ rises without bound, logarithmically in $t$, while along a random direction it falls. Both start from the least-squares $\bB$. (b) Share of 300 simulated data sets per $n$ for which no recession direction exists (so the MLE exists), against $n/\{2(p+1)\}$, for $q=p+1=3$ and $5$. Data: intercept row $(1.5,0)$, $q-1$ standard Gaussian covariates with random slopes.}
\label{tc:fig:exist}
\end{figure}

\begin{apremark}[How many observations are needed]
The $n$ equality constraints are linear in the $2q$ unknowns of $\bD$. When $n<2q$ they always have non-zero solutions, and non-existence then depends on the sign constraints. Figure~\ref{tc:fig:exist}b shows the share of simulated data sets with an MLE. It rises steeply below $n=2q$ and reached 1 (all 300 data sets) at $n=2q$ for both $q=3$ and $q=5$. The share first passed one half at $n=5$ for $q=3$ and $n=8$ for $q=5$. So non-existence is a concern when $n$ is \emph{below} about $2(p+1)$, which is a sharper version of the paper's ``when $2p$ approaches $n$''.
\end{apremark}

\subsection{Asymptotic theory of the maximum likelihood estimator}\label{tc:sec:asym}

Write $\bbeta=\vect(\bB)\in\R^{2q}$ and $\bF_n(\bbeta)=\Info(\bB)=\sum_i\bZ_i^\top\bW_i\bZ_i$.

\begin{apassumption}\label{tc:ass:asym}
(A0) The covariates are fixed, and $\by_1,\dots,\by_n$ are independent with $\by_i\mid\bx_i$ following \eqref{tc:eq:dens} at $\beeta_i=\bZ_i\bbeta^\star$.
(A1) All $\bx_i$ lie in a compact set $\mathcal X\subset\R^q$; put $C_x=\sup_{\mathcal X}\|\bx\|$.
(A2) The empirical distribution of $\bx_1,\dots,\bx_n$ converges weakly to a distribution $G$ on $\mathcal X$ with $\bm\Sigma_x=\E_G(\bx\bx^\top)\succ\bm0$.
\end{apassumption}

\begin{aptheorem}[Paper: Proposition 1]\label{tc:thm:asym}
Under Assumption~\ref{tc:ass:asym}, with probability tending to one the MLE $\hat\bbeta_n$ exists and is unique, and
\[
\sqrt n(\hat\bbeta_n-\bbeta^\star)\xrightarrow{d}N_{2q}\bigl(\bm0,\Info(\bbeta^\star)^{-1}\bigr),\qquad
\Info(\bbeta^\star)=\lim_n\tfrac1n\bF_n(\bbeta^\star)=\E_G\{\bW(\bx)\otimes\bx\bx^\top\},
\]
where $\bW(\bx)$ is $\bW$ evaluated at $\beeta=\bZ(\bx)\bbeta^\star$. Moreover $\bF_n(\hat\bbeta_n)/n\to\Info(\bbeta^\star)$ in probability, so $\bF_n(\hat\bbeta_n)^{-1}$ is a consistent estimate of the covariance of $\hat\bbeta_n$. Strong consistency, $\hat\bbeta_n\to\bbeta^\star$ almost surely, follows from \citet[Corollary~3]{fahrmeir1985}.
\end{aptheorem}

\begin{roadmap}
(1) The score at the truth is a sum of independent, bounded, mean-zero vectors, so it obeys a central limit theorem. (2) The normalised information converges. (3) A second-order expansion shows that the log-likelihood, viewed as a function of the local parameter $\bm h=\sqrt n(\bbeta-\bbeta^\star)$, is close to a quadratic, uniformly on compacts. (4) Because the log-likelihood is concave, closeness to a quadratic forces its maximiser to lie near the maximiser of the quadratic. This is the convexity argument of \citet{hjort2011}, and it delivers existence and the limit law at once.
\end{roadmap}

\begin{proof}
\emph{Step 1 (score).} $\bs_n=\sum_i\bZ_i^\top(\by_i-\bmm_i)$ at $\bbeta^\star$, with $\E(\by_i-\bmm_i)=\bm0$ and $\Cov(\by_i)=\bW_i$ (Lemma~\ref{tc:lem:moments}). So $\E\bs_n=\bm0$ and $\Cov(\bs_n)=\bF_n(\bbeta^\star)$. For a fixed $\bm a\in\R^{2q}$ let $\xi_i=\bm a^\top\bZ_i^\top(\by_i-\bmm_i)/\sqrt n$. Since $\|\by_i-\bmm_i\|\le2$ and the operator norm of $\bZ_i$ is $\|\bx_i\|\le C_x$, $|\xi_i|\le2C_x\|\bm a\|/\sqrt n$. The variances sum to $\bm a^\top\bF_n/n\,\bm a\to\bm a^\top\Info\bm a$ by Step 2. For any $\varepsilon>0$ the Lindeberg sum $\sum_i\E\{\xi_i^2\mathbf 1(|\xi_i|>\varepsilon)\}$ is exactly zero once $2C_x\|\bm a\|/\sqrt n<\varepsilon$. The Lindeberg--Feller theorem and the Cram\'er--Wold device give $\bm U_n:=\bs_n/\sqrt n\xrightarrow{d}\bzeta\sim N(\bm0,\Info)$.

\emph{Step 2 (information).} The map $\bx\mapsto\bW(\bZ(\bx)\bbeta^\star)\otimes\bx\bx^\top$ is continuous (Lemma~\ref{tc:lem:hess}: $c$ is analytic) and bounded on $\mathcal X$. By (A2), $\bF_n(\bbeta^\star)/n=\int\bW(\bx)\otimes\bx\bx^\top\,dG_n(\bx)\to\E_G\{\bW(\bx)\otimes\bx\bx^\top\}$. The limit satisfies $\Info\succeq c\,(\bI_2\otimes\bm\Sigma_x)\succ\bm0$, where $c>0$ is the minimum of $A'$ over the compact range of $\|\bZ(\bx)\bbeta^\star\|$ (Lemma~\ref{tc:lem:eig}).

\emph{Step 3 (local quadratic approximation).} Put $G_n(\bm h)=\ell_n(\bbeta^\star+\bm h/\sqrt n)-\ell_n(\bbeta^\star)$. Taylor's formula with integral remainder gives
\[
G_n(\bm h)=\bm h^\top\bm U_n-\tfrac12\bm h^\top\bm J_n(\bm h)\bm h,\qquad
\bm J_n(\bm h)=\int_0^12(1-t)\,\tfrac1n\bF_n(\bbeta^\star+t\bm h/\sqrt n)\,dt .
\]
On $\{\|\bbeta-\bbeta^\star\|\le1\}$ all linear predictors lie in a compact set, where $\bW$ is uniformly continuous. Since $\|\bZ_i(\bbeta-\bbeta^\star)\|\le C_x\|\bbeta-\bbeta^\star\|$, we get $\sup_{\|\bm h\|\le M}\|\bm J_n(\bm h)-\bF_n(\bbeta^\star)/n\|\to0$ for every $M$. Combined with Step 2,
\[
G_n(\bm h)=\bm h^\top\bm U_n-\tfrac12\bm h^\top\Info\bm h+r_n(\bm h),\qquad \sup_{\|\bm h\|\le M}|r_n(\bm h)|\to0 .
\]

\emph{Step 4 (concavity argument).} Let $\bm h_n^\ast=\Info^{-1}\bm U_n$, the maximiser of the quadratic. Then $\bm h^\top\bm U_n-\tfrac12\bm h^\top\Info\bm h=\tfrac12\bm h_n^{\ast\top}\Info\bm h_n^\ast-\tfrac12(\bm h-\bm h_n^\ast)^\top\Info(\bm h-\bm h_n^\ast)$. Fix $\varepsilon,\delta>0$ and choose $M$ such that $P(\|\bm h_n^\ast\|\le M-\delta)\ge1-\varepsilon$ for all large $n$ (possible since $\bm h_n^\ast$ converges in distribution). On that event, for every $\bm h$ on the sphere $\|\bm h-\bm h_n^\ast\|=\delta$,
\[
G_n(\bm h)-G_n(\bm h_n^\ast)\le-\tfrac12\delta^2\lambda_{\min}(\Info)+2\sup_{\|\bm h\|\le M}|r_n|,
\]
which is negative with probability tending to one. Now $G_n$ is concave, so a point outside the ball cannot have a larger value than $G_n(\bm h_n^\ast)$: the segment from $\bm h_n^\ast$ to it crosses the sphere at a point with a smaller value, which contradicts concavity. The continuous $G_n$ attains its maximum on the closed ball, and by the sphere inequality at an interior point; being a local maximiser of a concave function, it is a global one. Hence, with probability at least $1-2\varepsilon$ for large $n$, a maximiser $\hat{\bm h}_n=\sqrt n(\hat\bbeta_n-\bbeta^\star)$ exists and $\|\hat{\bm h}_n-\bm h_n^\ast\|\le\delta$. Since $\varepsilon,\delta$ were arbitrary, $\hat{\bm h}_n=\Info^{-1}\bm U_n+o_p(1)\xrightarrow{d}\Info^{-1}\bzeta\sim N(\bm0,\Info^{-1}\Info\Info^{-1})=N(\bm0,\Info^{-1})$. Uniqueness is Corollary~\ref{tc:cor:concave}, since (A2) implies that $\bX$ has full rank for large $n$.

\emph{Step 5 (variance estimate).} $\hat\bbeta_n-\bbeta^\star=O_p(n^{-1/2})$ and the uniform continuity of Step 3 give $\bF_n(\hat\bbeta_n)/n-\bF_n(\bbeta^\star)/n\to0$ in probability.
\end{proof}

\begin{apremark}[Why (A2) is stated as weak convergence]
The paper originally assumed only $n^{-1}\sum_i\bx_i\bx_i^\top\to\bm\Sigma_x$. That is not enough for Step 2: $\bF_n/n$ averages $\bW(\bx_i)\otimes\bx_i\bx_i^\top$, and $\bW$ depends on $\bx_i$ non-linearly. Two designs can share the same limit of $n^{-1}\sum\bx_i\bx_i^\top$ while placing their points where $\bW$ is very different, for example near and far from the region where $\|\bB^{\star\top}\bx\|$ is small. Weak convergence of the design, together with compactness, makes every bounded continuous average converge.
\end{apremark}

\begin{figure}[ht]
\centering
\includegraphics[width=\textwidth]{\figdir 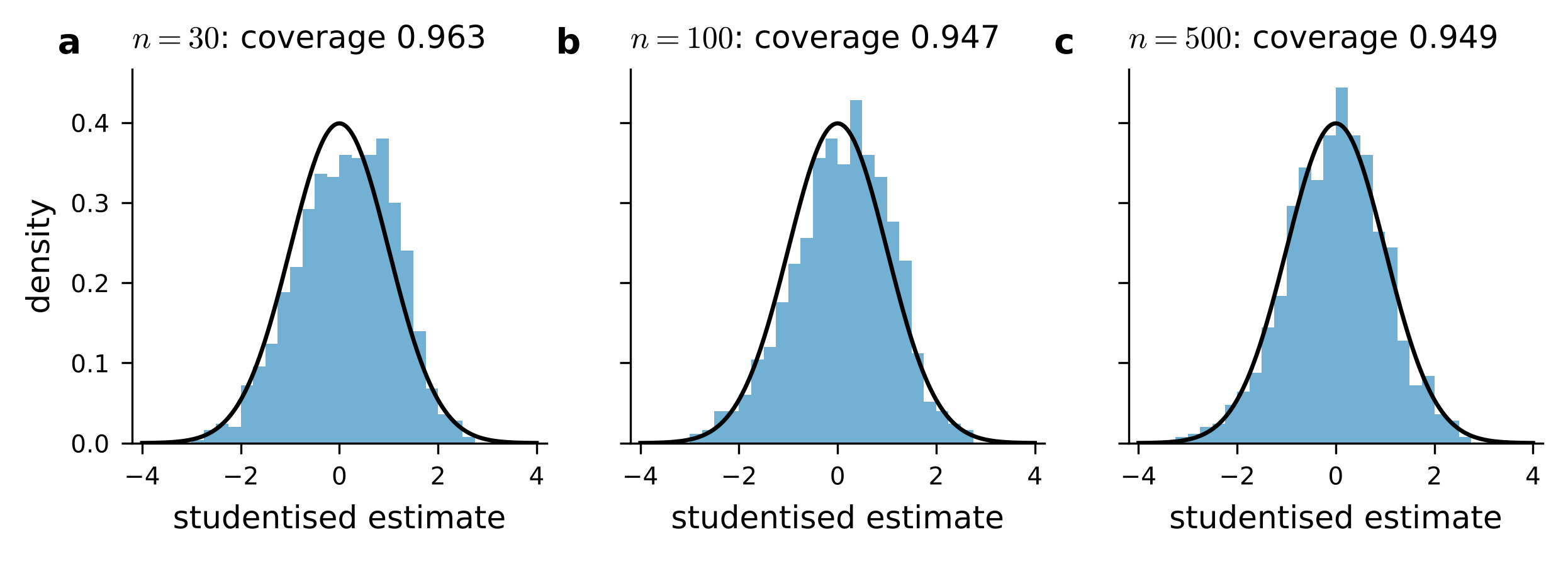}
\caption{Theorem~\ref{tc:thm:asym} in simulation. Histograms of the studentised estimate $(\hat\beta_{11}-\beta^\star_{11})/\mathrm{se}$ of a slope's cosine coefficient, with se from $\bF_n(\hat\bbeta)^{-1}$, over 1000 data sets per $n$, against the $N(0,1)$ density. Model: intercept $(2,0.5)$ and two slopes $(0.6,-0.4)$, $(-0.3,0.5)$, covariates uniform on $(-1.5,1.5)$. All 3000 data sets had an MLE. Coverage of the Wald 95\% interval: $0.963$, $0.947$, $0.949$. The mean of the studentised estimate is $0.137$ at $n=30$ (a small finite-sample bias) and $-0.007$ at $n=500$.}
\label{tc:fig:asym}
\end{figure}

\subsection{The proximal Newton algorithm for the circular LASSO}\label{tc:sec:prox}

The circular LASSO solves
\begin{equation}\label{tc:eq:Q}
\hat\bB_\lambda=\argmin_{\bB}Q_\lambda(\bB),\qquad Q_\lambda(\bB)=-\frac1n\ell(\bB)+P(\bB),\qquad P(\bB)=\lambda\sum_{j=1}^pv_j\|\bbeta_j\|,
\end{equation}
with $v_j\equiv1$ for the LASSO and adaptive weights $v_j$ in Section~\ref{tc:sec:alasso}; the intercept is not penalised. At the current iterate $\bB^{(t)}$, let $\kappa_i,\bu_i,\bmm_i$ be evaluated there, let $w_i>0$ be scalar weights, and define the working responses and the scalar-weight information
\begin{equation}\label{tc:eq:z}
\bm z_i=\beeta_i^{(t)}+\frac{\by_i-\bmm_i}{w_i},\qquad
\tInfo^{(t)}=\sum_iw_i(\bI_2\otimes\bx_i\bx_i^\top)=\bI_2\otimes\bX^\top\bm\Omega\bX,\quad\bm\Omega=\diag(w_1,\dots,w_n).
\end{equation}

\subsubsection{The quadratic model}

\begin{aplemma}[Paper: \S3.1]\label{tc:lem:quad}
With $\bD=\bB-\bB^{(t)}$ and $\bS^{(t)}=\bX^\top(\bY-\bm M^{(t)})$,
\[
\frac12\sum_iw_i\|\bm z_i-\bB^\top\bx_i\|^2=\mathrm{const}-\langle\bS^{(t)},\bD\rangle+\frac12\vect(\bD)^\top\tInfo^{(t)}\vect(\bD).
\]
Hence $\tilde Q^{(t)}_\lambda(\bB)=\frac1{2n}\sum_iw_i\|\bm z_i-\bB^\top\bx_i\|^2+P(\bB)$ equals, up to a constant, $-\frac1n\{\ell(\bB^{(t)})+\langle\bS^{(t)},\bD\rangle-\tfrac12\vect(\bD)^\top\tInfo^{(t)}\vect(\bD)\}+P(\bB)$. This is the second-order expansion of $Q_\lambda$ at $\bB^{(t)}$ with each $\bW_i$ replaced by $w_i\bI_2$. Its gradient at $\bB^{(t)}$ equals that of $Q_\lambda$ for \emph{any} positive weights.
\end{aplemma}

\begin{proof}
$\bB^\top\bx_i=\beeta_i^{(t)}+\bD^\top\bx_i$, so $\bm z_i-\bB^\top\bx_i=(\by_i-\bmm_i)/w_i-\bD^\top\bx_i$ and
$\tfrac12w_i\|\bm z_i-\bB^\top\bx_i\|^2=\frac{\|\by_i-\bmm_i\|^2}{2w_i}-(\by_i-\bmm_i)^\top\bD^\top\bx_i+\tfrac12w_i\|\bD^\top\bx_i\|^2$. Summing, $\sum_i(\by_i-\bmm_i)^\top\bD^\top\bx_i=\tr(\bD^\top\sum_i\bx_i(\by_i-\bmm_i)^\top)=\langle\bD,\bS^{(t)}\rangle$, and by Lemma~\ref{tc:lem:quadform}, $\sum_iw_i\|\bD^\top\bx_i\|^2=\vect(\bD)^\top\tInfo^{(t)}\vect(\bD)$. The weight $w_i$ cancels in the linear term, which is why the gradient is exact for any $w_i>0$.
\end{proof}

\begin{aplemma}[The \textsf{glmnet} penalty conversion]\label{tc:lem:glmnet}
Suppose a solver with observation weights $w_i$ rescales them to $\tilde w_i=nw_i/\sum_kw_k$ and minimises $\frac1{2n}\sum_i\tilde w_i\|\bm z_i-\bB^\top\bx_i\|^2+\lambda_g\sum_jf_j\|\bbeta_j\|$, with penalty factors rescaled to $f_j=pv_j/\sum_kv_k$. Then its minimiser is that of $\tilde Q_\lambda^{(t)}$ if and only if
\[
\lambda_g=\frac{n\lambda}{\sum_kw_k}\cdot\frac1p\sum_{k=1}^pv_k\qquad(\text{for the LASSO, }v\equiv1\text{ and }\lambda_g=n\lambda/\textstyle\sum_kw_k).
\]
\end{aplemma}

\begin{proof}
The solver's objective is $\frac1{2\sum_kw_k}\sum_iw_i\|\cdot\|^2+\lambda_g\frac{p}{\sum_kv_k}\sum_jv_j\|\bbeta_j\|$. Multiplying $\tilde Q_\lambda^{(t)}$ by the positive constant $n/\sum_kw_k$ gives $\frac1{2\sum_kw_k}\sum_iw_i\|\cdot\|^2+\frac{n\lambda}{\sum_kw_k}\sum_jv_j\|\bbeta_j\|$, which has the same minimiser. The two coincide iff $\lambda_gp/\sum_kv_k=n\lambda/\sum_kw_k$.
\end{proof}

\begin{apremark}[A practical caveat]
The equivalence assumes that the solver works on exactly the supplied $\bX$. By default \textsf{glmnet} standardises the columns internally, using the observation weights. The penalty is then applied on that internal scale, and since the weights change at every iteration, so does the scale. If the variables have already been standardised, passing \texttt{standardize = FALSE} makes the inner problem exactly $\tilde Q_\lambda^{(t)}$.
\end{apremark}

\subsubsection{The scalar-weight model is a global majoriser}

The paper uses $w_i=A(\kappa_i)/\kappa_i=\lambda_{\max}(\bW_i)$, the smallest scalar with $w_i\bI_2\succeq\bW_i$ \emph{at the current point}, and adds step halving as a safeguard, noting that the constant $w_i=\tfrac12$ would give a global majoriser \citep{bohning1988}. The next theorem shows that the local choice is already a global majoriser.

\begin{aptheorem}[New]\label{tc:thm:major}
For all $\beeta,\beeta_t\in\R^2$, with $\kappa_t=\|\beeta_t\|$, $w_t=A(\kappa_t)/\kappa_t$ (and $w_t=\tfrac12$ if $\kappa_t=0$),
\begin{equation}\label{tc:eq:major}
\log I_0(\|\beeta\|)\ \le\ \log I_0(\kappa_t)+\nabla c(\beeta_t)^\top(\beeta-\beeta_t)+\frac{w_t}{2}\|\beeta-\beeta_t\|^2 .
\end{equation}
Equality holds at $\beeta=\beeta_t$. No smaller constant than $w_t$ works in \eqref{tc:eq:major}, and $w_t\le\tfrac12$, so this is the tightest isotropic quadratic majoriser of $c$ at $\beeta_t$, uniformly tighter than the \citet{bohning1988} bound with curvature $\tfrac12$.
\end{aptheorem}

\begin{roadmap}
The function $c$ depends on $\beeta$ only through $s=\|\beeta\|^2$. As a function of $s$ it is \emph{concave}, because its derivative is $\tfrac12A(\sqrt s)/\sqrt s$, which decreases by Lemma~\ref{tc:lem:eig}. A concave function lies below its tangent line in $s$, and a line in $s=\|\beeta\|^2$ is a quadratic in $\beeta$. This is the ``sharp quadratic majorisation'' device for functions of $\|\beeta\|$ \citep{deleeuw2009}.
\end{roadmap}

\begin{proof}
Let $\psi(s)=\log I_0(\sqrt s)$ for $s\ge0$. For $s>0$, $\psi'(s)=A(\sqrt s)\cdot\frac{1}{2\sqrt s}=\tfrac12\,A(\sqrt s)/\sqrt s$, which is strictly decreasing in $s$ by Lemma~\ref{tc:lem:eig}. So $\psi$ is concave on $[0,\infty)$ (it is continuous at $0$, and $\psi'(0^+)=\tfrac14$ by Lemma~\ref{tc:lem:bessel}(v)). A concave function lies below its tangents: $\psi(s)\le\psi(s_t)+\psi'(s_t)(s-s_t)$ for all $s,s_t\ge0$, with $\psi'(0):=\tfrac14$. Take $s=\|\beeta\|^2$, $s_t=\kappa_t^2$, so that $\psi'(s_t)=w_t/2$, and use $\|\beeta\|^2-\|\beeta_t\|^2=2\beeta_t^\top(\beeta-\beeta_t)+\|\beeta-\beeta_t\|^2$:
\[
c(\beeta)\le c(\beeta_t)+w_t\,\beeta_t^\top(\beeta-\beeta_t)+\frac{w_t}2\|\beeta-\beeta_t\|^2 .
\]
Since $w_t\beeta_t=A(\kappa_t)\bu_t=\nabla c(\beeta_t)$ (Lemma~\ref{tc:lem:hess}), this is \eqref{tc:eq:major}. For sharpness: if \eqref{tc:eq:major} held with a constant $w<w_t$, its right-hand side minus $c$ would be a smooth function, non-negative and zero at $\beeta_t$. Its Hessian there, $w\bI_2-\bW(\beeta_t)$, would then be positive semi-definite, but it has the eigenvalue $w-A(\kappa_t)/\kappa_t<0$ along $\bu_t^\perp$. Finally $w_t\le\tfrac12$ by Lemma~\ref{tc:lem:eig}.
\end{proof}

\begin{apcorollary}[The algorithm is a majorise--minimise algorithm]\label{tc:cor:mm}
With $w_i=A(\kappa_i^{(t)})/\kappa_i^{(t)}$, for every $\bB$,
\[
Q_\lambda(\bB)\le\tilde Q_\lambda^{(t)}(\bB)+\mathrm{const}_t,\qquad\text{with equality at }\bB=\bB^{(t)} .
\]
Consequently the full step $\bB^{(t+1)}=\bB^\ast=\argmin\tilde Q_\lambda^{(t)}$ satisfies the sufficient-decrease inequality
\[
Q_\lambda(\bB^{(t+1)})\le Q_\lambda(\bB^{(t)})-\frac1{2n}\vect(\bD^\ast)^\top\tInfo^{(t)}\vect(\bD^\ast),\qquad\bD^\ast=\bB^\ast-\bB^{(t)} ,
\]
so the step-halving loop of the paper's Algorithms~1--2 always accepts $\alpha=1$.
\end{apcorollary}

\begin{proof}
Apply \eqref{tc:eq:major} to each $\beeta_i=\bB^\top\bx_i$ at $\beeta_i^{(t)}$, sum over $i$, and use $\sum_i\nabla c(\beeta_i^{(t)})^\top\bD^\top\bx_i=\langle\bX^\top\bm M^{(t)},\bD\rangle$ and Lemma~\ref{tc:lem:quadform}:
\[
-\ell(\bB)\le-\ell(\bB^{(t)})-\langle\bS^{(t)},\bD\rangle+\tfrac12\vect(\bD)^\top\tInfo^{(t)}\vect(\bD).
\]
Divide by $n$, add $P(\bB)$ and compare with Lemma~\ref{tc:lem:quad}. For the decrease: $\tilde Q^{(t)}_\lambda$ is the sum of a quadratic with Hessian $\tInfo^{(t)}/n$ and a convex function, minimised at $\bB^\ast$. Hence $\tilde Q^{(t)}_\lambda(\bB)\ge\tilde Q^{(t)}_\lambda(\bB^\ast)+\frac1{2n}\vect(\bB-\bB^\ast)^\top\tInfo^{(t)}\vect(\bB-\bB^\ast)$, a standard consequence of optimality and strong convexity. Taking $\bB=\bB^{(t)}$ and combining with the majorisation, $Q_\lambda(\bB^\ast)\le\tilde Q^{(t)}_\lambda(\bB^\ast)+\mathrm{const}_t\le\tilde Q^{(t)}_\lambda(\bB^{(t)})+\mathrm{const}_t-\frac1{2n}\vect(\bD^\ast)^\top\tInfo^{(t)}\vect(\bD^\ast)=Q_\lambda(\bB^{(t)})-\frac1{2n}\vect(\bD^\ast)^\top\tInfo^{(t)}\vect(\bD^\ast)$.
\end{proof}

\begin{figure}[ht]
\centering
\includegraphics[width=\textwidth]{\figdir 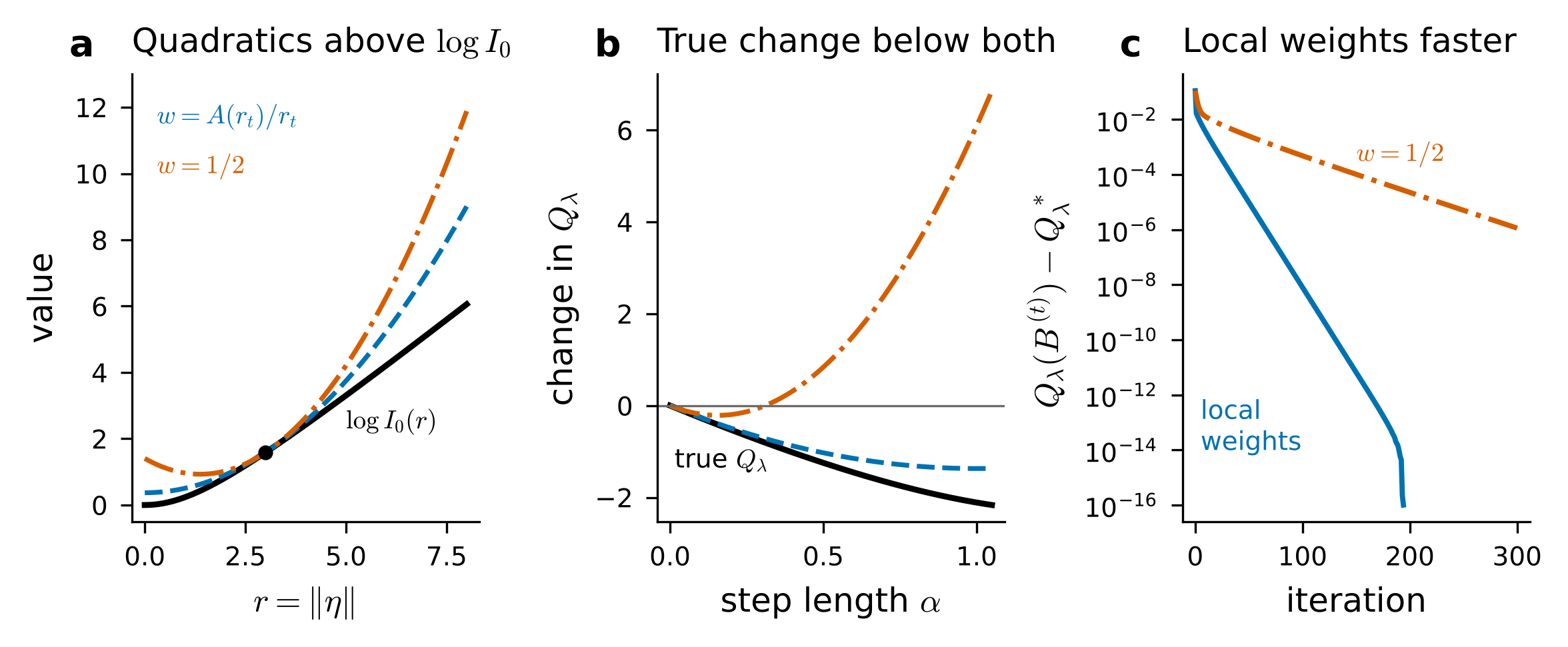}
\caption{Theorem~\ref{tc:thm:major} and Corollary~\ref{tc:cor:mm}. (a) $\log I_0(r)$ (black) with the local quadratic majoriser (blue dashed, curvature $A(r_t)/r_t$) and the B\"ohning--Lindsay majoriser (vermilion, curvature $1/2$), both touching at $r_t=3$. (b) Along the full proximal Newton step $\bB^{(t)}+\alpha\bD^\ast$ from an over-concentrated iterate (intercept of the intercept-only MLE multiplied by 8; $n=300$, $p=8$, $\lambda=0.05\lambda_{\max}$), the true change in $Q_\lambda$ (black) stays below both surrogate models. (c) $Q_\lambda(\bB^{(t)})-Q^\ast_\lambda$ against iteration for local weights and for $w_i=1/2$ ($n=400$, $p=8$, intercept row $(8,0)$, $\lambda=0.05\lambda_{\max}$). Inner problems solved exactly by block-coordinate descent.}
\label{tc:fig:prox}
\end{figure}

\begin{intuition}
Panel (a) of Figure~\ref{tc:fig:prox} shows \eqref{tc:eq:major} along a ray. Both quadratics touch $\log I_0$ at $r_t$ and stay above it, but the local one (curvature $A(r_t)/r_t$) hugs it more closely than the B\"ohning--Lindsay one (curvature $\tfrac12$). A tighter majoriser means longer steps. Panel (c) shows the effect: on concentrated data (mean fitted $\kappa\approx8.1$), the local weights reach the optimum to machine precision in 194 iterations, whereas $w=\tfrac12$ is still $1.1\times10^{-6}$ away after 300. In all runs of this appendix, step halving never shortened a step, as Corollary~\ref{tc:cor:mm} predicts. The majorisation was also checked directly: over $10^6$ random pairs $(\beeta,\beeta_t)$, the right-hand side of \eqref{tc:eq:major} minus the left was never below $-7\times10^{-15}$ (rounding error).
\end{intuition}

\subsubsection{Descent, fixed points and convergence}

\begin{approposition}[Paper: Proposition 2]\label{tc:prop:descent}
Let $w_i>0$ and let $\bX$ have full column rank, so that $\tInfo^{(t)}\succ\bm0$. Let $Q'_\lambda(\bB;\bD)=\lim_{\alpha\downarrow0}\{Q_\lambda(\bB+\alpha\bD)-Q_\lambda(\bB)\}/\alpha$. Then
\[
Q'_\lambda(\bB^{(t)};\bD^\ast)\le-\frac1n\vect(\bD^\ast)^\top\tInfo^{(t)}\vect(\bD^\ast),
\]
so $\bD^\ast$ is a descent direction unless $\bD^\ast=\bm0$. Moreover $\bD^\ast=\bm0$ if and only if $\bB^{(t)}$ satisfies the KKT conditions of \eqref{tc:eq:Q}, i.e.\ $\bB^{(t)}=\hat\bB_\lambda$.
\end{approposition}

\begin{proof}
\emph{Step 1 (the directional derivative).} The smooth part has derivative $-\frac1n\langle\bS^{(t)},\bD^\ast\rangle$. For the convex $P$, the difference quotient $\{P(\bB+\alpha\bD)-P(\bB)\}/\alpha$ is non-decreasing in $\alpha$, so its limit $P'(\bB^{(t)};\bD^\ast)$ exists and is at most its value at $\alpha=1$: $P'(\bB^{(t)};\bD^\ast)\le P(\bB^\ast)-P(\bB^{(t)})$.

\emph{Step 2 (optimality of $\bB^\ast$).} The gradient of the quadratic part of $\tilde Q^{(t)}_\lambda$ at $\bB^\ast$ is $-\frac1n\{\bS^{(t)}-\tInfo^{(t)}\bD^\ast\}$ (Lemma~\ref{tc:lem:quad}), writing $\tInfo\bD$ for the $q\times2$ matrix form of $\tInfo\vect(\bD)$. Optimality, $\bm0\in\nabla+\partial P(\bB^\ast)$, gives $\bm G:=\frac1n\{\bS^{(t)}-\tInfo^{(t)}\bD^\ast\}\in\partial P(\bB^\ast)$.

\emph{Step 3 (subgradient inequality).} $P(\bB^{(t)})\ge P(\bB^\ast)+\langle\bm G,\bB^{(t)}-\bB^\ast\rangle$, i.e.\ $P(\bB^\ast)-P(\bB^{(t)})\le\langle\bm G,\bD^\ast\rangle$.

\emph{Step 4 (combine).}
\[
Q'_\lambda\le-\tfrac1n\langle\bS^{(t)},\bD^\ast\rangle+\langle\bm G,\bD^\ast\rangle=-\tfrac1n\langle\tInfo^{(t)}\bD^\ast,\bD^\ast\rangle=-\tfrac1n\vect(\bD^\ast)^\top\tInfo^{(t)}\vect(\bD^\ast),
\]
which is negative unless $\bD^\ast=\bm0$.

\emph{Step 5 (fixed points).} If $\bD^\ast=\bm0$, Step 2 reads $\bm0\in-\frac1n\bS^{(t)}+\partial P(\bB^{(t)})$, the KKT condition of \eqref{tc:eq:Q}. Conversely, if the KKT condition holds at $\bB^{(t)}$, then $\bB^{(t)}$ satisfies the optimality condition of $\tilde Q^{(t)}_\lambda$, which has the same gradient at $\bB^{(t)}$ (Lemma~\ref{tc:lem:quad}). That problem is strictly convex, so its unique minimiser is $\bB^{(t)}$ and $\bD^\ast=\bm0$. Finally, for the convex $Q_\lambda$ the KKT points are exactly the minimisers, and $Q_\lambda$ is strictly convex under full rank (Corollary~\ref{tc:cor:concave}), so the minimiser is unique and equals $\hat\bB_\lambda$.
\end{proof}

\begin{apremark}[Armijo step halving and rank deficiency]
For a general positive definite model (not necessarily a majoriser), Proposition~\ref{tc:prop:descent} implies that an Armijo backtracking search terminates. Indeed $Q_\lambda(\bB+\alpha\bD^\ast)\le Q_\lambda(\bB)+\alpha Q'_\lambda+o(\alpha)$ and $Q'_\lambda\le\Delta:=-\frac1n\langle\bS,\bD^\ast\rangle+P(\bB^\ast)-P(\bB)\le-\frac1n\vect(\bD^\ast)^\top\tInfo\vect(\bD^\ast)<0$, so $Q_\lambda(\bB+\alpha\bD^\ast)\le Q_\lambda(\bB)+\sigma\alpha\Delta$ for all small $\alpha$ when $\sigma\in(0,1)$. This is the setting of \citet{tseng2009} and \citet{lee2014}. When $\bX$ is rank deficient (for instance $p+1>n$), the bound still gives $Q'_\lambda\le0$, strictly negative whenever $\bX\bD^\ast\neq\bm0$; KKT points are still minimisers, but the minimiser need not be unique.
\end{apremark}

\begin{aptheorem}[Convergence]\label{tc:thm:conv}
Let $\bX$ have full column rank, use $w_i=A(\kappa_i)/\kappa_i$, and suppose the level set $\{\bB:Q_\lambda(\bB)\le Q_\lambda(\bB^{(0)})\}$ is bounded. Then $Q_\lambda(\bB^{(t)})$ decreases monotonically to $Q_\lambda(\hat\bB_\lambda)$ and $\bB^{(t)}\to\hat\bB_\lambda$.
\end{aptheorem}

\begin{proof}
By Corollary~\ref{tc:cor:mm}, $Q_\lambda(\bB^{(t)})$ is non-increasing and bounded below on the compact level set, hence convergent, and $\sum_t\vect(\bD^{(t)})^\top\tInfo^{(t)}\vect(\bD^{(t)})<\infty$. On the compact level set all $\kappa_i$ are bounded, so the $w_i$ are bounded below by a positive constant (Lemma~\ref{tc:lem:eig}: $A(\kappa)/\kappa$ is positive and decreasing). Then $\tInfo^{(t)}\succeq c\,(\bI_2\otimes\bX^\top\bX)$ for some $c>0$, and so $\|\bD^{(t)}\|\to0$. Let $\bar\bB$ be a limit point of $(\bB^{(t)})$. The map from $\bB^{(t)}$ to $\bB^\ast$ is continuous: it is the minimiser of a strongly convex problem whose data $(\bm z_i,w_i)$ depend continuously on $\bB^{(t)}$. Hence $\bar\bB$ is a fixed point, so by Proposition~\ref{tc:prop:descent} it is the unique minimiser $\hat\bB_\lambda$. A bounded sequence whose only limit point is $\hat\bB_\lambda$ converges to it. (This is the standard argument for MM algorithms; see \citealp{hunter2004}.)
\end{proof}

\subsection{KKT conditions, \texorpdfstring{$\lambda_{\max}$}{lambda max} and the solution path}\label{tc:sec:kkt}

\begin{aplemma}[Subdifferential of the group norm]\label{tc:lem:subdiff}
$\partial\|\bbeta\|=\{\bbeta/\|\bbeta\|\}$ if $\bbeta\neq\bm0$, and $\partial\|\bm0\|=\{\bm g:\|\bm g\|\le1\}$. Hence $\hat\bB$ minimises \eqref{tc:eq:Q} if and only if
\[
\bs_0(\hat\bB)=\bm0,\qquad
\tfrac1n\bs_j(\hat\bB)=\lambda v_j\frac{\hat\bbeta_j}{\|\hat\bbeta_j\|}\ \text{ if }\hat\bbeta_j\neq\bm0,\qquad
\bigl\|\tfrac1n\bs_j(\hat\bB)\bigr\|\le\lambda v_j\ \text{ if }\hat\bbeta_j=\bm0,
\]
where $\bs_j$ is the $j$-th row of $\bS=\bX^\top(\bY-\bm M)$.
\end{aplemma}

\begin{proof}
For $\bbeta\neq\bm0$ the norm is differentiable with gradient $\bbeta/\|\bbeta\|$. At $\bm0$, $\bm g$ is a subgradient iff $\|\bm b\|\ge\bm g^\top\bm b$ for all $\bm b$. By Cauchy--Schwarz this holds iff $\|\bm g\|\le1$. The optimality condition $\bm0\in-\frac1n\bS+\partial P(\hat\bB)$ separates over the rows, which gives the three conditions.
\end{proof}

\begin{approposition}[Paper: \S3.3]\label{tc:prop:lmax}
Suppose that every covariate column is centred, that is, $\sum_ix_{ij}=0$ for each $j$. Let $\bB_0=(\hat\bbeta_0,\bm0,\dots,\bm0)^\top$, where $\hat\bbeta_0=\hat\kappa_0\hat\bu_0$ is the i.i.d.\ von Mises MLE, that is, $\hat\bu_0=\bar\by/\bar R$ with $\bar R=\|\bar\by\|$, and $A(\hat\kappa_0)=\bar R$. Then $\bB_0$ minimises \eqref{tc:eq:Q} if and only if $\lambda\ge\lambda_{\max}$, where
\begin{equation}\label{tc:eq:lmax}
\lambda_{\max}=\frac1n\max_{1\le j\le p}\frac1{v_j}\Bigl\|\sum_ix_{ij}(\by_i-\bar\by)\Bigr\|=\frac1n\max_j\frac1{v_j}\Bigl\|\sum_ix_{ij}\by_i\Bigr\| .
\end{equation}
For standardised covariates, $\|\frac1n\sum_ix_{ij}\by_i\|$ is the Euclidean norm of the vector of sample covariances between $x_j$ and $(\cos\theta,\sin\theta)$, up to the factor $(n-1)/n$.
\end{approposition}

\begin{proof}
At $\bB_0$ every $\beeta_i=\hat\bbeta_0$, so $\bmm_i=A(\hat\kappa_0)\hat\bu_0=\bar R\,\bar\by/\bar R=\bar\by$. (If $\bar R=0$, then $\hat\kappa_0=0$ and $\bmm_i=\bm0=\bar\by$ as well.) Hence $\bs_0=\sum_i(\by_i-\bar\by)=\bm0$, and $\bs_j=\sum_ix_{ij}(\by_i-\bar\by)=\sum_ix_{ij}\by_i$ by centring. By Lemma~\ref{tc:lem:subdiff} with all $\hat\bbeta_j=\bm0$, $\bB_0$ is optimal iff $\|\bs_j\|/n\le\lambda v_j$ for every $j$, i.e.\ iff $\lambda\ge\lambda_{\max}$. Rotation invariance was shown in Proposition~\ref{tc:prop:rot}(c).
\end{proof}

\begin{figure}[ht]
\centering
\includegraphics[width=\textwidth]{\figdir 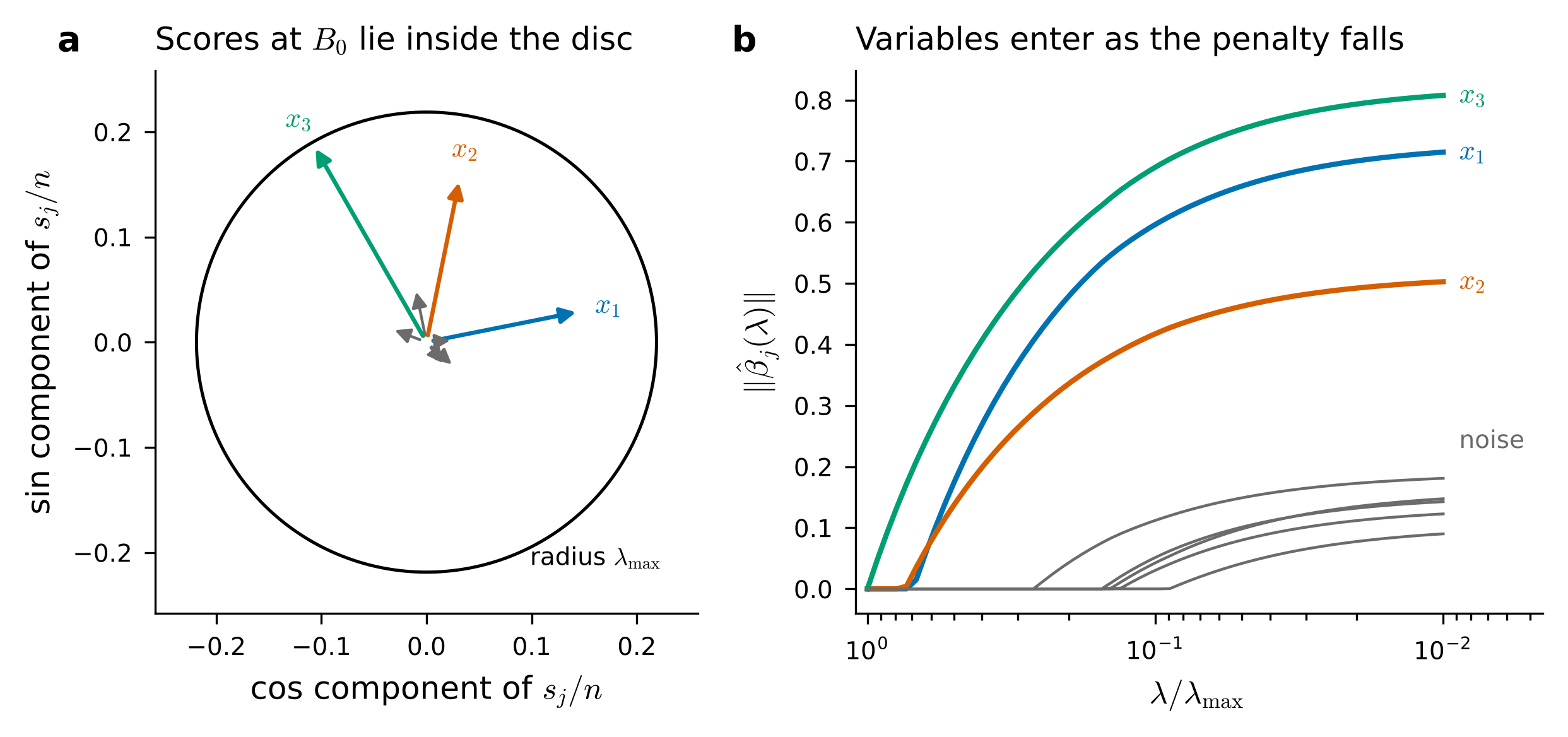}
\caption{Proposition~\ref{tc:prop:lmax} on simulated data ($n=300$, eight standardised Gaussian covariates, active rows $\bbeta_1=(0.8,0)$, $\bbeta_2=(0,0.6)$, $\bbeta_3=(-0.4,0.4)$, intercept $(2,0)$). (a) Score vectors $\bs_j(\bB_0)/n$ at the intercept-only fit; the circle has radius $\lambda_{\max}=0.219$, attained by $x_3$; grey arrows are the five noise variables. (b) Group norms $\|\hat\bbeta_j(\lambda)\|$ along 60 log-spaced $\lambda$ from $\lambda_{\max}$ to $0.01\lambda_{\max}$ (warm starts). Solving at $1.001\lambda_{\max}$ gave no active variable and at $0.999\lambda_{\max}$ only $x_3$; the KKT residual at the end of the path was $1.1\times10^{-7}$.}
\label{tc:fig:kkt}
\end{figure}

\begin{intuition}
Each covariate has a score \emph{vector} $\bs_j/n\in\R^2$. A covariate stays out of the model as long as its score vector fits inside the disc of radius $\lambda v_j$. The first covariate to enter as $\lambda$ falls is the one whose score vector is longest relative to $v_j$ (Figure~\ref{tc:fig:kkt}). Only this first entry can be read off the scores at $\bB_0$: once a variable is in the model, the fit, and with it all the other scores, changes.
\end{intuition}

\begin{aplemma}[Back-transformation, paper \S3.3]\label{tc:lem:back}
If $x_{ij}^{\mathrm{std}}=(x_{ij}-\bar x_j)/s_j$ and $\tilde\bbeta_0,\tilde\bbeta_j$ are coefficients on the standardised scale, then the same linear predictors are obtained on the original scale with $\hat\bbeta_j=\tilde\bbeta_j/s_j$ and $\hat\bbeta_0=\tilde\bbeta_0-\sum_j\bar x_j\hat\bbeta_j$.
\end{aplemma}

\begin{proof}
$\tilde\bbeta_0+\sum_j\tilde\bbeta_j(x_{ij}-\bar x_j)/s_j=(\tilde\bbeta_0-\sum_j\bar x_j\tilde\bbeta_j/s_j)+\sum_jx_{ij}\tilde\bbeta_j/s_j$. The likelihood depends on $\bB$ only through the $\beeta_i$. (The penalty, by contrast, is applied on the standardised scale, so the penalised estimator is not equivariant to rescaling the covariates; standardising first is what makes the penalty treat them alike.)
\end{proof}

\subsection{The adaptive group LASSO}\label{tc:sec:alasso}

\begin{aplemma}[Rescaling, paper \S3.4]\label{tc:lem:adresc}
With $v_j>0$, $x^\ast_{ij}=x_{ij}/v_j$ and $\bbeta_j^\ast=v_j\bbeta_j$, the adaptive problem \eqref{tc:eq:Q} is the ordinary group LASSO (all weights 1) in the rescaled variables, and $\hat\bbeta_j=\hat\bbeta^\ast_j/v_j$.
\end{aplemma}

\begin{proof}
$x_{ij}\bbeta_j=x^\ast_{ij}\bbeta^\ast_j$ for every $i,j$, so every $\beeta_i$, and hence $\ell$, is unchanged, while $\lambda\sum_jv_j\|\bbeta_j\|=\lambda\sum_j\|\bbeta_j^\ast\|$. The change of variables is a bijection.
\end{proof}

\begin{aplemma}[\textsf{glmnet} with penalty factors]\label{tc:lem:adglm}
With penalty factors $v_j$, which \textsf{glmnet} rescales to sum to $p$, the value $\lambda_g=\frac{n\lambda}{\sum_kw_k}\cdot\frac1p\sum_jv_j$ reproduces \eqref{tc:eq:Q}; the smallest $\lambda$ that excludes every variable is $\lambda_{\max}^{\mathrm{ad}}$, given by \eqref{tc:eq:lmax} with the factors $1/v_j$.
\end{aplemma}

\begin{proof}
This is Lemma~\ref{tc:lem:glmnet} and Proposition~\ref{tc:prop:lmax} with general $v_j$.
\end{proof}

Write $\bbeta^\star$ for the true parameter, $S=\{j\ge1:\bbeta^\star_j\neq\bm0\}$, $\hat S=\{j:\hat\bbeta^{\mathrm{ad}}_j\neq\bm0\}$, $\bbeta_S$ for the vector stacking the intercept and the $\bbeta_j$, $j\in S$, and $\Info_S$ for the corresponding block of $\Info(\bbeta^\star)$ (Theorem~\ref{tc:thm:asym}).

\begin{aptheorem}[Paper: Proposition 3; oracle property]\label{tc:thm:oracle}
Assume (A0)--(A2), $p$ fixed, adaptive weights $v_j=\|\check\bbeta_j\|^{-\gamma}$ ($\gamma>0$) from a $\sqrt n$-consistent initial estimator, and
\[
\sqrt n\,\lambda\to0\qquad\text{and}\qquad n^{(1+\gamma)/2}\lambda\to\infty .
\]
Then $P(\hat S=S)\to1$ and $\sqrt n(\hat\bbeta^{\mathrm{ad}}_S-\bbeta^\star_S)\xrightarrow{d}N(\bm0,\Info_S^{-1})$, the asymptotic law of the MLE computed with $S$ known.
\end{aptheorem}

\begin{roadmap}
We follow \citet{zou2006}, in the grouped form of \citet{wang2008}. Rescale the objective by $n$ and look at it as a function of the local parameter $\bm h=\sqrt n(\bbeta-\bbeta^\star)$. The likelihood part becomes the same random quadratic as in Theorem~\ref{tc:thm:asym}. The penalty part vanishes for the relevant variables, because their weights stay bounded and $\lambda$ is small, but explodes for the irrelevant ones, whose weights grow like $n^{\gamma/2}$. The limit objective is $+\infty$ unless the irrelevant coordinates of $\bm h$ are zero, so the limit minimiser is the oracle estimator. Selection consistency then follows from the KKT conditions.
\end{roadmap}

\begin{proof}
Let $\lambda_n=n\lambda$, so $n Q_\lambda=-\ell+\lambda_n\sum_jv_j\|\bbeta_j\|$, and the conditions read $\lambda_n/\sqrt n\to0$ and $\lambda_nn^{(\gamma-1)/2}\to\infty$.

\emph{Step 1 (the localised objective).} Define
\[
V_n(\bm h)=-\{\ell(\bbeta^\star+\bm h/\sqrt n)-\ell(\bbeta^\star)\}+\lambda_n\sum_{j=1}^pv_j\bigl(\|\bbeta^\star_j+\bm h_j/\sqrt n\|-\|\bbeta^\star_j\|\bigr),
\]
which is convex in $\bm h$ and minimised at $\hat{\bm h}_n=\sqrt n(\hat\bbeta^{\mathrm{ad}}-\bbeta^\star)$. By Step 3 of Theorem~\ref{tc:thm:asym}, the first term equals $-\bm h^\top\bm U_n+\tfrac12\bm h^\top\Info\bm h+o_p(1)$, uniformly on compacts, with $\bm U_n\xrightarrow{d}\bzeta\sim N(\bm0,\Info)$.

\emph{Step 2 (relevant variables).} For $j\in S$, $v_j\to\|\bbeta^\star_j\|^{-\gamma}$ in probability (the initial estimator is consistent), and $\sqrt n(\|\bbeta^\star_j+\bm h_j/\sqrt n\|-\|\bbeta^\star_j\|)\to\bm h_j^\top\bbeta^\star_j/\|\bbeta^\star_j\|$. The $j$-th penalty term is $(\lambda_n/\sqrt n)\,v_j\sqrt n(\cdots)=o_p(1)$.

\emph{Step 3 (irrelevant variables).} For $j\notin S$, $\bbeta^\star_j=\bm0$, and the term equals
\[
\lambda_nv_j\frac{\|\bm h_j\|}{\sqrt n}=\lambda_nn^{(\gamma-1)/2}\cdot\frac{\|\bm h_j\|}{(\sqrt n\|\check\bbeta_j\|)^\gamma}.
\]
Since $\sqrt n\|\check\bbeta_j\|=O_p(1)$, this tends to $+\infty$ in probability if $\bm h_j\neq\bm0$ and equals $0$ if $\bm h_j=\bm0$.

\emph{Step 4 (limit and argmin).} Hence $V_n(\bm h)\to V(\bm h)$ in distribution for each fixed $\bm h$, where $V(\bm h)=-\bm h_S^\top\bzeta_S+\tfrac12\bm h_S^\top\Info_S\bm h_S$ if $\bm h_j=\bm0$ for all $j\notin S$, and $V(\bm h)=+\infty$ otherwise. The $V_n$ are convex and $V$ has the unique minimiser $(\Info_S^{-1}\bzeta_S,\bm0)$. By the argmin theorem for convex processes (\citealp{knight2000}; \citealp{hjort2011}), $\hat{\bm h}_{n,S}\xrightarrow{d}\Info_S^{-1}\bzeta_S$ and $\hat{\bm h}_{n,j}\xrightarrow{d}\bm0$ for $j\notin S$. Because $\Cov(\bzeta_S)=\Info_S$, $\Info_S^{-1}\bzeta_S\sim N(\bm0,\Info_S^{-1}\Info_S\Info_S^{-1})=N(\bm0,\Info_S^{-1})$.

\emph{Step 5 ($S\subseteq\hat S$).} For $j\in S$, $\hat\bbeta^{\mathrm{ad}}_j\to\bbeta^\star_j\neq\bm0$ in probability, so $P(j\in\hat S)\to1$.

\emph{Step 6 ($\hat S\subseteq S$).} Let $j\notin S$. If $\hat\bbeta^{\mathrm{ad}}_j\neq\bm0$, the KKT condition (Lemma~\ref{tc:lem:subdiff}) gives
\[
\frac{\|\bs_j(\hat\bB)\|}{\sqrt n}=\frac{\lambda_nv_j}{\sqrt n}=\frac{\lambda_nn^{(\gamma-1)/2}}{(\sqrt n\|\check\bbeta_j\|)^\gamma}\xrightarrow{p}\infty .
\]
But $\bs_j(\hat\bB)/\sqrt n=\bs_j(\bbeta^\star)/\sqrt n+\{\bs_j(\hat\bB)-\bs_j(\bbeta^\star)\}/\sqrt n$. The first part is $O_p(1)$ by Step 1 of Theorem~\ref{tc:thm:asym}. By Corollary~\ref{tc:cor:smooth}(i) and (A1), the second is at most $\tfrac12\lambda_{\max}(\bX^\top\bX)\|\hat\bbeta-\bbeta^\star\|/\sqrt n=O(n)\,O_p(n^{-1/2})/\sqrt n=O_p(1)$. Hence $P(j\in\hat S)\to0$, and together with Step 5, $P(\hat S=S)\to1$.
\end{proof}

\begin{figure}[ht]
\centering
\includegraphics[width=\textwidth]{\figdir 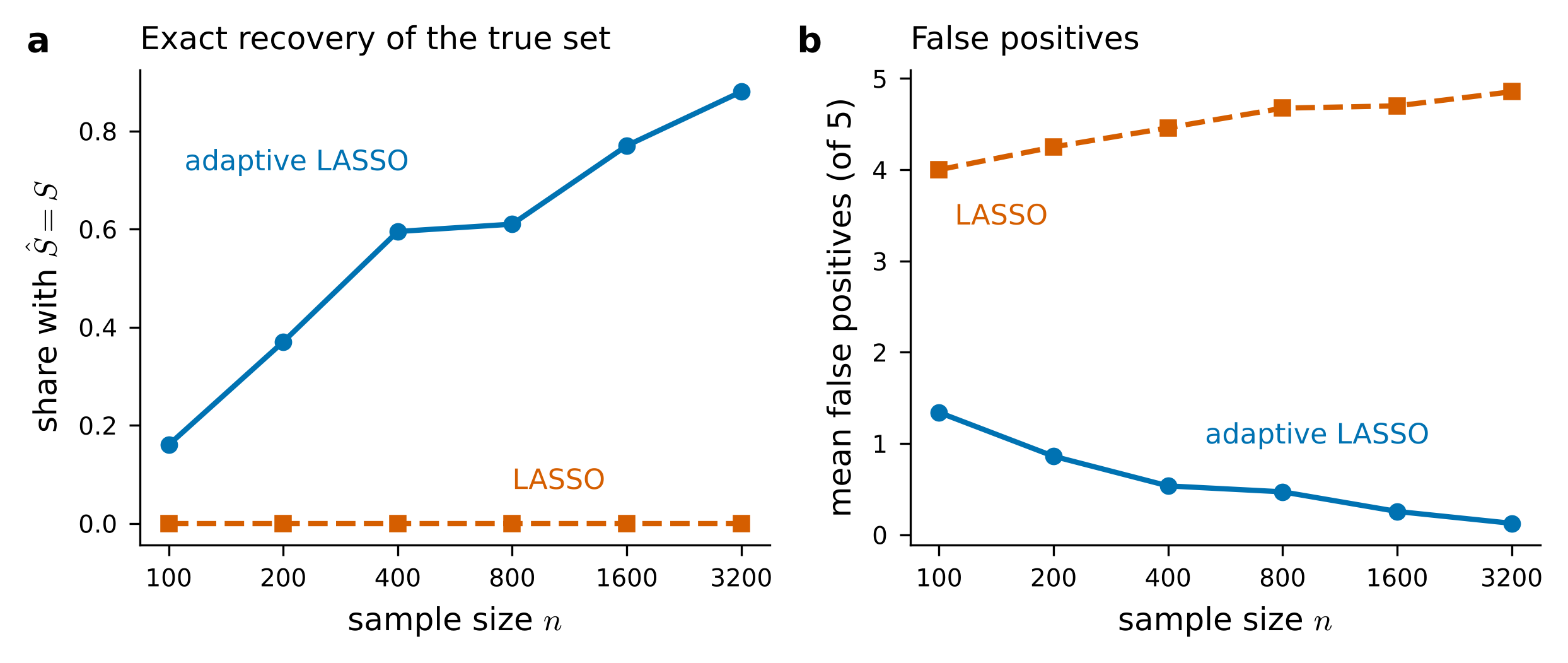}
\caption{Theorem~\ref{tc:thm:oracle} in simulation. 200 data sets per $n$; eight standardised Gaussian covariates, three active (rows $(0.8,0)$, $(0,0.6)$, $(-0.4,0.4)$), intercept $(2,0)$; $\lambda=n^{-3/4}$; adaptive weights $1/\|\check\bbeta_j\|$ from the unpenalised MLE. (a) Share of data sets with exactly $\hat S=S$: adaptive LASSO $0.16$ at $n=100$ rising to $0.88$ at $n=3200$; LASSO $0$ throughout. (b) Mean number of false positives (out of 5): LASSO from $4.00$ to $4.86$, adaptive LASSO from $1.34$ to $0.12$. Both methods kept all three active variables in essentially every data set (mean between $2.90$ and $3.00$).}
\label{tc:fig:oracle}
\end{figure}

\begin{apremark}
(i) The unpenalised MLE meets the condition on the initial estimator, by Theorem~\ref{tc:thm:asym}. The ridge fit used when $p\ge n$ is not covered, since the theorem assumes $p$ fixed. (ii) The convergence is pointwise in $\bbeta^\star$, not uniform: coefficients of order $n^{-1/2}$ can be missed with non-vanishing probability, so the limit law does not justify naive confidence intervals after selection. (iii) With $\gamma=1$ and $\lambda=n^{-3/4}$, both rate conditions hold; this is the choice in Figure~\ref{tc:fig:oracle}. The plain LASSO with the same $\lambda$ keeps noise variables: their scores satisfy $\|\bs_j\|/n\asymp n^{-1/2}\gg\lambda$.
\end{apremark}

\subsection{The circular \texorpdfstring{$\gamma$}{gamma}--OMP}\label{tc:sec:omp}

Throughout this section the candidate covariates are standardised ($\sum_ix_{ij}=0$, $\sum_ix_{ij}^2=n-1$). $\mathcal S$ is the current set, $\bX_{\mathcal S}$ the design with an intercept and the columns in $\mathcal S$, $\hat\bB_{\mathcal S}$ the MLE, and $\br_i=\by_i-\hat\bmm_i$ the score residuals.

\subsubsection{The association measure is the score}

\begin{aplemma}[Paper: \S4.2]\label{tc:lem:score}
(i) If the model on $\mathcal S$ is enlarged by variable $j\notin\mathcal S$ with coefficient $\bbeta_j$, the score of $\bbeta_j$ at $(\hat\bB_{\mathcal S},\bbeta_j=\bm0)$ is $\bs_j=\sum_ix_{ij}\br_i=\bm{\mathcal R}^\top\bx_j$, so $g_j=\|\bs_j\|^2$ is the squared norm of that score.
(ii) At the exact MLE, $\bX_{\mathcal S}^\top\bm{\mathcal R}=\bm0$. In particular $\sum_i\br_i=\bm0$, and every candidate in $\spn(\bX_{\mathcal S})$ has $g_j=0$.
\end{aplemma}

\begin{proof}
(i) In the enlarged model, $\beeta_i=\hat\bB_{\mathcal S}^\top\bx_{i,\mathcal S}+x_{ij}\bbeta_j$. At $\bbeta_j=\bm0$ the fitted means are $\hat\bmm_i$, and by Lemma~\ref{tc:lem:hess} the row of the score belonging to $\bbeta_j$ is $\sum_ix_{ij}(\by_i-\hat\bmm_i)$.
(ii) The score equations $\bS(\hat\bB_{\mathcal S})=\bX_{\mathcal S}^\top(\bY-\hat{\bm M})=\bm0$ hold at an interior maximiser. The intercept row gives $\sum_i\br_i=\bm0$. If $\bx_j=\bX_{\mathcal S}\bm a$, then $\bs_j=\bm{\mathcal R}^\top\bX_{\mathcal S}\bm a=\bm0$.
\end{proof}

\begin{apremark}[Score versus score test]
$g_j$ ranks candidates by the steepness of the log-likelihood, not by the score-test statistic $\bs_j^\top\{\Info^{jj\cdot}\}^{-1}\bs_j$, which would weight the two components by the efficient information of $\bbeta_j$. The two rankings coincide asymptotically only when that information is proportional to $\bI_2$. This happens, for example, under an intercept-only fit with $\hat\kappa\to0$, where $\bW=\tfrac12\bI_2$.
\end{apremark}

\subsubsection{The QR step}

\begin{aplemma}[Paper: \S4.3]\label{tc:lem:vif}
Let $\bX_{\mathcal S}=\bQ_{\mathcal S}\bm U_{\mathcal S}$ with $\bQ_{\mathcal S}$ having orthonormal columns, $\bP_{\mathcal S}=\bQ_{\mathcal S}\bQ_{\mathcal S}^\top$ and $\bm v_j=(\bI-\bP_{\mathcal S})\bx_j$. Then
\[
\frac{\|\bm v_j\|^2}{n-1}=1-R^2_{j\mid\mathcal S}=\frac1{\mathrm{VIF}_{j\mid\mathcal S}} ,
\]
where $R^2_{j\mid\mathcal S}$ is the coefficient of determination of the least-squares regression of $\bx_j$ on $\bX_{\mathcal S}$.
\end{aplemma}

\begin{proof}
$\bP_{\mathcal S}$ is the orthogonal projector onto $\spn(\bX_{\mathcal S})=\spn(\bQ_{\mathcal S})$, so $\|\bm v_j\|^2$ is the residual sum of squares of that regression. Because $\bX_{\mathcal S}$ contains the intercept, $R^2=1-\mathrm{RSS}/\mathrm{TSS}$ with $\mathrm{TSS}=\sum_i(x_{ij}-\bar x_j)^2=\|\bx_j\|^2=n-1$ for a standardised column. The VIF is $1/(1-R^2)$ by definition.
\end{proof}

\begin{aplemma}[Permanent removal]\label{tc:lem:mono}
If $\mathcal S\subseteq\mathcal S'$, then $\|(\bI-\bP_{\mathcal S'})\bx\|^2=\|(\bI-\bP_{\mathcal S})\bx\|^2-\|(\bP_{\mathcal S'}-\bP_{\mathcal S})\bx\|^2\le\|(\bI-\bP_{\mathcal S})\bx\|^2$. Hence a candidate that fails the tolerance $\|\bm v_j\|^2/(n-1)>\delta$ once fails it at every later step of the forward path.
\end{aplemma}

\begin{proof}
$\spn(\bX_{\mathcal S})\subseteq\spn(\bX_{\mathcal S'})$ gives $\bP_{\mathcal S'}\bP_{\mathcal S}=\bP_{\mathcal S}\bP_{\mathcal S'}=\bP_{\mathcal S}$, so $\bP_{\mathcal S'}-\bP_{\mathcal S}$ is the orthogonal projector onto the orthogonal complement of $\spn(\bX_{\mathcal S})$ inside $\spn(\bX_{\mathcal S'})$. Then $(\bI-\bP_{\mathcal S})\bx=(\bI-\bP_{\mathcal S'})\bx+(\bP_{\mathcal S'}-\bP_{\mathcal S})\bx$ is a sum of two orthogonal vectors, and Pythagoras gives the identity. The sets of the forward path are nested, so the residual norm of a fixed candidate can only shrink.
\end{proof}

\begin{figure}[ht]
\centering
\includegraphics[width=0.6\textwidth]{\figdir 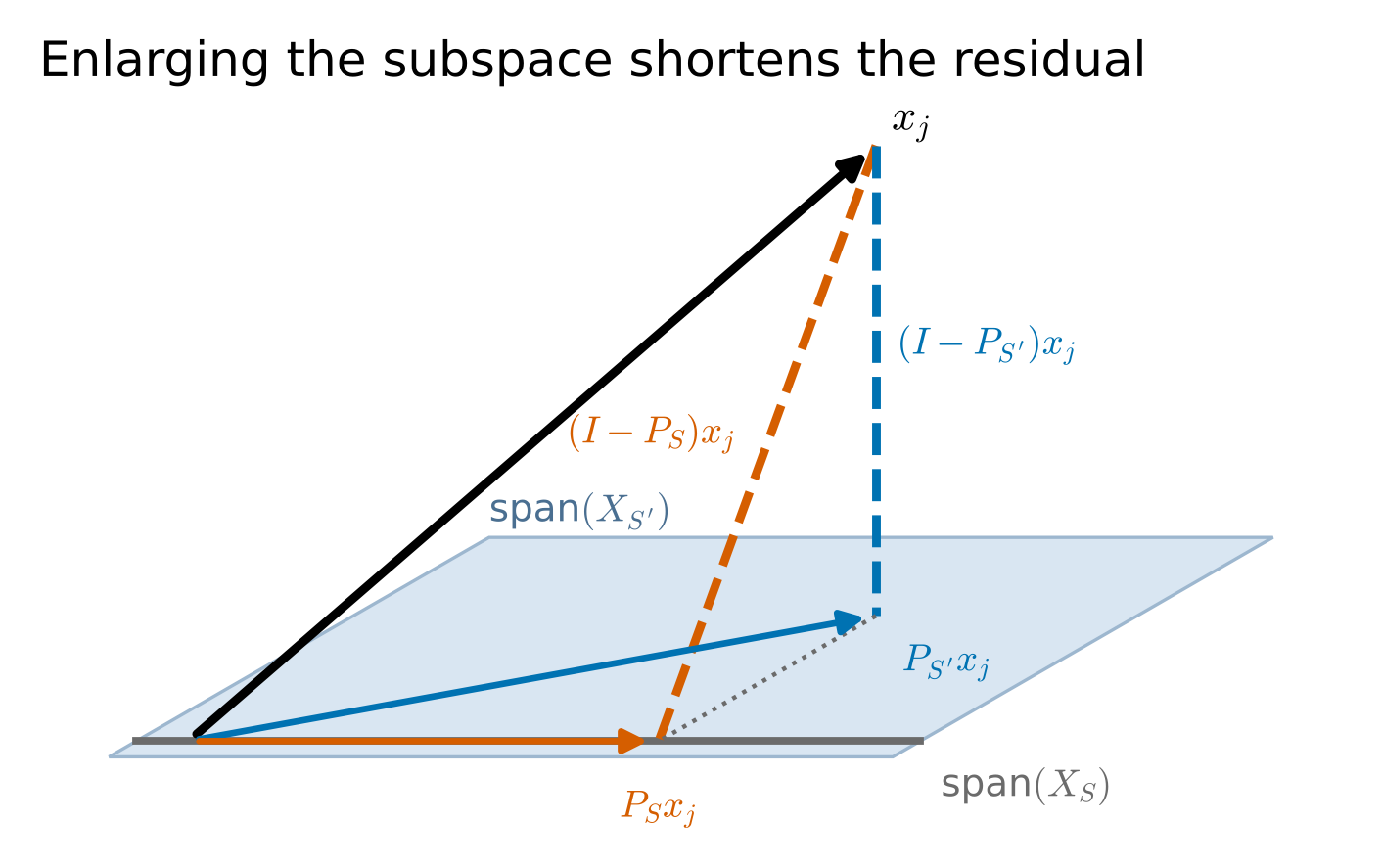}
\caption{Lemmas~\ref{tc:lem:vif}--\ref{tc:lem:mono}. Projecting a candidate $\bx_j$ onto a larger subspace ($\spn(\bX_{\mathcal S'})$, the plane) leaves a shorter residual than projecting it onto a smaller one ($\spn(\bX_{\mathcal S})$, the line inside the plane). In this example the lengths are $0.90$ and $1.20$. The squared residual divided by $n-1$ is $1-R^2$, the reciprocal of the variance inflation factor.}
\label{tc:fig:proj}
\end{figure}

\subsubsection{The permutation test}

For the first step ($\mathcal S=\emptyset$), let $T_j(\bY)=\hat\ell_{\{j\}}(\bY)-\hat\ell_\emptyset(\bY)$. The paper's test draws permutations $\pi_1,\dots,\pi_L$ uniformly and independently, computes $T^{(b)}=T_{j^\ast}(\bY_{\pi_b})$ with the candidate $j^\ast=j^\ast(\bY)$ selected on the original data, and reports $p=\{1+\#\{b:T^{(b)}\ge T\}\}/(L+1)$.

\begin{approposition}[Validity for a fixed variable]\label{tc:prop:perm}
Let $j$ be fixed in advance and let the global null hold: $\by_1,\dots,\by_n$ are i.i.d.\ and independent of $\bX$. Then $P(p\le\alpha)\le\alpha$ for every $\alpha\in(0,1)$ and every $L$.
\end{approposition}

\begin{proof}
Let $\pi_0$ be the identity and $T_b=T_j(\bY_{\pi_b})$, $b=0,\dots,L$. Let $\sigma$ be a uniform random permutation independent of everything. Under the null, $\bY_\sigma$ has the same distribution as $\bY$ given $\bX$. Replacing $\bY$ by $\bY_\sigma$ therefore does not change the joint law of $(T_0,\dots,T_L)$, but it turns the permutations into $\sigma,\ \sigma\circ\pi_1,\dots,\sigma\circ\pi_L$, which are i.i.d.\ uniform. The statistics $T_j(\bY_{\sigma\circ\pi_b})$ are then exchangeable, so $(T_0,\dots,T_L)$ is exchangeable. The rank of $T_0$ among $L+1$ exchangeable values is therefore uniform (ties counted against $T_0$ only make $p$ larger). Hence $P\{1+\#\{b\ge1:T_b\ge T_0\}\le k\}\le k/(L+1)$, and $P(p\le\alpha)\le\lfloor\alpha(L+1)\rfloor/(L+1)\le\alpha$. See also \citet{hemerik2018}.
\end{proof}

\begin{figure}[ht]
\centering
\includegraphics[width=\textwidth]{\figdir 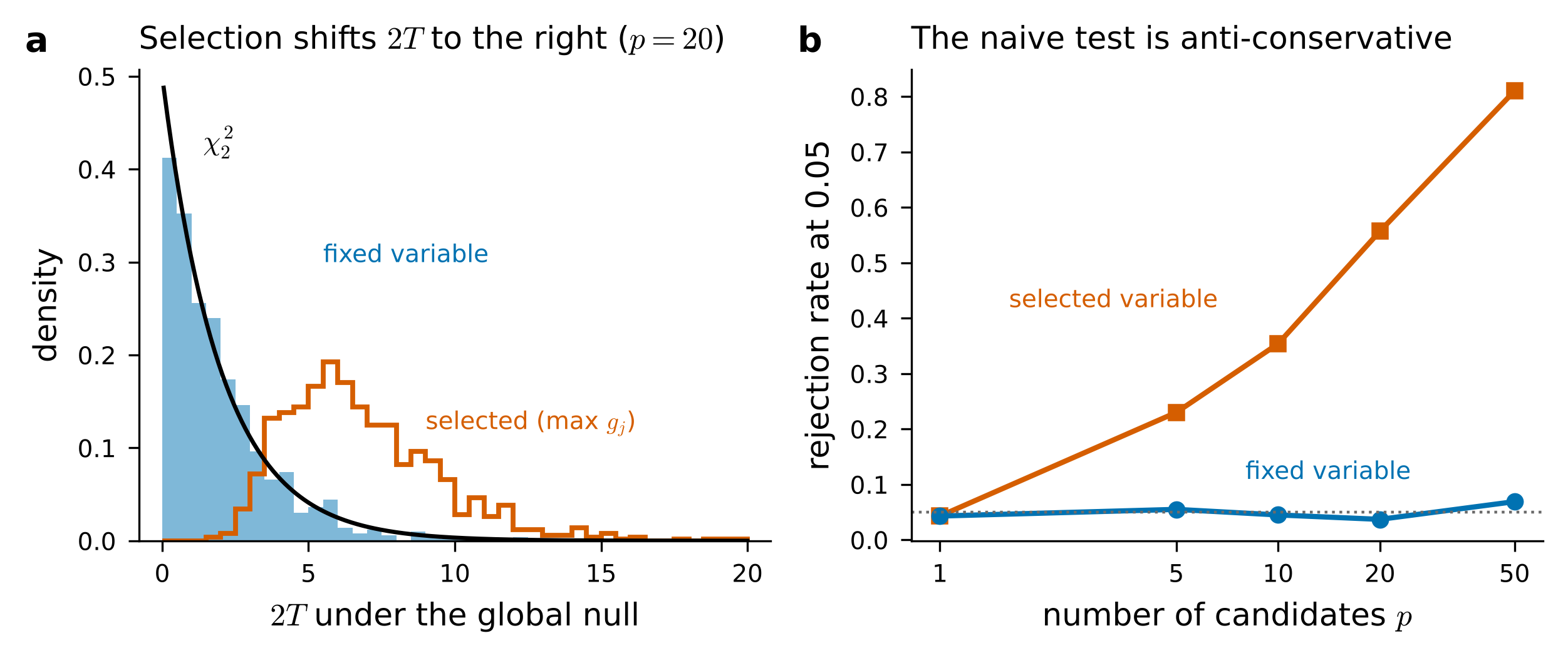}
\caption{Proposition~\ref{tc:prop:reselect}. 1000 null data sets per $p$: $n=200$ i.i.d.\ $\mathrm{vM}(0.5,2)$ angles and $p$ independent standardised Gaussian covariates. For each data set, $2T$ was computed for the variable with the largest $g_j$ (``selected'') and for covariate 1 (``fixed''). (a) Null densities for $p=20$ against $\chi^2_2$, the large-sample null of a fixed variable. (b) Share of data sets with $2T$ above the 95\% point of $\chi^2_2$: selected $0.043$, $0.230$, $0.354$, $0.557$, $0.810$ for $p=1,5,10,20,50$; fixed between $0.037$ and $0.069$. The $\chi^2_2$ reference stands in for a permutation null for speed; for a fixed variable both are valid.}
\label{tc:fig:sel}
\end{figure}

\begin{approposition}[Selection breaks exactness; re-selection restores it]\label{tc:prop:reselect}
In the paper's test, $j^\ast$ depends on $\bY$, but the permuted statistics use the same $j^\ast$, so the proof of Proposition~\ref{tc:prop:perm} does not apply. Under the global null the test is anti-conservative, increasingly so as $p$ grows (Figure~\ref{tc:fig:sel}). If instead the candidate is re-selected on each permuted data set,
\[
M(\bY)=T_{j^\ast(\bY)}(\bY),\qquad T^{(b)}=M(\bY_{\pi_b})=T_{j^\ast(\bY_{\pi_b})}(\bY_{\pi_b}),
\]
the test is exact in the sense of Proposition~\ref{tc:prop:perm}. Its cost is the same: one fit per permutation, plus $O(np)$ operations to recompute the $g_j$.
\end{approposition}

\begin{proof}
$M$ is a fixed function of the data, so the exchangeability argument of Proposition~\ref{tc:prop:perm} applies with $T_j$ replaced by $M$. For the cost, $g_j(\bY_\pi)=\|\sum_ix_{ij}(\by_{\pi(i)}-\bar\by)\|^2$ needs no model fit, and $M(\bY_\pi)$ needs one fit, for the selected variable. Anti-conservativeness of the original test: asymptotically, under the null, $2T_j\approx\bs_j^\top(n\bW_0)^{-1}\bs_j$ with $\bW_0$ the common $\bW$ of the intercept-only fit. This statistic is strongly correlated with $g_j=\|\bs_j\|^2$, so $2T_{j^\ast}$ behaves like the maximum of $p$ correlated $\chi^2_2$ variables rather than a single one. This is the heuristic behind Figure~\ref{tc:fig:sel}, which documents the effect numerically.
\end{proof}

\begin{apremark}[A direct check]
We ran both permutation tests on 300 null data sets ($n=200$ i.i.d.\ $\mathrm{vM}(0.5,2)$ angles, $p=20$ independent standardised Gaussian covariates, $L=99$ random permutations each). At level $0.05$, the paper's test, which keeps the originally selected $j^\ast$, rejected in $54.3\%$ of the data sets. The test that re-selects inside each permutation rejected in $4.0\%$, consistent with the nominal $5\%$ (a binomial standard error with 300 data sets is about $1.3$ percentage points).
\end{apremark}

\begin{apremark}[Later steps]
For $\mathcal S\neq\emptyset$ the paper permutes the angular residuals $\epsilon_i=\theta_i-\hat\mu_i$ of the reduced model, in the spirit of \citet{freedman1983}. Under $H_0$ the true errors $\theta_i-\mu_i$ are independent $\mathrm{vM}(0,\kappa_i)$. They are exchangeable only when all $\kappa_i$ are equal, and $\hat\mu_i$ is estimated, so this test is approximate. Re-selecting $j^\ast$ inside each permutation removes the selection effect here too, but not this approximation. Re-selection inside permutations is the idea behind the max-$T$ procedures of \citet{westfall1993}.
\end{apremark}

\subsubsection{The extended BIC}

\begin{aplemma}[Paper: \S4.5]\label{tc:lem:ebic}
Along the nested path $\mathcal S_0\subset\dots\subset\mathcal S_K$ with $|\mathcal S_k|=k$ and $T_{k+1}=\hat\ell_{\mathcal S_{k+1}}-\hat\ell_{\mathcal S_k}$,
\[
\mathrm{eBIC}_\gamma(\mathcal S_{k+1})-\mathrm{eBIC}_\gamma(\mathcal S_k)=-2T_{k+1}+2\log n+2\gamma\log\frac{p^\ast-k}{k+1} .
\]
In particular, the first variable lowers the eBIC iff $2T_1>2\log n+2\gamma\log p^\ast$. Under the global null, with $2T_j$ approximately $\chi^2_2$ for each fixed $j$, the probability that the first step adds a variable is approximately at most $p^{\ast\,1-\gamma}/n$.
\end{aplemma}

\begin{proof}
$\mathrm{eBIC}_\gamma(\mathcal S_k)=-2\hat\ell_{\mathcal S_k}+2k\log n+2\gamma\log\binom{p^\ast}{k}$, and $\binom{p^\ast}{k+1}/\binom{p^\ast}{k}=(p^\ast-k)/(k+1)$. For the bound: the event requires $2T_j>2\log n+2\gamma\log p^\ast$ for the selected $j$, hence for some $j$. A $\chi^2_2$ variable exceeds $x$ with probability $e^{-x/2}$, and the union bound over $p^\ast$ candidates gives $p^\ast e^{-\log n-\gamma\log p^\ast}=p^{\ast\,1-\gamma}/n$.
\end{proof}

\begin{approposition}[The choice of $\gamma$]\label{tc:prop:gamma}
With $\tau=\log p^\ast/\log n$, the consistency condition $\gamma>1-1/(2\tau)$ of \citet{chen2012} reads $\gamma>1-\log n/(2\log p^\ast)$. The paper's rule $\gamma=\min\{1,\max\{0,1-\log n/(2\log p^\ast)+0.05\}\}$ meets it whenever the result is below 1, and gives $\gamma=0$ (the ordinary BIC) iff $p^\ast\le n^{1/2.1}$.
\end{approposition}

\begin{proof}
$1-\log n/(2\log p^\ast)+0.05\le0\iff\log n/(2\log p^\ast)\ge1.05\iff\log p^\ast\le\log n/2.1$. If $\sqrt[2.1]{n}<p^\ast\le\sqrt n$, the rule gives a small positive $\gamma\le0.05$. For example, $n=500$, $p^\ast=22$ gives $\gamma\approx0.045$.
\end{proof}

\begin{figure}[ht]
\centering
\includegraphics[width=\textwidth]{\figdir 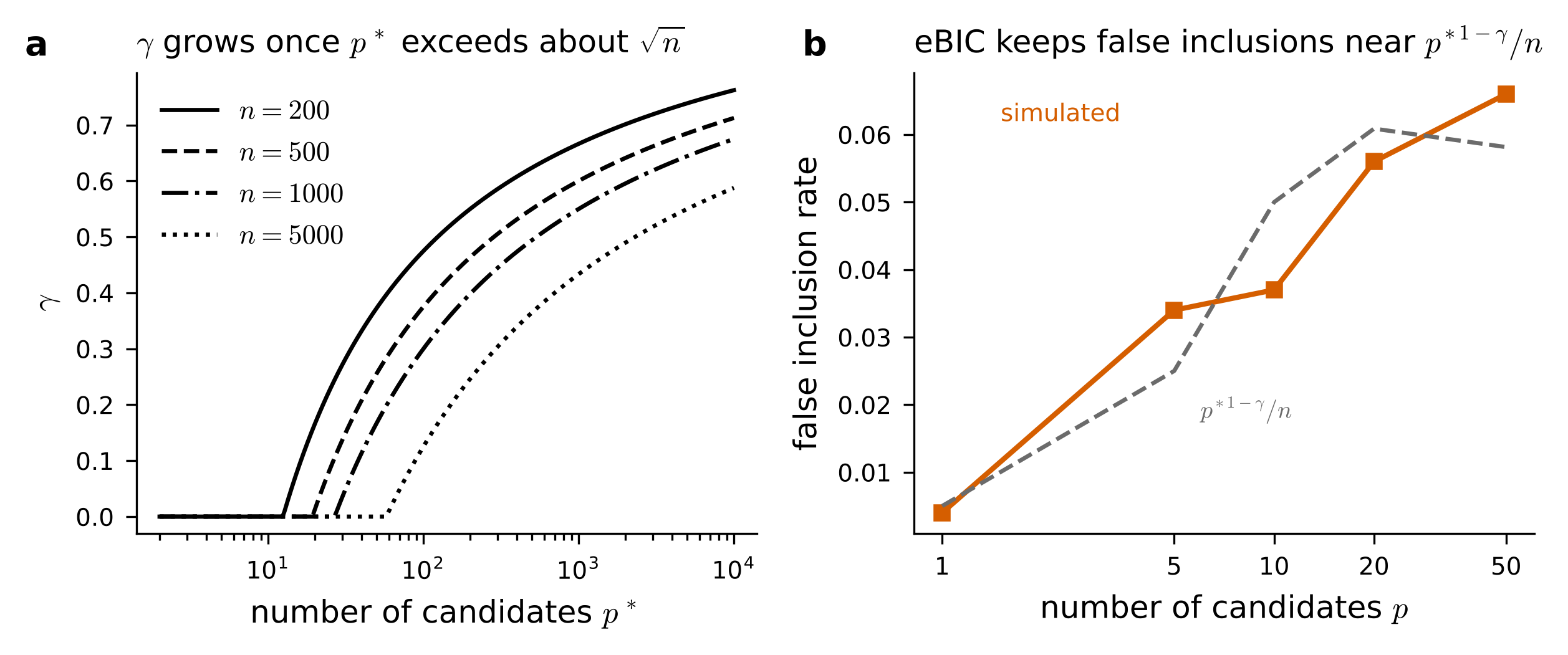}
\caption{Lemma~\ref{tc:lem:ebic} and Proposition~\ref{tc:prop:gamma}. (a) The paper's $\gamma$ as a function of the number of candidates for four sample sizes. (b) Under the null design of Figure~\ref{tc:fig:sel} ($n=200$), the share of data sets in which the eBIC adds the first selected variable, against the heuristic $p^{\ast\,1-\gamma}/n$: $0.004$ vs $0.005$, $0.034$ vs $0.025$, $0.037$ vs $0.050$, $0.056$ vs $0.061$, $0.066$ vs $0.058$, for $p=1,5,10,20,50$.}
\label{tc:fig:ebic}
\end{figure}

\subsubsection{Greedy approximation guarantees}\label{tc:sec:greedy}

\paragraph{What \citet{elenberg2018} prove.} For a function $l:\R^p\to\R$ and a domain $\Omega$ of pairs $(\bm x,\bm y)$, $l$ is restricted strongly concave with parameter $m_\Omega$ and restricted smooth with parameter $M_\Omega$ on $\Omega$ if \citep[Definition~3]{elenberg2018}
\[
-\frac{m_\Omega}{2}\|\bm y-\bm x\|_2^2\ \ge\ l(\bm y)-l(\bm x)-\langle\nabla l(\bm x),\bm y-\bm x\rangle\ \ge\ -\frac{M_\Omega}{2}\|\bm y-\bm x\|_2^2\qquad\text{for all }(\bm x,\bm y)\in\Omega .
\]
They write $(m_k,M_k)$ for the domain $\Omega_k$ of pairs of $k$-sparse vectors that differ in at most $k$ entries, and $\tilde M_k$ for the smoothness on the smaller domain $\tilde\Omega_k$ of pairs that differ in \emph{one} entry. Clearly $\tilde M_k\le M_k$. With $f(\mathcal S)=\max_{\mathrm{supp}(\bm\beta)\subseteq\mathcal S}l(\bm\beta)-l(\bm 0)$, their results are as follows.

\begin{aptheorem}[\citealp{elenberg2018}, Theorems~1, 3 and~5]\label{tc:thm:elen}
(i) The submodularity ratio satisfies $\gamma_{\mathsf U,k}\ge m_{|\mathsf U|+k}/\tilde M_{|\mathsf U|+1}\ge m_{|\mathsf U|+k}/M_{|\mathsf U|+k}$.
(ii) Forward stepwise selection gives $f^{\mathrm{FS}}\ge(1-e^{-\gamma_{\mathsf S^G_k,k}})f^{\mathrm{OPT}}\ge(1-e^{-m/M})f^{\mathrm{OPT}}$ with $(m,M)$ on $\Omega_{2k}$.
(iii) Orthogonal matching pursuit gives $f^{\mathrm{OMP}}\ge(1-e^{-m/M})f^{\mathrm{OPT}}$ with $(m,M)$ on $\Omega_{2k}$. Its proof (Lemma~4 there) uses $m_{i+k}$ and $\tilde M_{i+1}$ at step $i\le k-1$, so it gives the sharper factor $1-e^{-m_{2k}/\tilde M_{k}}$.
\end{aptheorem}

\paragraph{Checking the paper's statement.} The paper states the submodularity ratio bound $\gamma\ge m_{2k}/M_{k+1}$ and the guarantee $f(\hat S_k)\ge(1-e^{-m_{2k}/M_{k+1}})\max_{|S|\le k}f(S)$ for both OMP and forward selection. This agrees with Theorem~\ref{tc:thm:elen}: with $|\mathsf U|=k$, part (i) gives $\gamma\ge m_{2k}/\tilde M_{k+1}$, and $\tilde M_{k+1}\le M_{k+1}$ makes $m_{2k}/M_{k+1}$ a valid, slightly weaker, lower bound. Two points still need care before the result can be applied to von Mises regression:
\begin{itemize}
\item \emph{Groups.} \citet{elenberg2018} count single coordinates. Here each covariate brings a block $\bbeta_j\in\R^2$, OMP selects the block with the largest gradient \emph{norm} $\|\bs_j\|$, and an unpenalised intercept is always present. Their proof of Theorem~1 bounds the gain of a single coordinate $j$ by moving along the coordinate $\beta^{(\mathsf L\cup\mathsf S)}_j$. For a block this move only gives $\langle\bm g_j,\bm b_j\rangle^2/\|\bm b_j\|^2\le\|\bm g_j\|^2$, which is the wrong direction for the inequality. The fix is to move along the gradient block itself, as in their OMP proof.
\item \emph{Domain.} On all of $\Omega_{2k}$ the von Mises log-likelihood has $m=0$: by Theorem~\ref{tc:thm:Aconc} and Lemma~\ref{tc:lem:bessel}(vi), $A'(\kappa)\to0$ as $\kappa\to\infty$. Restricted strong concavity holds only where the concentrations stay bounded. Their proofs use strong concavity only between maximum likelihood fits on nested supports, so a bound on the concentrations of those fits suffices.
\end{itemize}
The following theorem makes both points precise and proves the guarantees from scratch for the setting of the paper.

\paragraph{The grouped, restricted version.} Let the covariates be standardised, let $f(\mathcal S)=\hat\ell_{\mathcal S}-\hat\ell_\emptyset$ be the gain in maximised log-likelihood (every model contains the intercept), and $f^{\mathrm{OPT}}_k=\max_{|\mathcal S|\le k}f(\mathcal S)$. For $k\ge1$ define
\[
K_{2k}=\max_{|T|\le2k}\ \max_i\bigl\|\hat\bB_T^\top\bx_{i,T}\bigr\|,\qquad
\rho_-(2k)=\min_{|T|\le2k}\lambda_{\min}\bigl(\bX_T^\top\bX_T/n\bigr),
\]
where $T$ ranges over sets of covariates, $\bX_T$ includes the intercept column, and $\hat\bB_T$ is the MLE on $T$.
Put
\[
m=n\,A'(K_{2k})\,\rho_-(2k),\qquad \tilde M=\tfrac12\max_j\|\bx_j\|^2=\tfrac{n-1}{2}.
\]

\begin{aptheorem}[New: greedy guarantees for grouped von Mises regression]\label{tc:thm:greedy}
Suppose the MLE exists for every $T$ with $|T|\le2k$ (Theorem~\ref{tc:thm:exist}), so that $K_{2k}<\infty$. Then:
\begin{enumerate}
\item[(a)] for disjoint sets $\mathsf L,\mathsf S$ with $|\mathsf L|\le k$, $1\le|\mathsf S|\le k$ and $f(\mathsf L\cup\mathsf S)>f(\mathsf L)$, the submodularity ratio satisfies $\gamma_{\mathsf L,\mathsf S}=\sum_{j\in\mathsf S}\{f(\mathsf L\cup\{j\})-f(\mathsf L)\}/\{f(\mathsf L\cup\mathsf S)-f(\mathsf L)\}\ge m/\tilde M$;
\item[(b)] forward stepwise selection (add the covariate with the largest gain, refit) gives $f(\mathcal S^{\mathrm{FS}}_k)\ge(1-e^{-m/\tilde M})f^{\mathrm{OPT}}_k$;
\item[(c)] group OMP (add the covariate with the largest $\|\bs_j\|$ at the current MLE, refit), which is the selection rule of the circular $\gamma$--OMP, gives $f(\mathcal S^{\mathrm{OMP}}_k)\ge(1-e^{-m/\tilde M})f^{\mathrm{OPT}}_k$.
\end{enumerate}
\end{aptheorem}

\begin{roadmap}
Two inequalities do all the work. An upper bound (U) on the total gain $f(\mathsf L\cup\mathsf S)-f(\mathsf L)$ by $\|\nabla_{\mathsf S}\ell\|^2/(2m)$ uses strong concavity between two maximum likelihood fits. A lower bound (L) on the gain of a single block by $\|\nabla_j\ell\|^2/(2\tilde M)$ uses smoothness along that block. Their ratio gives (a), and the standard recursion for greedy maximisation gives (b) and (c).
\end{roadmap}

\begin{proof}
Write $\bbeta=\vect(\bB)$, $\hat\bbeta_{\mathsf L}$ for the MLE on $\mathsf L$ (embedded with zeros), and $\bm g_j=\bs_j(\hat\bbeta_{\mathsf L})\in\R^2$ for the gradient block of covariate $j$ there.

\emph{Step 1 (smoothness along one block, no restriction).} If $\bDelta$ is supported on the block of a single covariate $j$, Lemma~\ref{tc:lem:quadform} and Lemma~\ref{tc:lem:eig} give, at every point, $\bDelta^\top\Info\bDelta=\sum_ix_{ij}^2\,\bDelta_j^\top\bW_i\bDelta_j\le\tfrac12\|\bx_j\|^2\|\bDelta\|^2\le\tilde M\|\bDelta\|^2$. Taylor's formula with integral remainder then gives $\ell(\bbeta+\bDelta)-\ell(\bbeta)-\langle\nabla\ell(\bbeta),\bDelta\rangle\ge-\frac{\tilde M}2\|\bDelta\|^2$ for every $\bbeta$.

\emph{Step 2 (strong concavity between nested fits).} Let $\mathsf L\subseteq T$, $|T|\le2k$, and $\bDelta=\hat\bbeta_T-\hat\bbeta_{\mathsf L}$, which is supported on $T$ and the intercept. Along the segment $\hat\bbeta_{\mathsf L}+t\bDelta$, $t\in[0,1]$, each $\kappa_i$ is the norm of an affine function of $t$, hence convex in $t$, so it is at most its larger endpoint value, which is $\le K_{2k}$. By Lemma~\ref{tc:lem:quadform}, Theorem~\ref{tc:thm:Aconc} and the definition of $\rho_-$, $\bDelta^\top\Info\bDelta\ge A'(K_{2k})\|\bX_T\bV_T\|_F^2\ge m\|\bDelta\|^2$ at every point of the segment. Therefore
\[
\ell(\hat\bbeta_T)-\ell(\hat\bbeta_{\mathsf L})-\langle\nabla\ell(\hat\bbeta_{\mathsf L}),\bDelta\rangle\le-\frac m2\|\bDelta\|^2 .
\]

\emph{Step 3 (the upper bound (U)).} Take $T=\mathsf L\cup\mathsf S$ in Step 2. At $\hat\bbeta_{\mathsf L}$ the gradient vanishes on the intercept and on $\mathsf L$ (score equations), so $\langle\nabla\ell,\bDelta\rangle=\sum_{j\in\mathsf S}\bm g_j^\top\bDelta_j\le\|\bm g_{\mathsf S}\|\,\|\bDelta\|$, where $\|\bm g_{\mathsf S}\|^2=\sum_{j\in\mathsf S}\|\bm g_j\|^2$. Hence
\[
f(\mathsf L\cup\mathsf S)-f(\mathsf L)\le\|\bm g_{\mathsf S}\|\,\|\bDelta\|-\frac m2\|\bDelta\|^2\le\max_{t\ge0}\Bigl(\|\bm g_{\mathsf S}\|t-\frac m2t^2\Bigr)=\frac{\|\bm g_{\mathsf S}\|^2}{2m}.\tag{U}
\]

\emph{Step 4 (the lower bound (L)).} For $j\notin\mathsf L$, the fit on $\mathsf L\cup\{j\}$ is at least as good as any vector supported there, in particular $\hat\bbeta_{\mathsf L}+\alpha\bm e_j\otimes\bm g_j$ (the block $j$ moved along $\bm g_j$). By Step 1,
\[
f(\mathsf L\cup\{j\})-f(\mathsf L)\ge\alpha\|\bm g_j\|^2-\frac{\tilde M}2\alpha^2\|\bm g_j\|^2=\frac{\|\bm g_j\|^2}{2\tilde M}\quad(\alpha=1/\tilde M).\tag{L}
\]

\emph{Step 5 (part (a)).} Summing (L) over $j\in\mathsf S$ and dividing by (U) gives
\[
\gamma_{\mathsf L,\mathsf S}\ge\frac{\|\bm g_{\mathsf S}\|^2/(2\tilde M)}{\|\bm g_{\mathsf S}\|^2/(2m)}=\frac{m}{\tilde M}.
\]

\emph{Step 6 (parts (b) and (c)).} Let $\mathcal S_i$ be the set after $i<k$ steps, $\mathcal S^\ast$ an optimal set of size $k$, $\mathsf R=\mathcal S^\ast\setminus\mathcal S_i$ (so $|\mathsf R|\le k$ and $|\mathcal S_i\cup\mathsf R|\le2k$), and $B(i)=f^{\mathrm{OPT}}_k-f(\mathcal S_i)\ge0$. Since $f$ is monotone, $f(\mathcal S_i\cup\mathsf R)\ge f(\mathcal S^\ast)$, so $f(\mathcal S_i\cup\mathsf R)-f(\mathcal S_i)\ge B(i)$.
For OMP the new covariate $v$ maximises $\|\bm g_j\|$, so by (L) and then (U) with $\mathsf L=\mathcal S_i$, $\mathsf S=\mathsf R$,
\[
f(\mathcal S_{i+1})-f(\mathcal S_i)\ge\frac{\max_j\|\bm g_j\|^2}{2\tilde M}\ge\frac{1}{k}\sum_{j\in\mathsf R}\frac{\|\bm g_j\|^2}{2\tilde M}\ge\frac{m}{k\tilde M}\bigl\{f(\mathcal S_i\cup\mathsf R)-f(\mathcal S_i)\bigr\}\ge\frac{m}{k\tilde M}B(i).
\]
For forward selection the new covariate maximises the gain, so by (a), $f(\mathcal S_{i+1})-f(\mathcal S_i)\ge\frac1k\sum_{j\in\mathsf R}\{f(\mathcal S_i\cup\{j\})-f(\mathcal S_i)\}\ge\frac{m}{k\tilde M}B(i)$ as well. In both cases $B(i+1)\le(1-\frac{m}{k\tilde M})B(i)$, with $0<m/\tilde M<1$. (This holds because $A'<\frac12$ and $\rho_-(2k)\le(n-1)/n$, the diagonal entry of $\bX_T^\top\bX_T/n$ for a standardised column.) Hence $B(k)\le(1-\frac m{k\tilde M})^kB(0)\le e^{-m/\tilde M}f^{\mathrm{OPT}}_k$, which is (b) and (c).
\end{proof}

\begin{apcorollary}[The constants for von Mises regression]\label{tc:cor:greedy}
Under Theorem~\ref{tc:thm:greedy}, the guaranteed fraction is
\[
1-\exp\Bigl\{-2A'(K_{2k})\,\rho_-(2k)\,\frac{n}{n-1}\Bigr\}
\ \ge\ 1-\exp\Bigl\{-2A'(K_{2k})\,\frac{\rho_-(2k)}{\rho_+(k+1)}\Bigr\},
\]
the right-hand side being the paper's constant, with $M_{k+1}=n\rho_+(k+1)/2$. The improvement comes from Step 1: only one block moves, so $\tilde M$ involves a single column norm rather than a sparse eigenvalue. It never makes the bound worse, because $\rho_+(k+1)\ge(n-1)/n$.
\end{apcorollary}

\begin{proof}
Substitute $m$ and $\tilde M=(n-1)/2$ into Theorem~\ref{tc:thm:greedy}. The inequality between the two constants holds because $\rho_+(k+1)$, the largest eigenvalue of some $\bX_T^\top\bX_T/n$, is at least that matrix's largest diagonal entry, $(n-1)/n$.
\end{proof}

\begin{apremark}[Scope and a direct check]
(i) The guarantee concerns the greedy \emph{path}. It covers the circular $\gamma$--OMP while that algorithm adds the covariate with the largest $\|\bs_j\|$, that is, as long as the QR safeguard of Lemma~\ref{tc:lem:vif} does not skip that covariate; the stopping rule decides only how far along the path one goes. (ii) The condition $K_{2k}<\infty$ requires the MLE to exist on every support of up to $2k$ covariates, which by Section~\ref{tc:sec:exist} needs roughly $n\ge2(2k+1)$. (iii) We checked Theorem~\ref{tc:thm:greedy} by brute force on three simulated data sets ($n=150$, seven equicorrelated Gaussian covariates with correlation $0.4$, three active, $k=2$, fitted concentrations up to $K_4=2.78$, $4.85$ and $5.42$). Over all disjoint pairs $(\mathsf L,\mathsf S)$, the smallest submodularity ratio was $0.695$, $0.732$ and $0.602$, against the lower bounds $m/\tilde M=0.093$, $0.024$ and $0.018$. With the paper's constant these bounds would be $0.053$, $0.013$ and $0.009$. Forward selection and group OMP both found the best 2-subset (ratio $1.000$) in all three, against guaranteed fractions of $0.089$, $0.024$ and $0.018$. The bounds hold, and, as worst-case constants, they are very conservative.
\end{apremark}

\begin{figure}[ht]
\centering
\includegraphics[width=0.6\textwidth]{\figdir 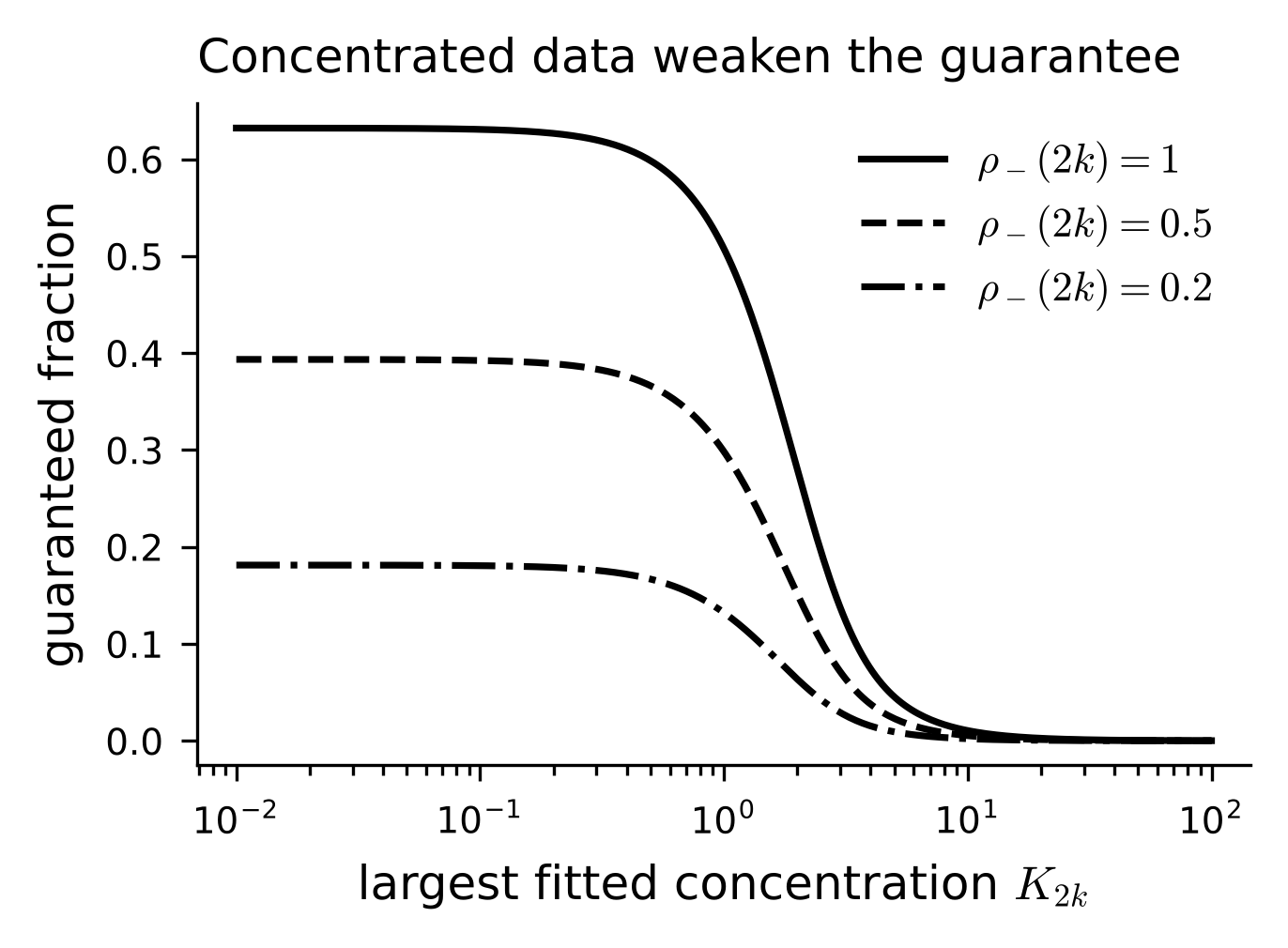}
\caption{Corollary~\ref{tc:cor:greedy}. The guaranteed fraction $1-\exp\{-2A'(K_{2k})\rho_-(2k)\}$ (taking $n/(n-1)=1$) against the largest fitted concentration $K_{2k}$, for three values of $\rho_-(2k)$: $0.632$ as $K_{2k}\to0$ with $\rho_-(2k)=1$, and $0.011$ at $K_{2k}=10$.}
\label{tc:fig:greedy}
\end{figure}

\begin{intuition}
Because $A'<\frac12$ and $\rho_-(2k)\le1$, the fraction never exceeds $1-e^{-1}\approx0.632$, the classical constant for submodular maximisation. As the fitted concentrations grow, $A'(K_{2k})\approx1/(2K_{2k}^2)$ and the guarantee fades (Figure~\ref{tc:fig:greedy}). This is a statement about worst-case constants, not about typical behaviour.
\end{intuition}

\end{document}